\documentclass[10pt,twocolumn]{article}
\usepackage[T1]{fontenc}
\usepackage{lmodern}
\usepackage{microtype}
\usepackage[letterpaper,margin=0.8in,columnsep=0.28in]{geometry}
\usepackage{graphicx}
\usepackage{booktabs}
\usepackage{amsmath}
\usepackage{etoolbox}
\usepackage{tikz}
\usepackage[ruled,vlined,linesnumbered]{algorithm2e}
\usepackage[hidelinks]{hyperref}
\usepackage[font=small,labelfont=bf]{caption}

\AtBeginEnvironment{tabular}{\small\setlength{\tabcolsep}{3.5pt}}
\SetAlFnt{\small}
\AtBeginEnvironment{thebibliography}{\small\setlength{\itemsep}{2pt}}
\DontPrintSemicolon
\SetKwProg{Proc}{Procedure}{:}{}
\SetKwFunction{Residues}{Residues}
\SetKwFunction{Update}{Update}
\SetKwFunction{Trailing}{Trailing}
\SetKwBlock{Loop}{loop}{end}
\SetCommentSty{textit}

\begin{document}

\title{Task-based double-precision linear algebra on Tenstorrent Blackhole}
\author{Camille Coti\\[2pt]
\normalsize \'Ecole de technologie sup\'erieure -- Universit\'e du Qu\'ebec}
\date{}

\maketitle

\begin{abstract}
Accelerators designed for machine learning often have no double-precision (fp64) units. In this paper, we study how to use four Tenstorrent Blackhole chips for
linear algebra with fp64-level accuracy, with the StarPU task-based runtime system. We present a StarPU driver for these chips, the first published one to our
knowledge, which copies data directly between them over their Ethernet links. On top of it, we build Cholesky, LU and QR factorizations, in which the CPU
factorizes the diagonal blocks and the panels in fp64, and the chips compute the matrix products. As the matrix units of the chips have a low precision, but
are exact on small integers, we emulate the fp64 products with an existing method of mixed-precision numerical linear algebra, the Ozaki scheme II, which
replaces each of them by several exact products of matrices of small integers, and combines their results. The task model lets several products share the
conversions to these integers, and overlaps the work of the CPU with that of the chips. The Cholesky factorization of a matrix of order $n=65\,536$ runs at
15.1\,TFlop/s, 18 times faster than OpenBLAS on the 8 cores of the host, with a relative error of $4\cdot10^{-15}$, whereas the LU and QR factorizations are 12
and 19 times faster than OpenBLAS at $n=32\,768$. An ablation study shows which optimizations matter: together, they make the Cholesky factorization 3.2 times
faster than our first version. With our implementations and on our machine, emulation is also 1.1 to 7.9 times faster than the usual mixed-precision approach,
an fp32 factorization followed by iterative refinement, and its time does not depend on the condition number. Last, we evaluate sparse matrix products, a
conjugate gradient and a sparse Cholesky factorization, for which the chips perform well on large three-dimensional problems.
\end{abstract}


\section{Introduction}
\label{sec:introduction}

Accelerators designed for machine learning offer a high peak speed in low precision, and often no fp64 arithmetic at all. Tenstorrent's
Blackhole chips are an example: their matrix engines multiply integers of a few bits, and their widest floating-point format, fp32, is only partly
supported: the matrix engines truncate fp32 operands, and the slower vector units compute on 32 bits without following the IEEE~754 standard entirely. Much of scientific
computing relies on dense and sparse linear algebra in fp64. Can such chips be used for it, and at what cost?

Two approaches are known to achieve high accuracy with low-precision arithmetic. The first one, known as mixed precision, computes an estimate in low precision and recovers the accuracy by iterative refinement~\cite{langou2006exploiting,buttari2007mixed,carson2018three,haidar2018harnessing}; its cost depends on
the conditioning of the matrix, and it may not converge at all if the low-precision factors are too far from the matrix, that is, if the matrix is too
ill-conditioned for the precision of the factorization. The second one emulates products in higher precision by several exact products in low
precision, as the Ozaki schemes do~\cite{ozaki2012errorfree,ozaki2026scheme2}. Libraries provide such products, on GPUs~\cite{ootomo2024dgemm,uchino2025int8}
and on Blackhole~\cite{mukunoki2026oztt}. A factorization, however, is more than a sequence of independent products: each block of the factor is used in many updates, so converting it for every product would be wasteful; some operations are better suited to the CPU; and data must move between the chips.
The use of the Ozaki schemes in factorizations is not new~\cite{luszczek2025emulation,carson2026ozaki2,kulkarni2026adaptive}: our contribution is to express the emulation itself as tasks, so that the run-time environment shares the residues of a block between the
updates that read them, manages them on several chips, and schedules their computation with the rest of the factorization.

This paper studies the second approach in the task model, where a runtime system schedules the operations, moves the data and keeps the copies consistent. An emulated product is
decomposed into tasks, its intermediate results are handled by the run-time environment, which can share them between tasks, and the precision and the processor are chosen for each task. We use
StarPU~\cite{augonnet2011starpu}, for which we wrote a driver for Tenstorrent chips, on a machine with four Blackhole chips. Our contributions are the following.
\begin{itemize}
  \item A StarPU driver for Tenstorrent chips, the first published one to our knowledge (Section~\ref{sec:driver}), with direct copies between chips over
  their Ethernet links inside the run-time environment (Section~\ref{sec:fabric}).
  \item Task-based Cholesky, LU and QR factorizations with fp64-level accuracy on chips without fp64 units, using the Ozaki scheme II (Sections~\ref{sec:ozaki} and~\ref{sec:algorithms}).
  In the Cholesky factorization, scales known in advance from the diagonal let the updates use 17 moduli instead of 19. The LU factorization
restricts pivoting to the diagonal blocks, so that it needs two steps of iterative refinement to reach this accuracy. On four chips, Cholesky
  reaches 15.1\,TFlop/s at $n=65\,536$, 18 times the speed of OpenBLAS on the 8 cores of the host.
  \item A comparison of this approach with an fp32 factorization followed by a refinement in fp64, on the same machine and matrices.
  \item Sparse kernels and solvers, also on top of StarPU: matrix products and a conjugate gradient with pairs of fp32 numbers (double-fp32), and a sparse Cholesky
  factorization whose large dense blocks use the Ozaki scheme II.
  \item An ablation study of the optimizations of the Cholesky factorization, including those that have no measurable effect (Section~\ref{sec:evaluation}).
\end{itemize}

Our work relies on the Ozaki scheme II, introduced in~\cite{ozaki2026scheme2}, and follows previous works that used it in Cholesky~\cite{kulkarni2026adaptive} and
LU~\cite{carson2026ozaki2} factorizations, as presented in Section~\ref{sec:related}. The comparison with GPUs and server-grade CPUs is
left for future work. The driver and our programs are available at \url{https://framagit.org/ParallETS/starpu} and
\url{https://framagit.org/ParallETS/tt-linalg}, respectively.

The remainder of this paper is organized as follows. Section~\ref{sec:related} presents related works. Section~\ref{sec:background} presents the hardware, the
runtime system and the emulation schemes. In Section~\ref{sec:driver}, we describe our StarPU driver for Tenstorrent chips, including the direct transfers between
chips. Section~\ref{sec:ozaki} explains how the emulated products are expressed as tasks, and Section~\ref{sec:algorithms} presents our dense and sparse algorithms. We evaluate
their performance and their accuracy in Section~\ref{sec:evaluation}, and we discuss the limits of our approach in Section~\ref{sec:discussion}. Last,
Section~\ref{sec:conclusion} concludes the paper and presents some perspectives.

\section{Related work}
\label{sec:related}

In this section, we present previous works relevant to our study. We first describe the two approaches to achieve high precision with lower-precision hardware: emulated products, used alone and in factorizations
(Section~\ref{sec:related:ozaki}), and mixed-precision solvers (Section~\ref{sec:related:refinement}). Then we present
sparse direct solvers (Section~\ref{sec:related:sparse}). Last, we give an
overview of scientific computing and runtime systems on new accelerators (Section~\ref{sec:related:accelerators}).

\subsection{Emulated products and factorizations}
\label{sec:related:ozaki}

The Ozaki schemes compute an accurate matrix product from several products that low-precision hardware computes without rounding error: products of slices of a few
bits in the scheme~I~\cite{ozaki2012errorfree}, products of residues modulo small integers in the scheme~II~\cite{ozaki2026scheme2}. We describe them in more detail in Section~\ref{sec:background:ozaki}.

\paragraph{Products.} The scheme~I was used to compute fp64 products on GPUs
with fp16 tensor cores~\cite{mukunoki2020dgemm}, then with integer
units~\cite{ootomo2024dgemm,uchino2025performance}. Scheme II has been implemented on
INT8~\cite{ozaki2026scheme2,uchino2025int8} and
FP8~\cite{uchino2026fp8} units, and on some GPUs these emulations are faster than the native fp64
product. For processors with slow or no fp64 units, the implementation of the scheme~I presented in~\cite{mukunoki2026nofp64} also replaces the remaining fp64 operations by integer arithmetic. The approach presented in~\cite{schwarz2026guaranteed} chooses the precision
at run time from the exponents of the inputs, and falls back to native fp64 when needed, an
option that does not exist on our hardware, which does not have fp64 units at all. Closest to our kernels,
ozTTgemm~\cite{mukunoki2026oztt} is a library that implements both schemes for fp64 products on
Blackhole and multiplies matrices held in host memory, on one chip.

These works focus on the matrix product itself. However, the study presented in~\cite{swirydowicz2026limits} shows that a faster product is not always enough to accelerate a whole application, and that emulation is best suited to
computations dominated by large dense products. In this paper, we go further and use scheme II as a building block for complete factorizations on
several chips. Factorizations have different computation and data access patterns: the products alternate with other operations and depend on their results, and a
given block is read by many updates, possibly on several chips. Therefore, matrix blocks and their residues stay in device memory and are shared between tasks.

\paragraph{Factorizations.} Several recent works use these schemes in factorizations, mostly for their numerical properties. LU with fp64 products
emulated on INT8 units is studied in~\cite{luszczek2025emulation}, which also proposes matrices that such an emulation handles badly;
we use them in Section~\ref{sec:evaluation}. For block LU, the precision of the emulated products can be adapted to each trailing
update, by choosing the number of slices in the scheme~I~\cite{carson2026adaptive} or the number of moduli in the scheme~II~\cite{carson2026ozaki2}, with proven
backward error bounds. Scheme II has also been used for LU in
multiple precision~\cite{kouya2026lu}. Closest to our Cholesky factorization, the authors of~\cite{kulkarni2026adaptive} prove that a Cholesky factorization
with products emulated by the scheme~I satisfies the classical error bounds, and choose the number of slices of each step from the diagonal of the matrix. They also present a variant with the scheme~II,
which chooses the number of moduli from a first-order error analysis. We use the diagonal for another purpose: as scales, known in advance, that make the residues of a block valid for all its
updates (Section~\ref{sec:algorithms:dense}). These works run on GPUs or on CPUs, whereas ours addresses the execution of the
factorizations on several accelerators without fp64, as graphs of tasks.

\subsection{Mixed-precision solvers}
\label{sec:related:refinement}

The usual way to benefit from low-precision hardware in a linear solver is to factorize
the matrix in low precision and to recover the accuracy by iterative refinement, with
residuals computed in higher precision~\cite{abdelfattah2021survey}. The interest of this approach for dense systems was shown
in~\cite{langou2006exploiting,buttari2007mixed}, with factorizations in fp32 and an accuracy of fp64. However, refinement converges only if the matrix is not
too ill-conditioned for the precision of the factorization. GMRES-based refinement
(GMRES-IR)~\cite{carson2018three} extends this range by solving the correction equation
with GMRES, preconditioned by the computed factors. Large speedups were obtained with GMRES-IR
on the fp16 tensor cores of GPUs~\cite{haidar2018harnessing}. The cost of refinement depends on the condition number of the matrix, whereas
the cost of a factorization with emulated fp64 products does not;
Section~\ref{sec:evaluation} compares the two approaches.

Precision can also vary within a factorization. In~\cite{abdulah2022geostat}, a tiled Cholesky factorization
runs on the PaRSEC run-time environment, with the precision of each tile chosen among fp64, fp32 and
fp16. The approach presented in~\cite{cao2026right} chooses the precision of each operation during the factorization, from an error analysis, and lets the
run-time environment convert and transfer the tiles. For sparse iterative solvers, the block-Jacobi preconditioner proposed in~\cite{anzt2019adaptive} stores each
block in a precision that depends on its condition number, and~\cite{goebel2021mixed} separates the storage precision of a
preconditioner, fp32 or fp16, from the precision of the arithmetic, which is always fp64. We do the
opposite: we build fp64-level accuracy from lower-precision arithmetic, with a precision chosen for each task.

\subsection{Sparse direct solvers}
\label{sec:related:sparse}

The \emph{multifrontal} method~\cite{duff1983multifrontal} turns the factorization of a sparse matrix into the factorization of many dense matrices, called
\emph{fronts}, which depend on each other along a tree. MUMPS~\cite{amestoy2001mumps} implements this method for distributed-memory machines, with
dynamic scheduling. The method is also well suited to task-based runtime systems: qr\_mumps expresses a multifrontal QR factorization as a graph of tasks
executed by StarPU, on multicore processors~\cite{agullo2016multifrontal} and with GPUs~\cite{agullo2015qrmgpu}. On the other hand,
CHOLMOD~\cite{chen2008cholmod} is a
\emph{supernodal} Cholesky solver: consecutive columns of the factor that have the same nonzero pattern are grouped into \emph{supernodes}, which are stored and
computed as dense blocks. Both methods thus rely on dense kernels. The difference is in the updates: a supernodal solver applies them directly to the columns of the factor, whereas
the multifrontal method accumulates them in the fronts and passes them along the tree. We use the ordering, the symbolic analysis and the triangular solves of CHOLMOD.

We do not propose a new sparse method. Our sparse Cholesky factorization is multifrontal, and we study how its large fronts can be factorized with emulated
fp64 products, on chips without fp64 units.

\subsection{Scientific computing and runtime systems on new accelerators}
\label{sec:related:accelerators}

Several scientific kernels have been ported to Tenstorrent chips, directly on
TT-Metalium~\cite{ttmetalium}, the low-level parallel programming interface provided by Tenstorrent, in which the programmer writes the kernels that run on the cores and
manages explicitly the memory and the data movements. These kernels include stencils~\cite{brown2024stencils,piarulli2026stencil}, fast Fourier
transforms~\cite{brown2025fft}, N-body simulations~\cite{almerol2025nbody}, a
conjugate gradient solver~\cite{taylor2026kernels} and a BLAS library~\cite{bianchini2026blas}. Low-precision matrix
products have also been evaluated through TTNN~\cite{cavagna2025matmul}, Tenstorrent's Python library, which is built on top of TT-Metalium. Other
work raises the level of programming with compilers, from
Fortran~\cite{brown2025fortran} or from annotated CUDA
code~\cite{ohno2026cuda}; the latter is evaluated on Blackhole with, among others, Gaussian elimination and a symmetric rank-$k$
update in at most fp32.

Task-based runtime systems such as StarPU~\cite{augonnet2011starpu}, PaRSEC~\cite{bosilca2013parsec} and
Legion~\cite{bauer2012legion} mainly target CPUs and GPUs. StarPU has also been
extended to FPGAs~\cite{christodoulis2018fpga}.

\section{Background}
\label{sec:background}

Our work combines a hardware accelerator, a runtime system and a technique to emulate higher-precision arithmetic. In this section, we present the Blackhole chips and
their arithmetic (Section~\ref{sec:background:blackhole}), StarPU (Section~\ref{sec:background:starpu}), and the Ozaki schemes
(Section~\ref{sec:background:ozaki}).

\subsection{Tenstorrent Blackhole}
\label{sec:background:blackhole}

A Tenstorrent Blackhole chip is a grid of \emph{Tensix} cores connected by two
networks-on-chip (NoCs)~\cite{ttmetalium}. A Tensix core has 1.5\,MB of local memory
(SRAM), a matrix unit (FPU), a vector unit (SFPU), and five small RISC-V processors. Two of these
processors move data over the NoCs. The three others control the compute units: they issue the instructions that unpack the operands
from the SRAM, compute on the FPU or the SFPU, and pack the results back into the SRAM. There is no hardware cache hierarchy between the SRAM
and the device memory: programs copy data explicitly. The chips we use expose 110
Tensix cores to programs and have 32\,GB of GDDR6 memory each. They are connected to the host through PCIe.
Moreover, each chip integrates Ethernet controllers, which provide direct links between chips: programs on neighboring chips exchange data through these links, without
involving PCIe or the host. In our machine, these links interconnect the four chips as a ring.

The two compute units offer different trade-offs between speed and precision, and neither of them supports fp64. The FPU provides most of the arithmetic throughput. It
multiplies \emph{tiles} of $32\times32$ values, given in fp32 or in more compact formats, such as bfp8, a block floating-point format in which 16 values of 8 bits share an exponent.
However, its multipliers are narrow: they handle only a few bits of each operand at a time, and the products are computed in one to four passes. This number of passes is called \emph{math fidelity}, and its
values are named LoFi (one pass), HiFi2, HiFi3 and HiFi4 (two, three and four passes). Each additional
pass takes more bits into account and reduces the throughput accordingly. Even with four passes, fp32 operands are truncated, and therefore the products do not have the accuracy of fp32. On the other hand, the SFPU operates on
vectors of 32-bit integers or floating-point numbers. It is more accurate than the FPU, but its throughput is much lower. Moreover, its fp32 arithmetic is not fully compliant with the IEEE~754
standard: for instance, subnormal numbers are replaced by zero.

The chips are programmed with TT-Metalium~\cite{ttmetalium}, Tenstorrent's low-level parallel programming interface. A program typically has
three kernels per core, a reader, a compute kernel and a writer, which exchange tiles
through \emph{circular buffers}, which are first-in, first-out queues of tiles in the SRAM. The host allocates buffers in device memory and
enqueues transfers and programs on \emph{command queues}, which the chip executes in order and asynchronously with respect to the host.

\subsection{StarPU}
\label{sec:background:starpu}

StarPU~\cite{augonnet2011starpu} is a task-based runtime system for heterogeneous
machines. Applications register their data as \emph{handles} and submit tasks that
access them in read or write mode; StarPU infers the dependencies from the order of the
submissions and these access modes. A task refers to a \emph{codelet}, which gathers the
implementations of an operation for the different kinds of processing units. Each unit
is driven by a \emph{worker}, and each separate memory is a \emph{memory node}. StarPU
keeps track of the valid copies of each piece of data and transfers it to
the node where a task needs it, possibly ahead of time. Schedulers
decide where and in which order tasks run, using priorities and performance models. StarPU provides several general-purpose schedulers. Moreover, its scheduling interface is
open: specialized schedulers can be written, for instance to take into account the characteristics of an application or of a platform, without modifying the application or the
runtime system. The application can also choose the worker of a task itself.

Supporting a new accelerator requires a \emph{driver}, which manages the memory of the
device, copies data and starts tasks. Dense factorizations suit this model
well: tiled algorithms~\cite{buttari2009tiled} express them as graphs of tasks on
square blocks, with much more parallelism than fork-join versions.

\subsection{Matrix products beyond the precision of the hardware}
\label{sec:background:ozaki}

The Ozaki schemes compute an accurate matrix product $C = AB$, with inner dimension
$K$, from several products that low-precision hardware computes without rounding error.

\paragraph{Scheme I.} The original scheme~\cite{ozaki2012errorfree} splits the
matrices into \emph{slices} of a few bits, $A = \sum_{p=1}^{s_A} A^{(p)}$ and
$B = \sum_{q=1}^{s_B} B^{(q)}$, such that
\begin{equation}
  AB = \sum_{p=1}^{s_A} \sum_{q=1}^{s_B} A^{(p)} B^{(q)} .
  \label{eq:ozaki1}
\end{equation}
The slices are narrow enough for each product
$A^{(p)}B^{(q)}$ to be exact in the given working precision, including the accumulation of its $K$ terms. Therefore, only the final sum is
rounded. The least significant products can be skipped, but their number still
grows quadratically with the number of slices, hence with the target precision.

For instance, let us compute $47 \times 86 = 4042$ with an arithmetic that keeps only two significant decimal digits. A direct product would be rounded to $4000$. With two slices of one digit for each
number, $47 = 40 + 7$ and $86 = 80 + 6$, the four products $40 \times 80 = 3200$, $40 \times 6 = 240$, $7 \times 80 = 560$ and $7 \times 6 = 42$ are all exact, and their sum, computed in
higher precision, is $4042$.

\paragraph{Scheme II.} The second scheme~\cite{ozaki2026scheme2} relies on the
Chinese remainder theorem. The rows of $A$ and the columns of $B$ are scaled by powers
of two and rounded to integer matrices $\hat A$ and $\hat B$. Let $m_1, \dots, m_r$ be pairwise coprime
moduli and $M = \prod_t m_t$. For each modulus, the low-precision hardware computes
\begin{equation}
  \hat C_t = (\hat A \bmod m_t)\,(\hat B \bmod m_t) \bmod m_t ,
  \quad t = 1, \dots, r.
  \label{eq:ozaki2}
\end{equation}
If $2\,|\hat A\hat B| < M$ holds for every entry, the $r$ residues
determine $\hat A \hat B$ exactly; it is then reconstructed, scaled back and rounded. The only errors come from
rounding the inputs to integers and from this last step. The number of products is
$r$, which grows linearly with the precision instead of quadratically, but the
reconstruction needs integers of $\log_2 M$ bits, more than 100 for fp64 inputs.

Let us take the same example, $47 \times 86$, with the moduli $19$, $21$ and $23$. Their product is $M = 9177$, which is larger than $2 \times 4042$. The residues of $47$ are $(9, 5, 1)$ and those of $86$ are
$(10, 2, 17)$. The three products, $90$, $10$ and $17$, have at most two digits and are thus exact, and their residues are $(14, 10, 17)$. The only integer between $-M/2$ and $M/2$ that has these three
residues is $4042$. Three products are thus enough, instead of four with the scheme~I, but the reconstruction handles larger numbers.

\paragraph{Pairs of fp32 numbers.} Another technique, presented in~\cite{dekker1971floating}, represents a number by the unevaluated sum of two floating-point numbers, the second one holding the rounding error of the first one. With two fp32
numbers, this format, which we call \emph{double-fp32}, has about 48 bits of precision, against 24 for fp32 and 53 for fp64, but it keeps the exponent range of fp32. For instance, the fp32 number that is the closest to $0.1$ has a relative error of
$1.5\cdot10^{-8}$, which becomes $3\cdot10^{-16}$ when we add a second fp32 number that holds the difference. Each operation in double-fp32 is a sequence of several fp32 operations, which the SFPU can execute. We use this format to store the blocks of the dense matrices, whose
products are computed with the Ozaki schemes, and to compute the sparse products and the conjugate gradient.

\section{A StarPU driver for Tenstorrent}
\label{sec:driver}

The driver makes each chip a StarPU worker with its own memory node. It is written on top of the host interface of
TT-Metalium and follows the structure of StarPU's drivers for GPUs: in this section, we describe what had to be done differently.

\subsection{Devices and memory}
\label{sec:driver:memory}

TT-Metalium requires a process to open all its devices at once, whereas StarPU initializes its workers one by one. The driver
therefore opens every chip when the first one is needed and closes them when the last worker stops. TT-Metalium also starts
helper threads, which inherit the CPU binding of the thread that opens the devices. StarPU binds its workers to cores, so
all the helper threads would share the core of one worker; the driver opens the devices from a temporary, unbound thread.

A piece of data on a chip is a buffer in device memory, whose pages are interleaved over the 8 memory banks of the chip. As each bank has its own
channel, the cores can access the pages of a buffer in parallel. Such a buffer has no
address that the host could use in pointer arithmetic, so the driver represents it by a handle and an offset, as StarPU already does
for OpenCL. When an allocation fails, the driver reports it to StarPU, which evicts data that no task is using and tries
again. An application can thus use matrices whose temporary data exceed the memory of the chips, at the price of transfers.

TT-Metalium only transfers whole pages. When the data to transfer do not start or end at a page boundary, the driver uses a
temporary buffer on the host. For instance, to write a part of a page, it must read the whole page from the chip, modify it in this buffer, and write it back. Our applications avoid this case: they pad their blocks to whole pages.

\subsection{Tasks}
\label{sec:driver:tasks}

A codelet can have several implementations, one for each kind of processing unit. As for the other accelerators supported by StarPU, the implementation for Tenstorrent chips
is a function that runs on the host. It receives the buffers of the task, sets the
arguments of a TT-Metalium program, whose kernels run on the Tensix cores, and enqueues it through the driver.
The function returns before the program has run. The driver then records an event in the command queue of the chip, and the task is
complete when the event is. Moreover, up to four tasks are queued on a chip by default, so that it starts the next one without waiting for
the host. The driver keeps the program and any other object that a task needs alive until the task completes.

The kernels are compiled for the RISC-V processors of the cores when a program is first used. TT-Metalium keeps the binaries on disk,
and our codelets build each program once per chip and then only change its arguments. The first execution of a
new configuration is nevertheless much slower than the next ones, which is why we discard a first run in
all our measurements.

\subsection{Transfers with the host}
\label{sec:driver:transfers}

The programs of a chip and the reads from its memory go through one command queue, which executes them in order. If the writes to its
memory used the same queue, sending the data of the next task would wait for the current one: therefore, they go through a second queue, so
that transfers and computations overlap. The two queues are synchronized by events: before a
program or a read, the first queue waits for the last write enqueued in the second one.

Host data is copied into the command queue when a write is enqueued, so StarPU can consider the write as finished as soon as the
call returns. Reads are asynchronous, and complete with an event as tasks do.

\subsection{Ready tasks first}
\label{sec:driver:datafirst}

Our factorizations choose the chip of each task from the block it writes. StarPU keeps such tasks in a list per worker, sorted by
priority, outside of the scheduler. A worker takes the first task of this list even if its data is still on its way, and since
the driver starts tasks in order, tasks whose data is already on the chip wait behind it. We therefore added an
option to this list, which makes a worker prefer the first task whose data has all arrived. This option is not specific to
Tenstorrent, and its effect is measured in Section~\ref{sec:evaluation:cholesky}.

\subsection{Direct transfers over the Ethernet ring}
\label{sec:fabric}

Each chip of our machine is connected to two others by Ethernet links, two for each pair of neighbors, and the four chips form a
ring. Without support in the run-time environment, a block that moves from a chip to another is read into host memory, then written to the
destination.

\paragraph{Copy between neighbors.} TT-Metalium provides a communication layer called the \emph{fabric}, with which a kernel that runs on a chip can write into the memory of another chip. The kernel sends its data in packets, each of which
contains the identifier of the destination chip and an address in its memory, and the firmware of the Ethernet cores carries these packets over the links to their destination. When the driver starts, it configures the fabric as a one-dimensional ring and asks for the links between each pair of chips.
A copy from a source chip $s$ to a destination chip $d$, which is one of its neighbors, then has two stages. First, the driver enqueues on $s$ a \emph{program} (in the TT-Metalium terminology, a set of
kernels that are enqueued together), which reads the block and sends it. This program uses one Tensix core per link, that is to say two of the 110 cores of the chip, because these cores only move data and the work is divided between the links. On each core, a first kernel reads its share of
the pages from the memory of $s$, and a second one sends them to their final place in the memory of $d$, then increments a counter in the SRAM of a core of $d$. The fabric delivers this increment after the data, so that the counter tells when the data has arrived.
Second, when the program of $s$ has completed, the driver enqueues a small program on $d$, which waits until the counters have reached
the expected values. As the queue of $d$ is in order, whatever is enqueued next on $d$ sees the data.

The second program could be enqueued at the same time as the first, which would avoid a round trip to the host. However, two chips that copy
blocks to each other could then deadlock, because each queue would be blocked by the wait for data whose sending is
behind it in the other queue. In two stages, the wait only starts once the data has left, so that it is always short.

A copy over the fabric could also overtake an earlier write from the host to the same buffer, since that write goes through another queue:
therefore, the driver waits for the writes pending on $d$ before it starts the copy.

\paragraph{Integration in the run-time environment.} StarPU asks each driver whether a direct copy between two memory nodes is possible, and goes through the host otherwise. Our driver answers yes for
neighbors on the ring only, because the two pairs of opposite chips, 0--2 and 1--3, have no direct route: the fabric could forward their packets
through a third chip, but we have not implemented it.

The applications do not change, because they never mention transfers, but they can place their data so that most copies are between
neighbors. In our factorizations, the chips form a $2\times2$ grid, and the block of a panel is needed by the chips of its row and of its
column. With the grid
\begin{equation}
  \begin{pmatrix} 0 & 1 \\ 3 & 2 \end{pmatrix}
  \label{eq:ring-grid}
\end{equation}
the chips of a row, and those of a column, are neighbors on the ring $0$--$1$--$2$--$3$--$0$. The blocks needed by the opposite chip still
go through the host, unless a neighbor that already has a copy provides it. Sparse matrices are divided
into contiguous sets of rows, one per chip, in the order of the ring. For the banded matrices given by the reverse Cuthill--McKee
ordering, each chip then mostly exchanges data with its two neighbors.

\paragraph{Copies and computations share a queue.} The program that sends a block goes through the same queue as the computations of the source chip. With several tasks queued, the copy waits for
all of them. A shorter queue makes blocks arrive earlier, but it leaves the chip idle between tasks if the host is late. We queue at most four tasks per chip: in the Cholesky factorization, we measured that two tasks instead of four change nothing at $n=32\,768$ and take 3\,\% longer at $n=65\,536$, whereas a single one takes 9\,\% longer at both sizes. Sending the copies through the second command queue would
remove this delay; we leave it for future work.

\section{fp64 by task-based Ozaki emulation}
\label{sec:ozaki}

In this section, we present how we use the Ozaki schemes through task-based parallelism. We first explain why a runtime system is useful for emulated products
(Section~\ref{sec:ozaki:why}). Then we describe how the blocks and their residues are represented on the chips
(Section~\ref{sec:ozaki:representation}). Last, we present the choices that make the emulation efficient in factorizations (Section~\ref{sec:ozaki:factorizations}).

\subsection{Why we need a runtime system}
\label{sec:ozaki:why}

An emulated product is not a single operation: the operands have to be scaled and converted to residues, the residues multiplied, and the
result reconstructed. If each product does all of this, as a library called through the interface of \texttt{dgemm} must, the
conversions are repeated for every product that reads the same block. In a factorization, a block of the panel is read by the updates of a whole
row and of a whole column of blocks.

We therefore use a task to compute the conversion, and the residues of a block are a piece of data that the run-time environment manages like any other. They are computed once on each
chip that needs them, for good data locality, and are freed after the last task that reads them. The run-time environment orders conversions and updates, and keeps the
residues within the memory of the chip. For each kind
of task, the scheme, the number of moduli and the processing unit are parameters chosen by the programmer. We do not send residues from a chip to another, because computing them again is faster than
receiving them: the 19 residues of a block of size 1024 take 27.4\,MB with the padding to whole pages, against 8.4\,MB for the block itself, and sending them would take 1.5\,ms at the
17.9\,GB/s that we measured between neighboring chips, whereas a chip computes them in about 0.3\,ms.

\subsection{Representation on the chips}
\label{sec:ozaki:representation}

\paragraph{Blocks.} A block is stored on the chips as two fp32 matrices, whose sum is its value. This \emph{double-fp32} format has about 48 bits of
precision, twice the 24 bits of fp32, against 53 for fp64, but it keeps the exponent range of fp32: the entries of the matrix and of its factors must
lie within this range. The diagonal blocks are factorized in fp64 on the CPU, which converts them from and to double-fp32.

\paragraph{Residues.} The FPU multiplies tiles exactly only if its operands are narrow: with the math fidelity HiFi2, hence in two passes
(Section~\ref{sec:background:blackhole}), it computes exact products of integers of 6 bits and a sign. The centered residues must therefore be in $[-63, 63]$, so that the moduli cannot exceed 127.
Moreover, the moduli must be pairwise coprime, and each of them costs one matrix product: we therefore take the largest possible ones, going down from 127, until their product is large enough. They do not have to be prime, since the Chinese remainder theorem only requires that no two of them have a common factor: for
instance, $126 = 2\cdot3^2\cdot7$ and $125 = 5^3$ are both in the list. With an inner
dimension of 8192, 19 moduli are necessary to keep at least the 53 bits of fp64 for each operand:
\begin{equation}
\begin{aligned}
  &127, 126, 125, 121, 113, 109, 107, 103, 101, 97, \\
  &89, 83, 79, 73, 71, 67, 61, 59, 53.
\end{aligned}
  \label{eq:moduli}
\end{equation}
The residues are stored in bfp8, and their products are accumulated in fp32, which represents all the integers up to $2^{24}$ exactly. As
$63^2 \cdot 4096 < 2^{24}$, the accumulation is exact up to an inner dimension of 4096; beyond that, the partial sum is reduced
modulo $m_t$ after each group of 4096 terms. Random matrices do not test this limit, because their residues have both signs and their sums remain small: therefore, our
tests also include matrices whose residues are all close to 63 modulo 127.

\paragraph{Reconstruction.} The reconstruction needs integers of more than 100 bits (Section~\ref{sec:background:ozaki}), whereas those of the SFPU have 32 bits.
We therefore use the fractional form of the Chinese remainder theorem: with
$r_t = P \bmod m_t$ and $y_t = (M/m_t)^{-1} \bmod m_t$,
\begin{equation}
  \frac{C'}{M} \equiv \sum_{t} r_t \, \frac{y_t}{m_t} \pmod 1 .
  \label{eq:fractional-crt}
\end{equation}
The constants $y_t/m_t$ are cut into five chunks of 13 bits and a remainder in fp32. The products of a chunk by the residues, which
are at most 64 in absolute value, are exact in fp32, and so are their sums over the 19 moduli, since $19 \cdot 2^{6} \cdot 2^{13} < 2^{24}$. The integer part of the sum is dropped, and the
rest is scaled and added to $C$ in double-fp32. All these steps, from the products of the FPU to the update of $C$, are in the same compute kernel, so that the
intermediate results never leave the SRAM of the core.

\paragraph{Accuracy.} The emulation does not reproduce the fp64 arithmetic of the IEEE~754 standard, and we need to distinguish four levels. The products of integers are exact, as long as the moduli are sufficient. The product
of two blocks is not, because their entries are first rounded to integers of $\beta$ bits, relatively to the scale of their row. The result is then rounded to double-fp32 when it is added to $C$, so that
the blocks have about 48 bits, whatever the accuracy of the product. Last, the accuracy of a factorization also depends on the numerical stability of the algorithm, in particular on its pivoting. In this paper, \emph{fp64-level accuracy} is therefore an
experimental statement: the errors measured on the final result are of the same order as those of a computation in fp64.

\subsection{From products to factorizations}
\label{sec:ozaki:factorizations}

The algorithms are given in Section~\ref{sec:algorithms}. In this section, we present four choices that we made to use the emulation efficiently in these
algorithms. The effect of the first two is measured in Figures~\ref{fig:gemm} and~\ref{fig:cholesky:ablation}, and that of the priorities in Figure~\ref{fig:cholesky:ablation}.

\emph{Long updates.} The cost of the reconstruction does not depend on the inner dimension $K$ of a product: in a Cholesky factorization, we measured that an update with $K=4096$ takes 1.83\,ms, only 1.9 times as long
  as with $K=1024$, for four times as many operations. The updates of several steps are therefore grouped into one task, with $K$ up to 8192.

  \emph{Shared scales.} In the Cholesky factorization, scales taken from the diagonal of $A$ let all the updates share the same
  residues, and save two moduli, because they give a tighter bound on the integers (Equation~\eqref{eq:diagonal-scales}).

  \emph{Work on each side.} The CPU factorizes and inverts the diagonal blocks in fp64, so that the triangular solves
  become products by the inverse, which the chips compute as the other updates.

  \emph{Priorities.} The tasks between a diagonal block and the next one go first, because the following steps depend on them. For the other updates,
  following the order of the columns looks natural but can fill the memory of the chips, because updates that are put off keep the residues they read alive: with the Cholesky factorization at $n=65\,536$, StarPU had to evict
  data to the host, and the factorization took 17\,\% longer.

\section{Algorithms}
\label{sec:algorithms}

In this section, we present the algorithms as we run them: first the products of matrix blocks (Section~\ref{sec:algorithms:product}), then the dense factorizations
(Section~\ref{sec:algorithms:dense}) and the sparse solvers (Section~\ref{sec:algorithms:sparse}), and last the scheduling problems that they raise (Section~\ref{sec:algorithms:scheduling}). Matrices are cut into square blocks of
order $n_b$ ($1024$ by default), stored in device memory in \emph{double-fp32}, the unevaluated sum of two fp32 numbers. In the comments, ``CPU'' and ``chip'' tell where a task
runs; every call in the bodies of Algorithms~\ref{alg:cholesky} and~\ref{alg:lu} is the submission of
one or several StarPU tasks, whose dependencies follow from the blocks they access.

\subsection{Block products}
\label{sec:algorithms:product}

The basic operation of our factorizations is the update of a block $C$ by a sum of products, $C \leftarrow C \pm \sum_b A_b B_b^T$, in which each term comes from a different step of the
factorization. Algorithm~\ref{alg:ozaki2} computes it with the Ozaki scheme II, in two procedures that are separate tasks, so that the result of the first one can be shared.

\textsc{Residues} prepares an operand. Each row is first scaled by a power of two and rounded, so that its entries become integers of $\beta$ bits and a sign, and these integers are then reduced
modulo each of the $r$ moduli $m_1, \dots, m_r$. As a block of the factor is read by many updates, this task runs only once per block and per chip that needs it.

\textsc{Update} computes the products. For each modulus, the FPU multiplies the residues of the $S$ blocks of a \emph{slab} and accumulates the products without any rounding error. The SFPU then
reduces the sum modulo $m_t$ and adds its contribution to $F$, which represents the exact result divided by the product of the moduli, $M = \prod_t m_t$, up to an integer
(Equation~\eqref{eq:fractional-crt}). Once all the moduli have been
processed, this integer is removed, and $F$ is scaled back and added to $C$. The cost of this reconstruction does not depend on $S$, which is why we group the blocks into slabs.

The number of bits $\beta$ is a compromise: a larger value makes the integers more accurate, but the entries of the exact result $C' = \sum_b A'_b {B'_b}^T$ must remain below $M/2$ in absolute
value, otherwise the residues no longer determine them. We therefore take the largest $\beta$ that satisfies this condition, with a safety margin.

\begin{algorithm}[tbp]
\caption{Update $C \leftarrow C \pm \sum_{b=1}^{S} A_b B_b^T$ with the Ozaki scheme II. Each product of
residues is exact.}
\label{alg:ozaki2}
\KwData{moduli $m_1,\dots,m_r$, $M=\prod_t m_t$, $y_t = (M/m_t)^{-1} \bmod m_t$; $\beta$}
\Proc{\Residues{$X$, $s$}}{
  \tcp{on the SFPU; $s_i$: power of two, bound of row $i$}
  \tcp{scale to integers of $\beta$ bits}
  $X'_{ij} \leftarrow \mathrm{round}(2^{\beta} X_{ij} / s_i)$\;
  \For{$t = 1,\dots,r$}{
    \tcp{reduce, store in bfp8}
    $X^{(t)} \leftarrow X' \bmod m_t$, in $[-63,63]$\;
  }
  \Return{$(X^{(1)},\dots,X^{(r)})$}\;
}
\Proc{\Update{$C$, $\pm$, $(A_b^{(t)})_{b,t}$, $s^A$, $(B_b^{(t)})_{b,t}$, $s^B$}}{
  $F \leftarrow 0$ \tcp*{fixed point, in several fp32 numbers}
  \For{$t = 1,\dots,r$}{
    \tcp{exact products, on the FPU}
    $P \leftarrow \sum_{b=1}^{S} A_b^{(t)} \bigl(B_b^{(t)}\bigr)^{T}$\;
    \tcp{reconstruction, on the SFPU}
    $F \leftarrow F + (P \bmod m_t)\, y_t / m_t$\;
  }
  \tcp{drop the integer part: $C' = M F$}
  $F \leftarrow F - \mathrm{round}(F)$\;
  \tcp{scale back, add in double-fp32}
  $C_{ij} \leftarrow C_{ij} \pm 2^{-2\beta} M F_{ij}\, s^A_i s^B_j$\;
}
\end{algorithm}

\subsection{Dense factorizations}
\label{sec:algorithms:dense}

Our dense factorizations share the same structure: they are \emph{tiled} and \emph{right-looking}. At each step $k$, the CPU factorizes in fp64 a diagonal block, or a whole panel for QR, then the
chips update the blocks that remain to be factorized, with emulated products. These updates represent most of the operations, and each of them ends with a reconstruction whose cost does not depend on
the number of products that it accumulates. We therefore group the steps into \emph{chunks}, and we delay the updates of the blocks that are beyond the current chunk: such a block receives the contributions of all the
steps of the chunk at once, in a single task.

The factorization of a diagonal block stays on the CPU because the Ozaki scheme emulates matrix products, whose operands are all known in advance: the conversions and the reconstruction are then shared by a large number of
operations. In contrast, when a block is factorized, each column depends on the previous ones, and requires divisions, as well as square roots for Cholesky or comparisons to choose the pivots for LU, which the scheme does not
provide. It would thus be a long sequence of small products, each of them paying for its own conversions and reconstruction, with little work to share between the 110 cores of a chip. These operations could also be written in double-fp32 on the SFPU, which
would avoid the round trip between the chip and the CPU. We chose not to do it because the columns depend on each other, so that the cores would have to synchronize at each column, whereas the CPU factorizes and inverts a block
of order 1024 in about 3\,ms, directly in fp64. Moreover, these blocks represent a very small part of the operations: with $N$ blocks per dimension, their share in a Cholesky factorization is
$1/N^2$, that is to say less than 0.1\,\% at $n = 32\,768$. The price of this choice is a round trip between the chip and the CPU at each step, during which the chips may have to wait, as we discuss in Section~\ref{sec:discussion}.

The result is a hybrid program, whose CPU tasks and chip tasks depend on each other in both directions: the updates of step $k$ need the diagonal block that the CPU has just factorized, and the CPU can only start the step $k+1$ when
the chips have updated the next diagonal block. This structure fits well in a programming model based on a directed acyclic graph (DAG) of tasks, such as the one of StarPU: we only describe the tasks and the data that they access, and the run-time environment deduces the
dependencies, which are the edges of the graph, moves the blocks between the memories, and lets the CPU factorize the next diagonal block while the chips are still computing the other updates of the previous steps.

\paragraph{Cholesky.} Algorithm~\ref{alg:cholesky} computes $A = LL^T$, where $A$ is symmetric positive definite and only its lower part is stored. At step $k$, the CPU factorizes the diagonal block
$A_{kk}$ (task \textsc{Potrf}) and computes the inverse of its factor, $V = L_{kk}^{-1}$. The blocks $L_{ik}$ of the panel are then obtained by products by $V^T$, which the chips compute with Algorithm~\ref{alg:ozaki2}, instead of triangular
solves. The CPU also converts the diagonal block from double-fp32 to fp64 before its factorization, and the results back afterwards. As the chips store a block by tiles, themselves divided into \emph{faces} of $16\times16$ values, we convert it
face by face, and only its lower triangle, instead of value by value.

The procedure \textsc{Trailing}($k_{\mathrm{first}}$, $k_{\mathrm{last}}$, $J$) applies the steps $k_{\mathrm{first}}$ to $k_{\mathrm{last}}$, both included, to the block columns of the set $J$, on the right of the panel. We use it with two levels of chunks: small chunks of $S$ steps are grouped into
large chunks of $S_2$ steps. Step $k$ immediately updates the block columns of its small chunk only, because the next steps need them. At the end of a small chunk, the contributions of its $S$ steps are
applied to the rest of the large chunk, and at the end of a large chunk, those of its $S_2$ steps are applied to all the remaining blocks. Therefore, the farther a block is from the current step, the longer its
updates are, and the fewer reconstructions it needs.

The sizes of the chunks are parameters, whose best values depend on the machine and on the matrix: longer chunks need fewer reconstructions, but the residues of all the blocks of a chunk have to stay in the memory of the chips until its end. To
give an order of magnitude, we used blocks of size $n_b=1024$, $S=4$ and $S_2=8$ in our evaluation, that is to say chunks of 4096 and 8192 columns. We measured that an update by 4096 columns takes only 1.9 times as long as an update by 1024 columns, and 4096 is
also the largest inner dimension for which the products are accumulated exactly without an intermediate reduction (Section~\ref{sec:ozaki:representation}). For the distant blocks, going up to 8192 columns is still worth it on large matrices: without this second
level, the factorization takes 8\,\% longer at $n=65\,536$, but only 2\,\% longer at $n=32\,768$ (Figure~\ref{fig:cholesky:ablation}). On smaller matrices, few blocks are beyond a large chunk, so that we use a single level, $S_2=S$.

\begin{algorithm}[tbp]
\caption{Tiled Cholesky factorization $A = LL^T$ with emulated fp64 products on the chips. $\mathrm{own}(i,j)$ is the chip that
updates block $(i,j)$; 2D reflected distribution.}
\label{alg:cholesky}
\KwIn{$A$, $N\times N$ blocks (lower part); chunks $S$ and $S_2$, $S \mid S_2$}
\KwOut{$L$, in place of $A$}
$d_i \leftarrow$ power of two above $\sqrt{a_{ii}}$, for each row $i$\;
\For{$k = 0,\dots,N-1$}{
  \tcp{diagonal block: on the CPU, in fp64}
  $L_{kk} \leftarrow \textsc{Potrf}(A_{kk})$;\ $V \leftarrow L_{kk}^{-1}$\;
  \For{$i = k+1,\dots,N-1$}{
    \tcp{panel: on the chip $\mathrm{own}(i,k)$, moduli $\mathcal{M}_p$}
    $L_{ik} \leftarrow A_{ik} V^T$\;
  }
  \tcp{on the chips: rest of the small chunk}
  \Trailing{$k$, $k$, $\{j : \lfloor j/S\rfloor = \lfloor k/S\rfloor\}$}\;
  \uIf{$(k+1) \bmod S_2 = 0$}{
    \tcp{on the chips: all the remaining blocks}
    \Trailing{$k+1-S_2$, $k$, all $j$}\;
  }
  \ElseIf{$(k+1) \bmod S = 0$}{
    \tcp{on the chips: rest of the large chunk}
    \Trailing{$k+1-S$, $k$, $\{j : \lfloor j/S_2\rfloor = \lfloor k/S_2\rfloor\}$}\;
  }
}
\Proc{\Trailing{$k_{\mathrm{first}}$, $k_{\mathrm{last}}$, $J$}}{
  \ForEach{$j \in J$, $j > k_{\mathrm{last}}$, and $i \ge j$}{
    $c \leftarrow \mathrm{own}(i,j)$\;
    \tcp{on the chip $c$: missing residues}
    \ForEach{$b = k_{\mathrm{first}},\dots,k_{\mathrm{last}}$ and $q \in \{i,j\}$}{
      \lIf{chip $c$ does not have $R_{qb}$}{$R_{qb} \leftarrow$ \Residues{$L_{qb}$, $d$}, with $\mathcal{M}_u$}
    }
    \tcp{on the chip $c$: a single task}
    \Update{$A_{ij}$, $-$, $(R_{ib})_{b}$, $d$, $(R_{jb})_{b}$, $d$}\;
  }
}
\end{algorithm}

The chip that updates the block $(i,j)$, denoted $\mathrm{own}(i,j)$, is given by a 2D distribution. The chips form a $2\times2$ grid, which follows the topology of the ring: with the grid~(\ref{eq:ring-grid}) of
Section~\ref{sec:fabric}, the chips of a row, and those of a column, are neighbors. A block $L_{ik}$ is needed by the chips that update the row $i$ and by those that update the column $i$, so that about three quarters of the volume exchanged goes directly over the Ethernet links,
and only the copies between opposite chips go through the host, or through a neighbor that already has the block. The rows and columns of this grid then receive the rows and columns of blocks in the order $0, 1, 1, 0$, which we call \emph{reflected}, instead of the
order $0, 1, 0, 1$ of the usual cyclic distribution. This second choice does not depend on the ring: it aims at balancing the load, but it has no measurable effect on the final version
(Figure~\ref{fig:cholesky:ablation}). A chip computes the residues $R_{qb}$ of a block $L_{qb}$ before the first of its updates that reads this block, and keeps them for the following ones.

These residues can be shared because all the updates use the same scales, which come from the diagonal of $A$. Since $\sum_j l_{ij}^2 = a_{ii}$, with
$d_i$ a power of two such that $d_i > \sqrt{a_{ii}}$, we have $|l_{ij}| < d_i$ and, by the Cauchy--Schwarz inequality,
\begin{equation}
  \Bigl|\sum_{k} l_{ik}\, l_{jk}\Bigr| \le \sqrt{a_{ii}\, a_{jj}} < d_i d_j
  \label{eq:diagonal-scales}
\end{equation}
over any range of $k$. Bounding the integers of the scheme II with this inequality is suggested in~\cite{ozaki2026scheme2}: here, we apply it to the factor and to the diagonal of $A$. The scales are thus
known before the factorization, and the bound on the integers does not depend on the inner dimension, so that fewer moduli are enough: the updates use a set $\mathcal{M}_u$ of 17 moduli. On the other hand, the panels use a set $\mathcal{M}_p$ of 19
moduli, because their operand $L_{kk}^{-1}$ has no such bound.

Last, the tasks that lead from a diagonal block to the next one, namely \textsc{Potrf}, the block $L_{k+1,k}$ and the update of $A_{k+1,k+1}$, have the highest priority, because all the following steps depend on them. The rest of the panel
and the updates of the next panel come just after.

\paragraph{LU.} Algorithm~\ref{alg:lu} factorizes a general matrix, which raises a difficulty that Cholesky does not have: pivoting. Partial pivoting looks for the pivot in a whole column and exchanges rows, which would
move data between the chips at every step. We avoid these exchanges with the \emph{random butterfly transformation}, proposed in~\cite{parker1995butterfly} and used for dense linear systems in~\cite{baboulin2013randomization}: the matrix is first multiplied on both sides by random \emph{butterfly} matrices, $G$ and $H$, which
are structured and thus cheap to apply. Pivoting is then restricted to the diagonal blocks, inside which the CPU does it without involving the chips; $Q_k$ is the permutation of step $k$.

The CPU also computes the inverses of the two factors of the diagonal block, with which the chips compute the blocks of $L$ below it and those of $U$ on its right. As our products have the form $XY^T$, with both
operands scaled by row, the blocks above the diagonal are stored transposed: with $W_{jk} = U_{kj}^T$, the update $A_{ij} - L_{ik} U_{kj}$ becomes $A_{ij} - L_{ik} W_{jk}^T$.

\begin{algorithm}[tbp]
\caption{Tiled LU factorization with random butterflies and pivoting inside the diagonal blocks.}
\label{alg:lu}
\KwIn{$A$, $N\times N$ blocks; chunk $S$}
\KwOut{$L$, $W = U^T$, $Q = \mathrm{diag}(Q_k)$ with $(G^T A H)\,Q = LU$}
\tcp{on the CPU}
$A \leftarrow G^T A H$, with $G$, $H$ random butterflies of depth 2\;
\For{$k = 0,\dots,N-1$}{
  \tcp{diagonal block: on the CPU, in fp64}
  factorize $A_{kk} Q_k = L_{kk} U_{kk}$, with partial pivoting\;
  compute $L_{kk}^{-1}$ and $Q_k U_{kk}^{-1}$\;
  \For{$i = k+1,\dots,N-1$}{
    \tcp{panels: on the chips, scheme I}
    $L_{ik} \leftarrow A_{ik}\, (Q_k U_{kk}^{-1})$\;
    $W_{ik} \leftarrow A_{ki}^T\, L_{kk}^{-T}$\;
  }
  \tcp{first step of the next chunk}
  $e \leftarrow (\lfloor k/S \rfloor + 1)\,S$\;
  \tcp{blocks of the chunk: on the chips, scheme I}
  \ForEach{$(i,j)$ with $i,j > k$ and $\min(i,j) < e$}{
    \leIf{$i \ge j$}{$A_{ij} \leftarrow A_{ij} - L_{ik} W_{jk}^T$}{$A_{ij}^T \leftarrow A_{ij}^T - W_{jk} L_{ik}^T$}
  }
  \If{$k + 1 = e$}{
    \tcp{other blocks: on the chips, scheme II}
    \ForEach{$(i,j)$ with $i,j \ge e$}{
      \lIf{$i \ge j$}{$A_{ij} \leftarrow A_{ij} - \sum_{b=e-S}^{k} L_{ib} W_{jb}^T$}
      \lElse{$A_{ij}^T \leftarrow A_{ij}^T - \sum_{b=e-S}^{k} W_{jb} L_{ib}^T$}
    }
  }
}
\end{algorithm}

The updates are delayed with a single level of chunks, in which $e$ denotes the first step of the next chunk: the blocks that have their row or their column before $e$ are updated immediately, and the others at the end of the chunk. The factors of LU have no bound similar
to~(\ref{eq:diagonal-scales}). Therefore, their scales are computed from the blocks themselves, for each chunk, and the updates at the end of a chunk use the scheme II with 19 moduli. The panels and the updates inside a chunk
still use the scheme I: the inner dimension of their products is that of a single block, so that the scheme II, which would pay for a whole reconstruction for each of them, has less to gain there (we measured a factor of 1.7 to 1.9 for the matrix product with our current kernels, against about four with
an inner dimension of 8192, Section~\ref{sec:evaluation:gemm}). Using it there too is a possible improvement, which we have not evaluated.

\paragraph{QR.} Our QR factorization is based on Householder reflectors, and does not need any pivoting. At step $k$, the CPU factorizes in fp64 the panel $k$, over its whole height, which gives $R_{kk}$ and the reflectors
$I - V_k T_k V_k^T$, with $V_k$ unit lower trapezoidal and $T_k$ upper triangular. Algorithm~\ref{alg:qr} is the work of the chips: it applies the reflectors of a chunk, from its first panel $k_{\mathrm{first}}$ to its last panel $k_{\mathrm{last}} = k_{\mathrm{first}} + S - 1$, to a block column $j$. For the same
reason as in LU, the blocks are stored transposed, $B_{ij} = A_{ij}^T$.

For each panel $b$, $Z_b$ is the product of the block column by $V_b$. The block column itself is not modified before the end of the chunk: instead, the effect of each previous panel $a$ of the chunk is subtracted from $Z_b$, by means of the
small product $V_a^T V_b$. $Z_b$ is then multiplied by $T_b$, which gives $W_b$, and a last series of products applies all the panels of the chunk to the block column at once. In this way, the residues of the block column are computed only once per
chunk.

\begin{algorithm}[tbp]
\caption{Update of the block column $j$ by the panels $k_{\mathrm{first}},\dots,k_{\mathrm{last}}$ of the tiled QR factorization. All the products use the Ozaki scheme II on the chip
that owns the column; sums over $i$ start at the first block row of the panel.}
\label{alg:qr}
\KwIn{$B_{ij} = A_{ij}^T$; $V_b$, $T_b$ for $b = k_{\mathrm{first}},\dots,k_{\mathrm{last}}$, factored on the CPU by \texttt{dgeqrt3}}
\tcp{once for all the panels of the chunk}
compute the residues of $B_{ij}$ for $i \ge k_{\mathrm{first}}$\;
\For{$b = k_{\mathrm{first}},\dots,k_{\mathrm{last}}$}{
  \tcp{by slabs of 8 blocks}
  $Z_b \leftarrow \sum_{i} B_{ij} V_{ib}$\;
  \lFor{$a = k_{\mathrm{first}},\dots,b-1$}{$Z_b \leftarrow Z_b - W_a\,(V_a^T V_b)$}
  $W_b \leftarrow Z_b T_b$\;
}
\lForEach{$i \ge k_{\mathrm{first}}$}{$B_{ij} \leftarrow B_{ij} - \sum_{b} W_b V_{ib}^T$}
\end{algorithm}

As $Z_b$ is a sum over all the rows, each chip owns whole block columns, distributed cyclically, so that this sum does not require any communication. The residues of a whole block column take a lot of memory, for instance 877\,MB at $n=32\,768$: they are therefore stored in buffers that the next
columns reuse.

\paragraph{fp32 factorization with refinement.} Algorithm~\ref{alg:refinement} is the alternative with which we compare the emulation in Section~\ref{sec:evaluation:refinement}. The matrix is first scaled by a diagonal matrix $D$ of powers of
two, then the chips factorize it in fp32. If the rounding errors make this factorization fail, it is started again with a shift $\sigma$ added to the diagonal, which is increased until the factorization succeeds.

The CPU then recovers the accuracy of fp64. Each iteration of the refinement computes the residual in fp64 and corrects the solution with the fp32 factors, as long as the backward error $\eta$ is divided by at least 4. When the convergence is slower, GMRES-IR~\cite{carson2018three}
takes over: the correction is computed by GMRES, preconditioned by the same factors. Both loops stop when the backward error is at most $2u$, where $u = 2^{-53}$ is the unit roundoff of fp64.

\begin{algorithm}[tbp]
\caption{Solution of $AX = B$ with an fp32 Cholesky factorization and refinement. $\eta(X)$ is the largest backward error over the
columns, $u = 2^{-53}$.}
\label{alg:refinement}
$D \leftarrow$ powers of two such that $DAD$ has a diagonal close to 1\;
$LL^T \leftarrow DAD + \sigma I$ in fp32, $\sigma = 0$, increased if it fails \tcp*{chips, CPU}
$X \leftarrow 0$;\ $\eta' \leftarrow \infty$\;
\Repeat(\tcp*[f]{iterative refinement, CPU}){50 corrections are done}{
  $R \leftarrow B - AX$ \tcp*{fp64}
  \lIf{$\eta(X) \le 2u$}{\Return{$X$}}
  \lIf{$\eta(X) > \eta'/4$}{\textbf{break}}
  $\eta' \leftarrow \eta(X)$;\ $X \leftarrow X + D\,(LL^T)^{-1} D\,R$ \tcp*{solves in fp32}
}
\Repeat(\tcp*[f]{GMRES-IR, CPU, fp64}){$\eta(X) \le 2u$ or no further progress}{
  solve $A\,\Delta = B - AX$ by GMRES preconditioned by $D\,(LL^T)^{-1} D$;\ $X \leftarrow X + \Delta$\;
}
\end{algorithm}

\subsection{Sparse solvers}
\label{sec:algorithms:sparse}

\paragraph{Conjugate gradient.} Algorithm~\ref{alg:cg} solves 32 systems with the same matrix and different right-hand sides at once, with one independent CG
per column: the scalars are vectors of 32 values. This is not a block CG, in which the systems would share their search directions: they only share the products by the matrix, which is thus read once per product for the 32 columns. The rows of $A$ are distributed over the chips, and only the parts of $P$
that neighbors read are exchanged at each product. The iteration is in double-fp32, whereas the preconditioner, a factorized sparse
approximate inverse $G^TG \approx A^{-1}$~\cite{kolotilina1993fsai}, is applied in fp32; it is computed for the diagonal block of each chip, so that applying it does
not exchange any data. From time to time, the residual is replaced by the true one, computed in fp64 on the CPU, as in residual
replacement strategies~\cite{vandervorst2000replacement}; the directions are kept, so that the convergence of CG is not lost.

\begin{algorithm}[tbp]
\caption{Preconditioned CG in double-fp32 with residual replacement in fp64, for 32 right-hand sides. Products and divisions by $\alpha$,
$\beta$, $\rho$ are column by column.}
\label{alg:cg}
\KwIn{$A$ scaled to a unit diagonal, $B$, $G$, tolerance $\tau$, decrease per pass $\theta = 10^{-6}$}
$X \leftarrow 0$ (fp64);\ $P \leftarrow 0$;\ keep $\leftarrow$ false\;
\While{true}{
  $R \leftarrow B - AX$ \tcp*{CPU, fp64}
  \lIf{$\|R\| < \tau \|B\|$, or backward error at the level of fp64, or stagnation}{\Return{$X$}}
  $Z \leftarrow G^T (G R)$;\ $\rho \leftarrow \langle R, Z\rangle$ \tcp*{chips; $G$ in fp32}
  \leIf{keep}{$\beta \leftarrow \rho / \rho'$}{$\beta \leftarrow 0$}
  $P \leftarrow Z + \beta P$;\ $\Delta \leftarrow 0$;\ $\gamma \leftarrow \theta\,\|R\|$\;
  \Loop(\tcp*[f]{chips, double-fp32}){
    $Q \leftarrow A P$;\ $\alpha \leftarrow \rho / \langle P, Q\rangle$ \tcp*{SpMM, halo of $P$ exchanged}
    $\Delta \leftarrow \Delta + \alpha P$;\ $R \leftarrow R - \alpha Q$\;
    $Z \leftarrow G^T (G R)$;\ $\rho' \leftarrow \rho$;\ $\rho \leftarrow \langle R, Z\rangle$\;
    \lIf{$\|R\| < \gamma$, or accuracy of double-fp32 reached, or pass too long}{\textbf{break}}
    $\beta \leftarrow \rho / \rho'$;\ $P \leftarrow Z + \beta P$\;
  }
  keep $\leftarrow$ ($\|R\| < \gamma$)\;
  $X \leftarrow X + \Delta$ \tcp*{CPU, fp64}
}
\end{algorithm}

The directions are also dropped when the true residual is more than twice the one given by the recurrence.

\paragraph{Sparse Cholesky.} Algorithm~\ref{alg:multifrontal} is a multifrontal factorization~\cite{duff1983multifrontal}, whose
ordering, symbolic analysis and triangular solves are those of CHOLMOD~\cite{chen2008cholmod}. Each supernode $s$, with $w$ pivots and $u$ rows below them,
has a dense front of order $m = w + u$. The fronts are processed following the elimination tree, as soon as
those of their children are done. The largest ones are factored on the chips by Algorithm~\ref{alg:cholesky}, stopped after the pivots; the others stay
on the CPU.

\begin{algorithm}[tbp]
\caption{Multifrontal Cholesky factorization with the large fronts on the chips. $\oplus$ adds the update of a child at the positions of its rows and
columns in the front.}
\label{alg:multifrontal}
\KwIn{sparse $A$ scaled to a unit diagonal, supernodes and elimination tree; thresholds $m_0 = 8192$, $w_0 = 1024$}
\ForEach{supernode $s$ whose children are done, in parallel}{
  $F_1 \leftarrow$ entries of $A$ in the $w$ columns of $s$ ($m \times w$)\;
  \lForEach{child $c$ of $s$}{$F_1 \leftarrow F_1 \oplus U_c$ (its columns among the pivots)}
  \eIf{$m \ge m_0$ and $w \ge w_0$}{
    convert $F_1$ to double-fp32 blocks \tcp*{CPU}
    \Begin(\tcp*[f]{at the same time}){
      \textbf{chips:} factor $F_1 \rightarrow \bigl(\begin{smallmatrix} L_{1}\\ L_{2} \end{smallmatrix}\bigr)$ and compute
      $T \leftarrow L_2 L_2^T$ from zero (Alg.~\ref{alg:cholesky})\;
      \textbf{CPU:} $U_s \leftarrow 0$; \lForEach{child $c$}{$U_s \leftarrow U_s \oplus U_c$ (the other columns)}
    }
    $U_s \leftarrow U_s - T$ \tcp*{CPU, fp64, each block as it arrives}
  }{
    factor $F_1 \rightarrow \bigl(\begin{smallmatrix} L_{1}\\ L_{2} \end{smallmatrix}\bigr)$ by panels \tcp*{CPU, fp64}
    \ForEach(\tcp*[f]{one pass, in the cache}){tile $(i,j)$ of $U_s$, $i \ge j$}{
      $U_s^{ij} \leftarrow 0$; \lForEach{child $c$}{$U_s^{ij} \leftarrow U_s^{ij} \oplus U_c$}
      $U_s^{ij} \leftarrow U_s^{ij} - L_2^{i} (L_2^{j})^T$\;
    }
  }
  free $U_c$ for every child $c$ of $s$\;
}
\end{algorithm}

The bound~(\ref{eq:diagonal-scales}) still holds in a front, with the diagonal of the whole matrix $A$ and not that of the front: the scales are all
the same, since $A$ has a unit diagonal. A front whose number of pivots is not a multiple of $n_b$ is
completed by rows and columns of the identity before its pivots, so that $T$ starts at a block boundary.

\subsection{Scheduling challenges}
\label{sec:algorithms:scheduling}

The algorithms of this section give the run-time environment graphs of tasks, but executing these graphs efficiently on our platform raises several scheduling problems, which come from the hybrid nature of the programs,
from the emulation, and from the in-order queues of the chips. In this section, we present these problems and how we address them, with the dense factorizations as examples, because this is where we measured them.

\paragraph{A critical path that alternates between the CPU and the chips.} The longest chain of dependencies goes through the CPU and a chip at every step, so that a delay on either side postpones all the following steps. The chips
have enough other updates to compute in the meantime on large matrices, but not on small ones: at $n=16\,384$, they are idle 45\,\% of the time (Section~\ref{sec:evaluation:scaling}). This is the reason why we give the highest priority to the tasks of this path. However, we measured that removing this priority from the final version of the
Cholesky factorization does not make it slower at $n=32\,768$ nor at $n=65\,536$ (Figure~\ref{fig:cholesky:ablation}), and we did not repeat this measurement on smaller matrices, for which the critical path matters the most. Moreover, the CPU factorizes the diagonal blocks with several threads, on the same cores as the threads of StarPU that drive the chips, so that using all the cores for the factorization can slow down the submission of work to the chips.

\paragraph{Progress against memory.} Computing first the updates that are the closest to the diagonal makes the critical path progress faster, but it puts off the distant updates, whose residues must stay in the memory of the chips until they have been
read. The emulation makes this problem worse, since the residues of a block are more than three times larger than the block itself. When we ordered all the updates by column in the Cholesky factorization at $n=65\,536$, the memory of a chip was full and StarPU had to evict data to the host,
hence the transfers between the host and the chips increased by 24\,\% and the factorization took 17\,\% longer. At $n=32\,768$, where all the data fits in the memory of the chips, this order is 2\,\% faster. We therefore only give a priority to the critical path and to the next panel, and
all the other updates have the same one.

\paragraph{Urgent tasks and ready tasks.} The most urgent task is not always the best one to start, because its data may still be on its way from another chip or from the host. As a chip executes its tasks in order, the tasks that follow it have to wait, even if their data is already there. In our traces at $n=65\,536$, the chips are idle for 1.6\,s out of 7.3\,s on average when the tasks start in the order of their priorities, and for only 0.5\,s out of 6.2\,s when the ready tasks start first. Starting the ready tasks first
(Section~\ref{sec:driver:datafirst}) is the improvement that has the largest effect in our ablation study: without it, the final version takes 23\,\% longer at $n=32\,768$ and 17\,\% longer at $n=65\,536$ (Figure~\ref{fig:cholesky:ablation}).

\paragraph{Size of the tasks.} Grouping the updates into chunks makes the chips more efficient, but it also gives the scheduler fewer and longer tasks, and the distant updates only become available at the end of a chunk. Two levels of chunks
are a compromise: the blocks that are needed soon are updated by short tasks, and the others by long ones.

\paragraph{Choice of the processing unit.} In our dense factorizations, the chip of a task is the one that owns the block it writes, and StarPU only chooses the order of the tasks on each chip. A dynamic choice could balance the load better, but it is more difficult here than
with native arithmetic: the cost of an update on a chip depends not only on where its blocks are, but also on whether their residues have already been computed there, since moving an update to another chip can require additional copies and
conversions. A scheduler would therefore need to know the cost of the conversions, the memory taken by the residues, and the position of the chips on the ring. We have not evaluated such a scheduler, and we leave it for future work.
The sparse Cholesky factorization also has to choose between the CPU and the chips for each front. This choice is made by our program too, with fixed thresholds on the size of the front and on its number of pivots (Algorithm~\ref{alg:multifrontal}), because small fronts do not
give the chips enough work to compensate for the conversions and the transfers.

\section{Evaluation}
\label{sec:evaluation}

In this section, we evaluate the performance and the accuracy of our algorithms. We first describe the platform and the method
(Section~\ref{sec:evaluation:setup}). Then we present the results of the dense kernels: the matrix product (Section~\ref{sec:evaluation:gemm}) and the Cholesky, LU and QR
factorizations (Sections~\ref{sec:evaluation:cholesky} to~\ref{sec:evaluation:qr}). We compare emulation with iterative refinement in
Section~\ref{sec:evaluation:refinement}, and we study the direct transfers and the scaling in Section~\ref{sec:evaluation:scaling}. Last, we present the
results of the sparse kernels and solvers (Section~\ref{sec:evaluation:sparse}).

\subsection{Platform and method}
\label{sec:evaluation:setup}

\paragraph{Platform.} The machine is a Tenstorrent QuietBox~2, a workstation that contains two p300c cards with two Blackhole chips each, an AMD Ryzen~7
9700X processor with 8 cores, and 256\,GB of RAM. The Ethernet links of the four chips form the ring $0$--$1$--$2$--$3$--$0$, with two links between neighbors. We use TT-Metalium 0.82.0 and our branch of StarPU, and the CPU references use OpenBLAS on 8 threads. As this is a desktop processor,
the speedups over it say what the chips bring to this machine, not how they compare with a server-grade CPU: we had no access to
fp64 GPUs or server-grade CPUs for this paper.

\paragraph{Software.} The machine runs Ubuntu~24.04. The programs that run on the CPU are compiled with GCC~13.3 and \texttt{-O2}, the default level of StarPU, except the sparse Cholesky factorization, which also uses \texttt{-march=native} for its kernels
on the CPU. The kernels that run on the chips are compiled separately, during the execution, by the compiler that TT-Metalium provides for the RISC-V processors of the Tensix cores, and we keep its default levels: \texttt{-O3} for the compute
kernels and \texttt{-O2} for the data-movement ones. The references are OpenBLAS~0.3.26, PETSc~3.19.6, CHOLMOD from SuiteSparse~7.6.1 and MUMPS~5.9.1. Our branch of StarPU, with the driver and sample programs, is available at \url{https://framagit.org/ParallETS/starpu}, in the branch \texttt{tt-driver}. The programs that we evaluate here are
available at \url{https://framagit.org/ParallETS/tt-linalg}, with the scripts of the experiments.

\paragraph{Matrices.} The dense matrices are random, with fixed seeds. For Cholesky, $A = \frac{1}{m} RR^T + \delta I$, where $R$ is an $n \times m$ matrix with entries uniform in $[-1,1]$ and $m=4096$, or $n$ if it is smaller, and where
$\delta$ is chosen from an estimate of the largest eigenvalue to obtain approximately the requested condition number, $10^6$ unless stated otherwise. For LU and QR, the entries of $A$ are uniform in $[-1,1]$.
The sparse matrices come from the SuiteSparse Matrix Collection~\cite{davis2011suitesparse}. We use 19 of them for the products: \texttt{apache2}, \texttt{cant}, \texttt{consph}, \texttt{cop20k\_A}, \texttt{Dubcova3}, \texttt{ecology2}, \texttt{G2\_circuit}, \texttt{mac\_econ\_fwd500}, \texttt{mc2depi}, \texttt{parabolic\_fem}, \texttt{pdb1HYS}, \texttt{pwtk}, \texttt{rma10}, \texttt{scircuit}, \texttt{shipsec1}, \texttt{thermal1}, \texttt{thermal2}, \texttt{tmt\_sym} and \texttt{webbase-1M}. The conjugate gradient
is only run on the 13 that are symmetric positive definite, whose estimated condition numbers are given in Figure~\ref{fig:cg}, and the sparse Cholesky factorization is also evaluated on 3D Laplacians, which we generate.

\paragraph{Errors.} All the errors are computed in fp64 on the CPU. As computing $A - LL^T$ entirely would take as many operations as a matrix product, we estimate the relative error of the factorizations: for Cholesky and LU, the norms are
restricted to columns drawn at random, 64 for Cholesky and 32 for LU, and for QR, $\|E\|_F$ is estimated from the products of $E$ by 8 random vectors with normal entries. These
estimates give the order of magnitude of the error, not a bound. On the other hand, the backward error of a solution, $\|b-Ax\|_\infty/(\|A\|_\infty\|x\|_\infty+\|b\|_\infty)$, is computed with the whole matrix.

\paragraph{Times.} Each configuration is run four times: the first run, which may compile kernels, is discarded, and we give the median of the three others. We did not run other programs at the same time, except for
the routine programs of the operating system, and a run starts only when these use less than 30\,\% of a core, and is dropped if they use more at its end. The
block size is 1024, and the times of the dense operations start when the matrices are in the memory of the chips, whereas transfers from and to the host are
given separately. Only the comparison of emulation with refinement (Section~\ref{sec:evaluation:refinement}) includes the copy of $A$ to the chips, for both approaches. We measured that copying $A$ from the host takes 0.29\,s for Cholesky, which only needs its lower triangle, and 0.55 to 0.57\,s for LU and QR at $n=32\,768$, and four times longer when $n$ doubles.

\paragraph{Traces.} We explain some of the results with execution traces. For the matrix product and the Cholesky and QR factorizations, we instrumented our code to produce measurement traces, which give the processing unit, the
start and the end of each task, as measured by the task profiling of StarPU. For the LU factorization and the comparison with refinement, we used the instrumentation of StarPU itself, which produces traces in the FxT
format~\cite{danjean2005fxt}. StarPU can also be interfaced with other performance analysis tools, such as APEX, through the TaskStubs plugin interface~\cite{huck2025taskstubs}. As a chip executes the tasks of its queue in order, we consider that a task starts when the previous one ends, if it was already in the queue. The traced runs are separate from those that give the times.

\subsection{Matrix product}
\label{sec:evaluation:gemm}

\begin{figure*}[tbp]
\centering
\begin{tikzpicture}[x=1mm,y=1mm,font=\footnotesize]
\definecolor{bars1}{HTML}{F47230}
\definecolor{bara}{HTML}{84B9F3}
\definecolor{barb}{HTML}{257DE0}
\definecolor{barc}{HTML}{0F4A96}
\definecolor{barcpu}{HTML}{8A8A8A}
\definecolor{barn1}{HTML}{7FD6C4}
\definecolor{barn2}{HTML}{00806A}
\definecolor{bars1l}{HTML}{FBC4A4}
\fill[bars1] (0,44) rectangle +(2.4,2.4); \node[anchor=west,inner sep=1.5pt] at (2.6,45.2) {Scheme I};
\fill[bara] (22,44) rectangle +(2.4,2.4); \node[anchor=west,inner sep=1.5pt] at (24.6,45.2) {Scheme II, $K=1024$};
\fill[barb] (58,44) rectangle +(2.4,2.4); \node[anchor=west,inner sep=1.5pt] at (60.6,45.2) {Scheme II, $K=4096$};
\fill[barc] (94,44) rectangle +(2.4,2.4); \node[anchor=west,inner sep=1.5pt] at (96.6,45.2) {Scheme II, $K=8192$};
\fill[barcpu] (130,44) rectangle +(2.4,2.4); \node[anchor=west,inner sep=1.5pt] at (132.6,45.2) {OpenBLAS, 8 threads};
\node[anchor=west,inner sep=0pt] at (0,39) {Speed (TFlop/s)};
\draw[black!50,line width=0.5pt] (5,0) -- (112,0); \node[anchor=east,inner sep=1.5pt] at (5,0) {0};
\draw[black!14,line width=0.3pt] (5,7.72727) -- (112,7.72727); \node[anchor=east,inner sep=1.5pt] at (5,7.72727) {5};
\draw[black!14,line width=0.3pt] (5,15.4545) -- (112,15.4545); \node[anchor=east,inner sep=1.5pt] at (5,15.4545) {10};
\draw[black!14,line width=0.3pt] (5,23.1818) -- (112,23.1818); \node[anchor=east,inner sep=1.5pt] at (5,23.1818) {15};
\draw[black!14,line width=0.3pt] (5,30.9091) -- (112,30.9091); \node[anchor=east,inner sep=1.5pt] at (5,30.9091) {20};
\node[anchor=base] at (22.8333,-4) {$n=8192$};
\fill[bars1] (7.133,0) rectangle +(5.8,5.412); \node[anchor=south,inner sep=1.2pt,font=\scriptsize] at (10.033,5.412) {3.5};
\fill[bara] (13.533,0) rectangle +(5.8,9.235); \node[anchor=south,inner sep=1.2pt,font=\scriptsize] at (16.433,9.235) {6.0};
\fill[barb] (19.933,0) rectangle +(5.8,20.723); \node[anchor=south,inner sep=1.2pt,font=\scriptsize] at (22.833,20.723) {13.4};
\fill[barc] (26.333,0) rectangle +(5.8,23.277); \node[anchor=south,inner sep=1.2pt,font=\scriptsize] at (29.233,23.277) {15.1};
\fill[barcpu] (32.733,0) rectangle +(5.8,1.285); \node[anchor=south,inner sep=1.2pt,font=\scriptsize] at (35.633,1.285) {0.83};
\node[anchor=base] at (58.5,-4) {$n=16\,384$};
\fill[bars1] (42.800,0) rectangle +(5.8,6.780); \node[anchor=south,inner sep=1.2pt,font=\scriptsize] at (45.700,6.780) {4.4};
\fill[bara] (49.200,0) rectangle +(5.8,10.032); \node[anchor=south,inner sep=1.2pt,font=\scriptsize] at (52.100,10.032) {6.5};
\fill[barb] (55.600,0) rectangle +(5.8,25.081); \node[anchor=south,inner sep=1.2pt,font=\scriptsize] at (58.500,25.081) {16.2};
\fill[barc] (62.000,0) rectangle +(5.8,29.172); \node[anchor=south,inner sep=1.2pt,font=\scriptsize] at (64.900,29.172) {18.9};
\fill[barcpu] (68.400,0) rectangle +(5.8,1.322); \node[anchor=south,inner sep=1.2pt,font=\scriptsize] at (71.300,1.322) {0.86};
\node[anchor=base] at (94.1667,-4) {$n=32\,768$};
\fill[bars1] (78.467,0) rectangle +(5.8,7.938); \node[anchor=south,inner sep=1.2pt,font=\scriptsize] at (81.367,7.938) {5.1};
\fill[bara] (84.867,0) rectangle +(5.8,10.367); \node[anchor=south,inner sep=1.2pt,font=\scriptsize] at (87.767,10.367) {6.7};
\fill[barb] (91.267,0) rectangle +(5.8,27.229); \node[anchor=south,inner sep=1.2pt,font=\scriptsize] at (94.167,27.229) {17.6};
\fill[barc] (97.667,0) rectangle +(5.8,32.071); \node[anchor=south,inner sep=1.2pt,font=\scriptsize] at (100.567,32.071) {20.8};
\fill[barcpu] (104.067,0) rectangle +(5.8,1.323); \node[anchor=south,inner sep=1.2pt,font=\scriptsize] at (106.967,1.323) {0.86};
\node[anchor=west,inner sep=0pt] at (117,39) {Error at $n=32\,768$};
\draw[black!50,line width=0.5pt] (122,0) -- (170,0); \node[anchor=east,inner sep=1.5pt] at (122,0) {0};
\draw[black!14,line width=0.3pt] (122,8.94737) -- (170,8.94737); \node[anchor=east,inner sep=1.5pt] at (122,8.94737) {2};
\draw[black!14,line width=0.3pt] (122,17.8947) -- (170,17.8947); \node[anchor=east,inner sep=1.5pt] at (122,17.8947) {4};
\draw[black!14,line width=0.3pt] (122,26.8421) -- (170,26.8421); \node[anchor=east,inner sep=1.5pt] at (122,26.8421) {6};
\node[anchor=base] at (134,-4) {mean};
\fill[bars1] (123.300,0) rectangle +(4.9,4.205); \node[anchor=south,inner sep=1.2pt,font=\scriptsize] at (125.750,4.205) {0.94};
\fill[bara] (128.800,0) rectangle +(4.9,1.074); \node[anchor=south,inner sep=1.2pt,font=\scriptsize] at (131.250,1.074) {0.24};
\fill[barb] (134.300,0) rectangle +(4.9,0.671); \node[anchor=south,inner sep=1.2pt,font=\scriptsize] at (136.750,0.671) {0.15};
\fill[barc] (139.800,0) rectangle +(4.9,0.537); \node[anchor=south,inner sep=1.2pt,font=\scriptsize] at (142.250,0.537) {0.12};
\node[anchor=base] at (158,-4) {maximum};
\fill[bars1] (147.300,0) rectangle +(4.9,31.316); \node[anchor=south,inner sep=1.2pt,font=\scriptsize] at (149.750,31.316) {7.0};
\fill[bara] (152.800,0) rectangle +(4.9,7.605); \node[anchor=south,inner sep=1.2pt,font=\scriptsize] at (155.250,7.605) {1.7};
\fill[barb] (158.300,0) rectangle +(4.9,4.921); \node[anchor=south,inner sep=1.2pt,font=\scriptsize] at (160.750,4.921) {1.1};
\fill[barc] (163.800,0) rectangle +(4.9,4.474); \node[anchor=south,inner sep=1.2pt,font=\scriptsize] at (166.250,4.474) {1.0};
\end{tikzpicture}
\caption{fp64 matrix product on four chips. Left: speed, for $2n^3$ operations; scheme II uses 19 moduli. Right: error, in units of
$2^{-53} \sum_k |a_{ik} b_{jk}|$. Spread of the three runs: below 1\,\%, except scheme I at $n = 8192$ (3\,\%).}
\label{fig:gemm}
\end{figure*}
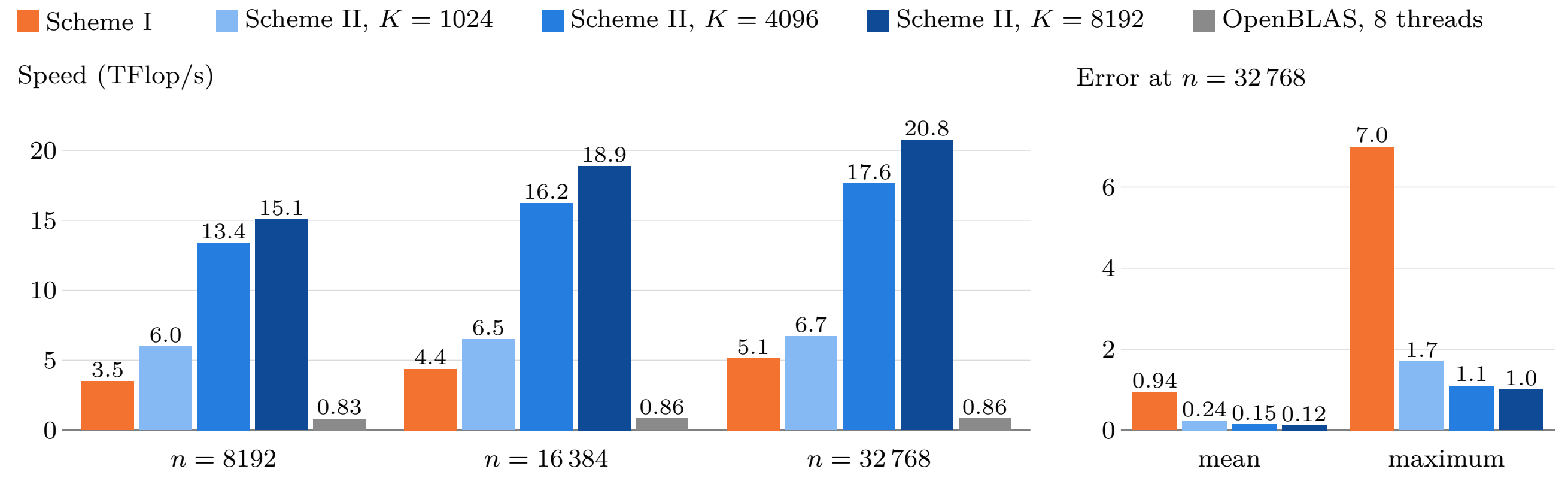

Figure~\ref{fig:gemm} gives the speed of $C = AB^T$ with random entries in $[-1,1]$. With one block of the inner dimension
per task ($K = 1024$), our first version of scheme II is only 1.3 to 1.7 times faster than scheme I, because each task pays for a reconstruction.
The step from $K=1024$ to $K=4096$ combines two effects. First, we improved the kernels: the second operand
is read by the other data-movement processor, through the other NoC, and a block uses all 110 cores. We measured that, with $K=1024$, these improvements alone
reduce the time from 10.49 to 7.92\,s at $n=32\,768$, which makes scheme II 1.7 times faster than scheme I. Second, grouping four blocks per task
reduces it further to 3.99\,s, since a reconstruction is then shared by four times as many products. At $n = 32\,768$, the final version
runs at 20.8\,TFlop/s, four times the speed of scheme I and 24 times that of OpenBLAS on the 8 cores of the host.

The right part of Figure~\ref{fig:gemm} gives the errors at $n=32\,768$, in units of the rounding error that a single fp64 operation would make on $\sum_k |a_{ik} b_{jk}|$. Scheme II is more accurate
than scheme I, whose error is 0.94 on average and 7.0 at most, against 0.24 and 1.7 for scheme II with $K=1024$. Moreover, the error of scheme II decreases when $K$ increases, down to 0.12 on average and 1.0 at most with
$K=8192$. This can be explained by the number of intermediate results: each block of $C$ is computed by $n/K$ successive updates, and each of them rounds its result to double-fp32, that is to say 32 times with $K=1024$, but
only 4 times with $K=8192$. Longer updates therefore improve both the speed and the accuracy.

The peak speed of the FPU gives an upper bound: a matrix engine computes 4096 products and additions per cycle in one pass, hence
2.76\,TFlop/s in two passes (HiFi2, Section~\ref{sec:background:blackhole}) at 1.35\,GHz, or 1.2\,PFlop/s for the $4\times110$ cores. As an fp64 product takes 19 of these products, scheme II cannot exceed
64\,TFlop/s. We reach a third of this bound. We instrumented our code to produce measurement traces (Section~\ref{sec:evaluation:setup}), which show that, at $n=32\,768$, the chips are idle less than
1\,\% of the time and spend 91\,\% of it in the updates, against 9\,\% in the conversions: the difference with the bound is therefore inside the updates themselves. An update takes 0.92\,ms with $K=1024$, 1.79\,ms with $K=4096$ and 3.00\,ms with $K=8192$, that is to say
a fixed part of about 0.63\,ms, which we attribute mostly to the reconstruction on the slower SFPU, and a part proportional to $K$ of about 0.3\,ms for 1024 columns. The FPU at its peak speed would need 0.13\,ms for these 1024 columns: the products
themselves thus run at a little less than half of this speed, which can be explained by the reading of the residues from the device memory, among others. With $K=8192$, the fixed part is only 21\,\% of an update, so that longer updates would not bring much more.

\subsection{Cholesky factorization}
\label{sec:evaluation:cholesky}
\begin{figure*}[tbp]
\centering
\begin{tikzpicture}[x=1mm,y=1mm,font=\footnotesize]
\definecolor{bars1}{HTML}{F47230}
\definecolor{bara}{HTML}{84B9F3}
\definecolor{barb}{HTML}{257DE0}
\definecolor{barc}{HTML}{0F4A96}
\definecolor{barcpu}{HTML}{8A8A8A}
\definecolor{barn1}{HTML}{7FD6C4}
\definecolor{barn2}{HTML}{00806A}
\definecolor{bars1l}{HTML}{FBC4A4}
\fill[bars1] (0,44) rectangle +(2.4,2.4); \node[anchor=west,inner sep=1.5pt] at (2.6,45.2) {Scheme I};
\fill[barb] (22,44) rectangle +(2.4,2.4); \node[anchor=west,inner sep=1.5pt] at (24.6,45.2) {Scheme II, chunks of 4 panels};
\fill[barc] (72,44) rectangle +(2.4,2.4); \node[anchor=west,inner sep=1.5pt] at (74.6,45.2) {Final version};
\fill[barcpu] (100,44) rectangle +(2.4,2.4); \node[anchor=west,inner sep=1.5pt] at (102.6,45.2) {OpenBLAS, 8 threads};
\node[anchor=west,inner sep=0pt] at (0,39) {Speed (TFlop/s)};
\draw[black!50,line width=0.5pt] (5,0) -- (170,0); \node[anchor=east,inner sep=1.5pt] at (5,0) {0};
\draw[black!14,line width=0.3pt] (5,10.303) -- (170,10.303); \node[anchor=east,inner sep=1.5pt] at (5,10.303) {5};
\draw[black!14,line width=0.3pt] (5,20.6061) -- (170,20.6061); \node[anchor=east,inner sep=1.5pt] at (5,20.6061) {10};
\draw[black!14,line width=0.3pt] (5,30.9091) -- (170,30.9091); \node[anchor=east,inner sep=1.5pt] at (5,30.9091) {15};
\node[anchor=base] at (25.625,-4) {$n=8192$};
\fill[bars1] (9.525,0) rectangle +(7.6,1.554); \node[anchor=south,inner sep=1.2pt,font=\scriptsize] at (13.325,1.554) {0.75};
\fill[barb] (17.725,0) rectangle +(7.6,2.110); \node[anchor=south,inner sep=1.2pt,font=\scriptsize] at (21.525,2.110) {1.0};
\fill[barc] (25.925,0) rectangle +(7.6,2.717); \node[anchor=south,inner sep=1.2pt,font=\scriptsize] at (29.725,2.717) {1.3};
\fill[barcpu] (34.125,0) rectangle +(7.6,1.368); \node[anchor=south,inner sep=1.2pt,font=\scriptsize] at (37.925,1.368) {0.66};
\node[anchor=base] at (66.875,-4) {$n=16\,384$};
\fill[bars1] (50.775,0) rectangle +(7.6,4.316); \node[anchor=south,inner sep=1.2pt,font=\scriptsize] at (54.575,4.316) {2.1};
\fill[barb] (58.975,0) rectangle +(7.6,6.804); \node[anchor=south,inner sep=1.2pt,font=\scriptsize] at (62.775,6.804) {3.3};
\fill[barc] (67.175,0) rectangle +(7.6,8.991); \node[anchor=south,inner sep=1.2pt,font=\scriptsize] at (70.975,8.991) {4.4};
\fill[barcpu] (75.375,0) rectangle +(7.6,1.542); \node[anchor=south,inner sep=1.2pt,font=\scriptsize] at (79.175,1.542) {0.75};
\node[anchor=base] at (108.125,-4) {$n=32\,768$};
\fill[bars1] (92.025,0) rectangle +(7.6,7.165); \node[anchor=south,inner sep=1.2pt,font=\scriptsize] at (95.825,7.165) {3.5};
\fill[barb] (100.225,0) rectangle +(7.6,15.462); \node[anchor=south,inner sep=1.2pt,font=\scriptsize] at (104.025,15.462) {7.5};
\fill[barc] (108.425,0) rectangle +(7.6,20.463); \node[anchor=south,inner sep=1.2pt,font=\scriptsize] at (112.225,20.463) {9.9};
\fill[barcpu] (116.625,0) rectangle +(7.6,1.651); \node[anchor=south,inner sep=1.2pt,font=\scriptsize] at (120.425,1.651) {0.80};
\node[anchor=base] at (149.375,-4) {$n=65\,536$};
\fill[bars1] (133.275,0) rectangle +(7.6,9.696); \node[anchor=south,inner sep=1.2pt,font=\scriptsize] at (137.075,9.696) {4.7};
\fill[barb] (141.475,0) rectangle +(7.6,23.480); \node[anchor=south,inner sep=1.2pt,font=\scriptsize] at (145.275,23.480) {11.4};
\fill[barc] (149.675,0) rectangle +(7.6,31.173); \node[anchor=south,inner sep=1.2pt,font=\scriptsize] at (153.475,31.173) {15.1};
\fill[barcpu] (157.875,0) rectangle +(7.6,1.691); \node[anchor=south,inner sep=1.2pt,font=\scriptsize] at (161.675,1.691) {0.82};
\end{tikzpicture}
\caption{fp64 Cholesky factorization on four chips: speed, for $n^3/3$ operations.}
\label{fig:cholesky}
\end{figure*}
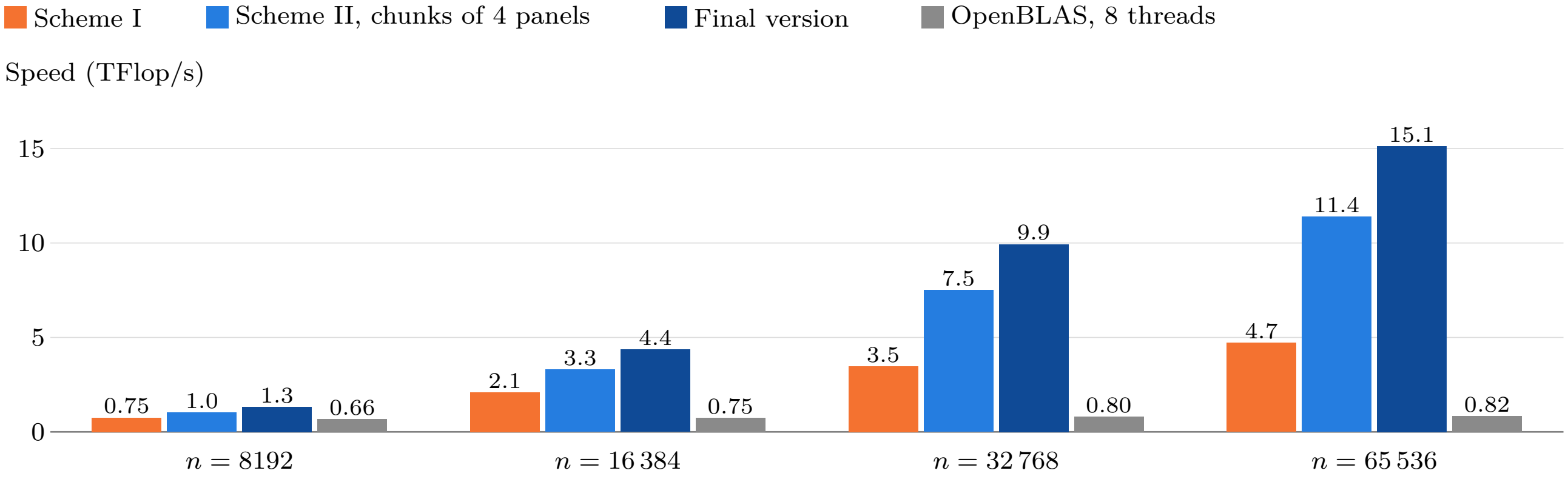

\begin{figure}[tbp]
\centering
\begin{tikzpicture}[x=1mm,y=1mm,font=\footnotesize]
\definecolor{bars1}{HTML}{F47230}
\definecolor{bara}{HTML}{84B9F3}
\definecolor{barb}{HTML}{257DE0}
\definecolor{barc}{HTML}{0F4A96}
\definecolor{barcpu}{HTML}{8A8A8A}
\definecolor{barn1}{HTML}{7FD6C4}
\definecolor{barn2}{HTML}{00806A}
\definecolor{bars1l}{HTML}{FBC4A4}
\fill[barn1] (0,7) rectangle +(2.4,2.4); \node[anchor=west,inner sep=1.5pt] at (2.6,8.2) {$n=32\,768$};
\fill[barn2] (24,7) rectangle +(2.4,2.4); \node[anchor=west,inner sep=1.5pt] at (26.6,8.2) {$n=65\,536$};
\draw[black!50,line width=0.5pt] (54,0) -- (54,-57.6); \node[anchor=base] at (54,1.2) {0};
\draw[black!14,line width=0.3pt] (64,0) -- (64,-57.6); \node[anchor=base] at (64,1.2) {$+10$};
\draw[black!14,line width=0.3pt] (74,0) -- (74,-57.6); \node[anchor=base] at (74,1.2) {$+20$};
\node[anchor=west,inner sep=0pt] at (0,-3.2) {Tasks whose data is on the chip first};
\fill[barn1] (54,-3.050) rectangle +(23,2.3); \node[anchor=west,inner sep=1.5pt,font=\scriptsize] at (77,-1.900) {$+23$};
\fill[barn2] (54,-5.650) rectangle +(17,2.3); \node[anchor=west,inner sep=1.5pt,font=\scriptsize] at (71,-4.500) {$+17$};
\node[anchor=west,inner sep=0pt] at (0,-9.6) {Shared residues (and 17 moduli)};
\fill[barn1] (54,-9.450) rectangle +(7,2.3); \node[anchor=west,inner sep=1.5pt,font=\scriptsize] at (61,-8.300) {$+7$};
\fill[barn2] (54,-12.050) rectangle +(10,2.3); \node[anchor=west,inner sep=1.5pt,font=\scriptsize] at (64,-10.900) {$+10$};
\node[anchor=west,inner sep=0pt] at (0,-16) {Direct copies between chips};
\fill[barn1] (54,-15.850) rectangle +(16,2.3); \node[anchor=west,inner sep=1.5pt,font=\scriptsize] at (70,-14.700) {$+16$};
\fill[barn2] (54,-18.450) rectangle +(9,2.3); \node[anchor=west,inner sep=1.5pt,font=\scriptsize] at (63,-17.300) {$+9$};
\node[anchor=west,inner sep=0pt] at (0,-22.4) {17 moduli instead of 19};
\fill[barn1] (54,-22.250) rectangle +(4,2.3); \node[anchor=west,inner sep=1.5pt,font=\scriptsize] at (58,-21.100) {$+4$};
\fill[barn2] (54,-24.850) rectangle +(9,2.3); \node[anchor=west,inner sep=1.5pt,font=\scriptsize] at (63,-23.700) {$+9$};
\node[anchor=west,inner sep=0pt] at (0,-28.8) {Chunks of 8 panels};
\fill[barn1] (54,-28.650) rectangle +(2,2.3); \node[anchor=west,inner sep=1.5pt,font=\scriptsize] at (56,-27.500) {$+2$};
\fill[barn2] (54,-31.250) rectangle +(8,2.3); \node[anchor=west,inner sep=1.5pt,font=\scriptsize] at (62,-30.100) {$+8$};
\node[anchor=west,inner sep=0pt] at (0,-35.2) {Fast conversions on the CPU};
\fill[barn1] (54,-35.050) rectangle +(7,2.3); \node[anchor=west,inner sep=1.5pt,font=\scriptsize] at (61,-33.900) {$+7$};
\fill[barn2] (54,-37.650) rectangle +(0,2.3); \node[anchor=west,inner sep=1.5pt,font=\scriptsize] at (54,-36.500) {0};
\node[anchor=west,inner sep=0pt] at (0,-41.6) {Reflected distribution};
\fill[barn1] (54,-41.450) rectangle +(-2,2.3); \node[anchor=east,inner sep=1.5pt,font=\scriptsize] at (52,-40.300) {$-2$};
\fill[barn2] (54,-44.050) rectangle +(0,2.3); \node[anchor=west,inner sep=1.5pt,font=\scriptsize] at (54,-42.900) {0};
\node[anchor=west,inner sep=0pt] at (0,-48) {Priority of the critical path};
\fill[barn1] (54,-47.850) rectangle +(-2,2.3); \node[anchor=east,inner sep=1.5pt,font=\scriptsize] at (52,-46.700) {$-2$};
\fill[barn2] (54,-50.450) rectangle +(-1,2.3); \node[anchor=east,inner sep=1.5pt,font=\scriptsize] at (53,-49.300) {$-1$};
\node[anchor=west,inner sep=0pt] at (0,-54.4) {Grid of chips along the ring};
\fill[barn1] (54,-54.250) rectangle +(-4,2.3); \node[anchor=east,inner sep=1.5pt,font=\scriptsize] at (50,-53.100) {$-4$};
\fill[barn2] (54,-56.850) rectangle +(-3,2.3); \node[anchor=east,inner sep=1.5pt,font=\scriptsize] at (51,-55.700) {$-3$};
\end{tikzpicture}
\caption{Ablation study of the final Cholesky factorization: change of the median time, in \%, when one improvement is removed. A positive value means that
the improvement makes the factorization faster. The three runs of a configuration are within 5\,\% of each other at $n=32\,768$, and 1.3\,\% at $n=65\,536$.}
\label{fig:cholesky:ablation}
\end{figure}
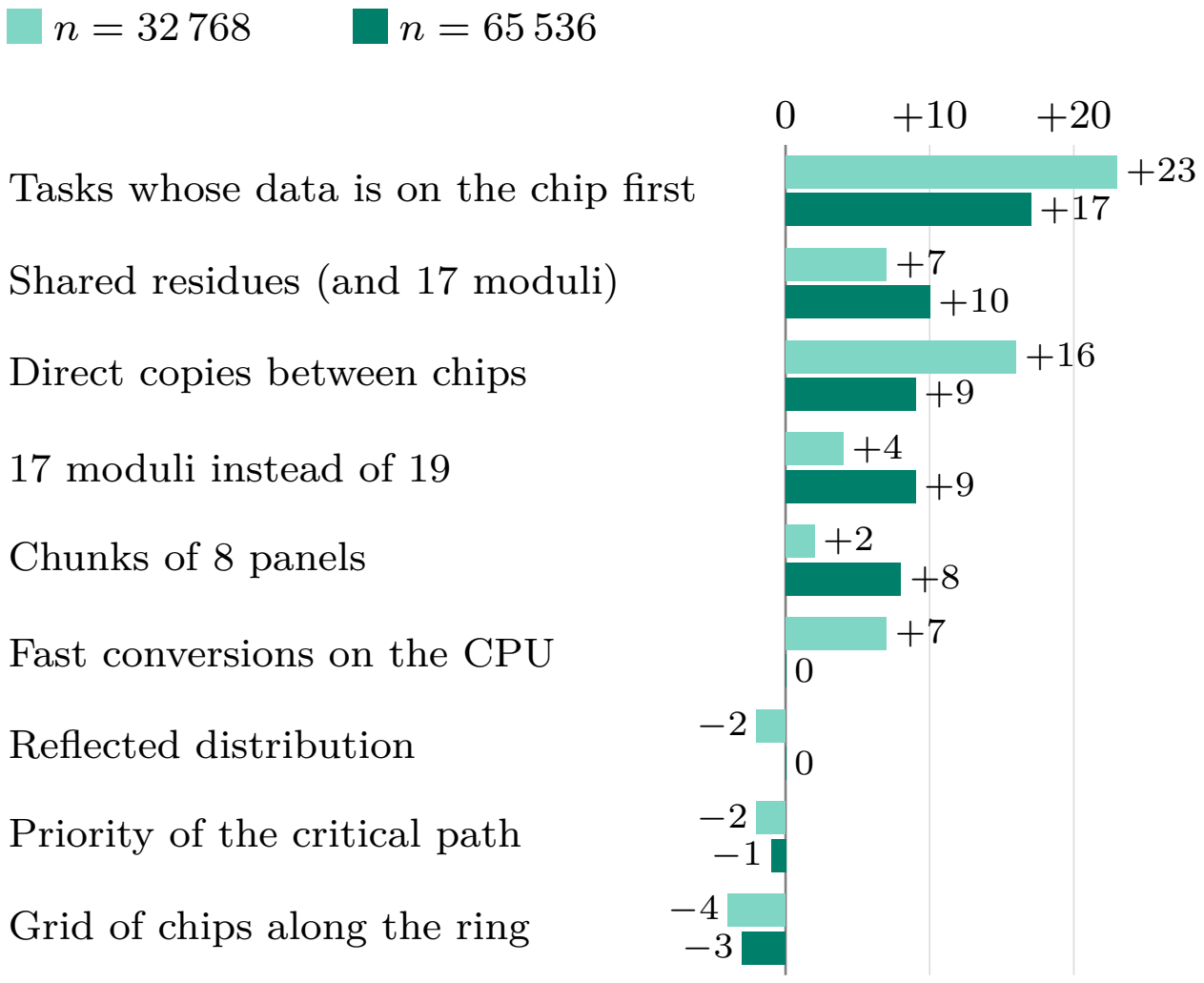

Figure~\ref{fig:cholesky} compares three versions of the fp64 Cholesky factorization. The first one does all its updates with scheme I, one
step at a time, and copies blocks between chips through the host. The second one uses scheme II for the updates beyond the current chunk of four
panels, and direct copies between neighbors. The final version adds the improvements listed in Figure~\ref{fig:cholesky:ablation}. At $n = 65\,536$ it takes
6.20\,s, or 15.1\,TFlop/s: 3.2 times faster than the first version, and 1.3 times faster than the second one. The error
$\|A - LL^T\|_F/\|A\|_F$, estimated as explained in Section~\ref{sec:evaluation:setup}, is between $2.4\cdot10^{-15}$ and $4.0\cdot10^{-15}$ for the final version, and at most $7.9\cdot10^{-15}$ for the first
one. The backward error of the solution of $Ax=b$ is below $10^{-16}$, without refinement.

Figure~\ref{fig:cholesky:ablation} removes the improvements from the final version, one at a time, and we can see that five of them have an effect of 8\,\% or more at $n=65\,536$.
Letting a chip run a task whose data is already on the chip while the data of a more urgent one is being copied (Section~\ref{sec:driver:datafirst}) brings the most, with 17\,\%, whereas direct copies between
chips (Section~\ref{sec:fabric}), chunks of eight panels, and updates with 17 moduli instead of 19 (Section~\ref{sec:algorithms:dense}) bring 8 to 9\,\% each. The fifth one, the shared residues, is not independent from the 17 moduli: both need scales known in advance from the
diagonal of $A$, so that without the shared residues, the updates also go back to 19 moduli. Therefore, nearly all of its gain of 10\,\% comes from the smaller number of moduli.

The other improvements have little or no effect on the final version: the fast conversions on the CPU
only matter at $n=32\,768$, where the diagonal blocks weigh more, and the priority of the critical path and the reflected
distribution have no measurable effect or a slightly negative one. Laying out the grid of chips along the ring, so that the chips of a row or
column are neighbors, makes the factorization 3 to 4\,\% \emph{slower}. This loss only appears in combination with the reflected distribution: with a cyclic distribution, the times of
the two layouts differ by less than 1\,\% at $n=65\,536$. The volumes exchanged explain why this layout brings no gain. As the matrix is symmetric, a block $L_{ik}$ is needed by the chips that update the row $i$ and by those that
update the column $i$, that is to say, except for the last steps, by two other chips, one of which is opposite to the owner for half of the blocks. We computed from the distribution that about a quarter of the 33\,GB exchanged at $n=65\,536$ goes between opposite chips with
both layouts. However, this does not explain the loss.

\begin{figure*}[tbp]
\centering
\input{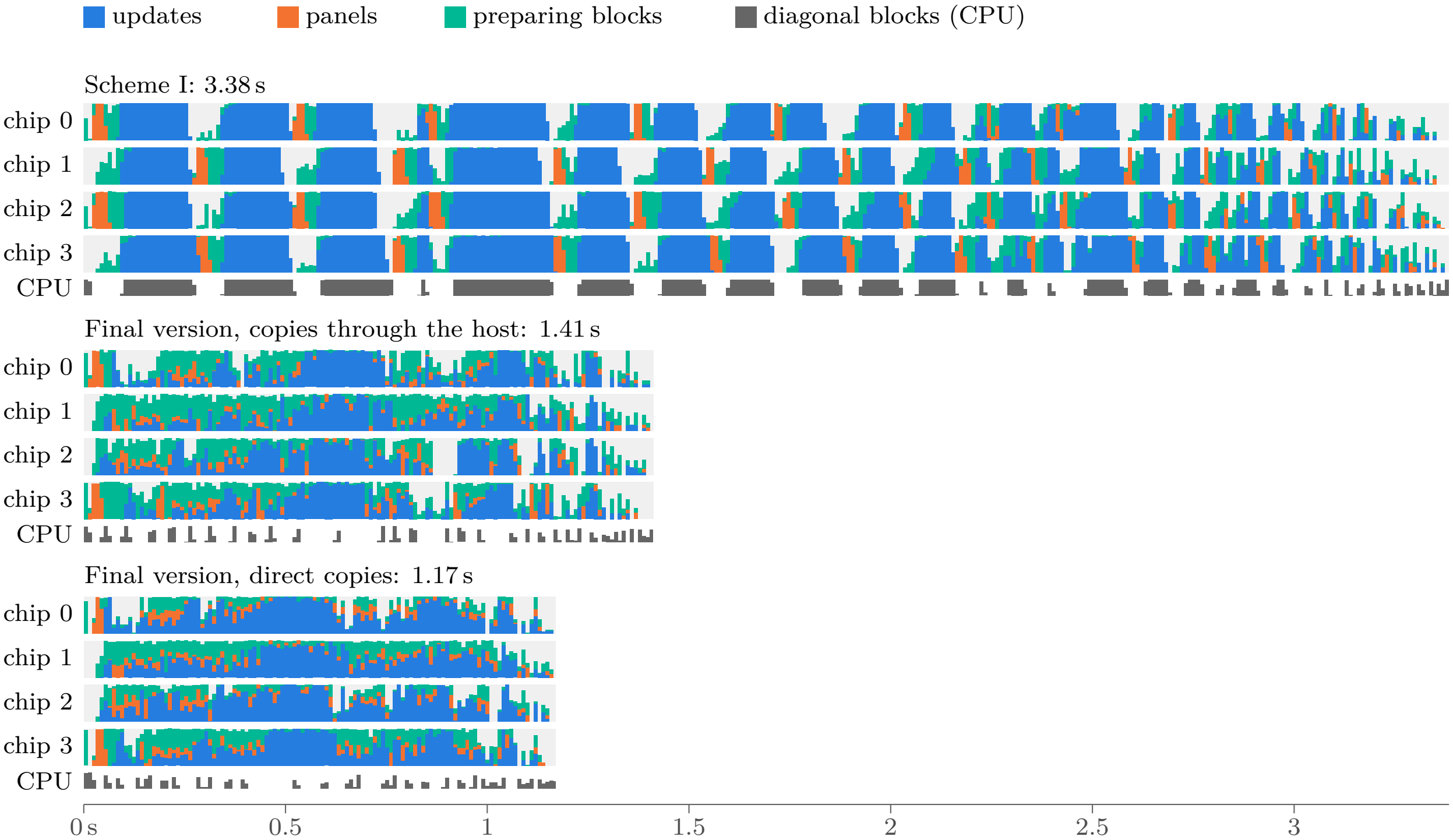}
\caption{Activity of the four chips and of the CPU during the Cholesky factorization at $n=32\,768$, for three versions. For each chip and each interval of time, the height of a color is the share of the interval spent in this kind of task; the rest is idle time.}
\label{fig:trace-cholesky}
\end{figure*}

Figure~\ref{fig:trace-cholesky} shows the activity of the chips and of the CPU during three of these factorizations at $n=32\,768$, obtained with the instrumentation of our code (Section~\ref{sec:evaluation:setup}). With scheme I, we can see that the chips regularly wait at the beginning of a step, while
the CPU factorizes a diagonal block: these blocks take 1.93\,s of CPU in all, against 0.28\,s in the final version. The faster conversions
explain only a small part of this difference, since we measured with another trace, not shown here, that these blocks take 0.39\,s without them. We believe that the rest comes from the number of threads: the first version uses 8 threads for these blocks, as many as the cores of the CPU, which
the threads of StarPU also use, whereas the final one uses 4. The chips are busy between 74 and 81\,\% of the time in the
first version, and between 77 and 88\,\% in the final one: therefore, most of the gain comes from the updates themselves, which take 2.3\,s of chip time in all instead of 7.4\,s, and not from a better use of the chips. With copies through the host, the
final version spends 1.7\,s of chip time preparing blocks, against 0.9\,s with direct copies, and the chips are idle a little longer. In all cases, there is not enough work left to keep the chips busy at the end of the factorization, when few blocks remain to be updated.

\subsection{LU factorization}
\label{sec:evaluation:lu}
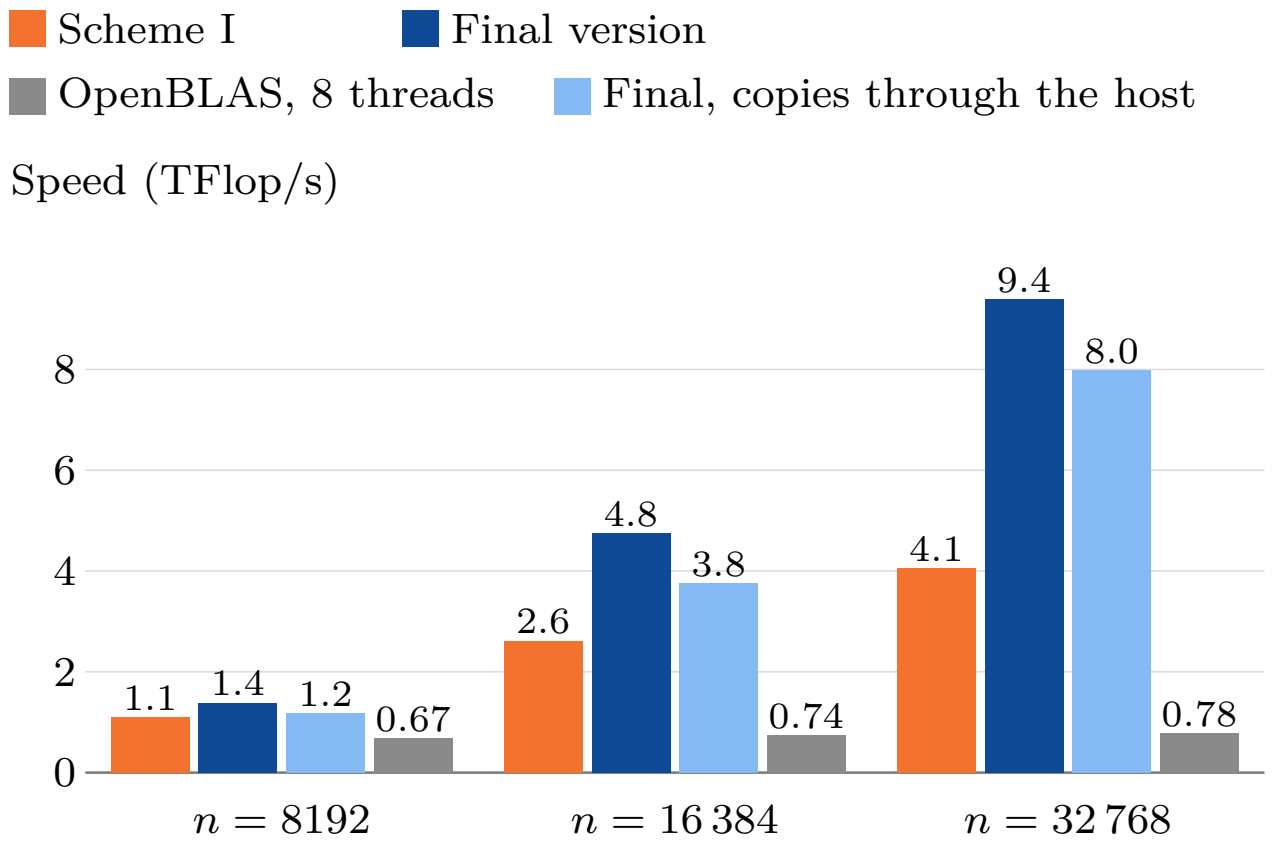
\begin{figure}[tbp]
\centering
\begin{tikzpicture}[x=1mm,y=1mm,font=\footnotesize]
\definecolor{bars1}{HTML}{F47230}
\definecolor{bara}{HTML}{84B9F3}
\definecolor{barb}{HTML}{257DE0}
\definecolor{barc}{HTML}{0F4A96}
\definecolor{barcpu}{HTML}{8A8A8A}
\definecolor{barn1}{HTML}{7FD6C4}
\definecolor{barn2}{HTML}{00806A}
\definecolor{bars1l}{HTML}{FBC4A4}
\fill[bars1] (0,48) rectangle +(2.4,2.4); \node[anchor=west,inner sep=1.5pt] at (2.6,49.2) {Scheme I};
\fill[barc] (26,48) rectangle +(2.4,2.4); \node[anchor=west,inner sep=1.5pt] at (28.6,49.2) {Final version};
\fill[barcpu] (0,43.5) rectangle +(2.4,2.4); \node[anchor=west,inner sep=1.5pt] at (2.6,44.7) {OpenBLAS, 8 threads};
\fill[bara] (36,43.5) rectangle +(2.4,2.4); \node[anchor=west,inner sep=1.5pt] at (38.6,44.7) {Final, copies through the host};
\node[anchor=west,inner sep=0pt] at (0,39) {Speed (TFlop/s)};
\draw[black!50,line width=0.5pt] (5,0) -- (83,0); \node[anchor=east,inner sep=1.5pt] at (5,0) {0};
\draw[black!14,line width=0.3pt] (5,6.66667) -- (83,6.66667); \node[anchor=east,inner sep=1.5pt] at (5,6.66667) {2};
\draw[black!14,line width=0.3pt] (5,13.3333) -- (83,13.3333); \node[anchor=east,inner sep=1.5pt] at (5,13.3333) {4};
\draw[black!14,line width=0.3pt] (5,20) -- (83,20); \node[anchor=east,inner sep=1.5pt] at (5,20) {6};
\draw[black!14,line width=0.3pt] (5,26.6667) -- (83,26.6667); \node[anchor=east,inner sep=1.5pt] at (5,26.6667) {8};
\node[anchor=base] at (18,-4) {$n=8192$};
\fill[bars1] (6.700,0) rectangle +(5.2,3.680); \node[anchor=south,inner sep=1.2pt,font=\scriptsize] at (9.300,3.680) {1.1};
\fill[barc] (12.500,0) rectangle +(5.2,4.628); \node[anchor=south,inner sep=1.2pt,font=\scriptsize] at (15.100,4.628) {1.4};
\fill[bara] (18.300,0) rectangle +(5.2,3.941); \node[anchor=south,inner sep=1.2pt,font=\scriptsize] at (20.900,3.941) {1.2};
\fill[barcpu] (24.100,0) rectangle +(5.2,2.250); \node[anchor=south,inner sep=1.2pt,font=\scriptsize] at (26.700,2.250) {0.67};
\node[anchor=base] at (44,-4) {$n=16\,384$};
\fill[bars1] (32.700,0) rectangle +(5.2,8.726); \node[anchor=south,inner sep=1.2pt,font=\scriptsize] at (35.300,8.726) {2.6};
\fill[barc] (38.500,0) rectangle +(5.2,15.840); \node[anchor=south,inner sep=1.2pt,font=\scriptsize] at (41.100,15.840) {4.8};
\fill[bara] (44.300,0) rectangle +(5.2,12.530); \node[anchor=south,inner sep=1.2pt,font=\scriptsize] at (46.900,12.530) {3.8};
\fill[barcpu] (50.100,0) rectangle +(5.2,2.467); \node[anchor=south,inner sep=1.2pt,font=\scriptsize] at (52.700,2.467) {0.74};
\node[anchor=base] at (70,-4) {$n=32\,768$};
\fill[bars1] (58.700,0) rectangle +(5.2,13.525); \node[anchor=south,inner sep=1.2pt,font=\scriptsize] at (61.300,13.525) {4.1};
\fill[barc] (64.500,0) rectangle +(5.2,31.313); \node[anchor=south,inner sep=1.2pt,font=\scriptsize] at (67.100,31.313) {9.4};
\fill[bara] (70.300,0) rectangle +(5.2,26.612); \node[anchor=south,inner sep=1.2pt,font=\scriptsize] at (72.900,26.612) {8.0};
\fill[barcpu] (76.100,0) rectangle +(5.2,2.606); \node[anchor=south,inner sep=1.2pt,font=\scriptsize] at (78.700,2.606) {0.78};
\end{tikzpicture}
\caption{fp64 LU factorization on four chips: speed, for $2n^3/3$ operations, without the refinement. The three runs of a configuration are within 5\,\% of each other, except those of
$n=8192$ (10\,\%) and scheme I at $n=16\,384$ (8\,\%). Both factorizations include the copy of $A$ to the chips}
\label{fig:lu}
\end{figure}

Figure~\ref{fig:lu} gives the speed of the fp64 LU factorization of random matrices. These times include neither the random butterfly transformation, which is applied to the matrix on the CPU before the factorization to avoid pivoting between blocks
(Section~\ref{sec:algorithms:dense}), nor the two steps of iterative refinement, which are done on the CPU afterwards. We compare
three versions. The first one, called ``Scheme I'' in the figure, does all its updates with scheme I, copies the blocks between chips through the host, and uses a grid of chips that does not follow the ring. The final version is the one of Algorithm~\ref{alg:lu}: it uses scheme II
for the updates at the end of a chunk, direct copies between neighbors, and starts first the tasks whose data is already on the chip. The third one is the final version with copies through the host. The final version runs
at 9.4\,TFlop/s at $n=32\,768$, 2.3 times faster than the first one. Unlike Cholesky, LU sends both a row and a
column of blocks at each step: without the direct copies, it takes 17 to 26\,\% longer.
Moreover, and contrary to Cholesky, LU benefits from the grid of chips along the ring: without it, the factorization takes 12\,\% longer at $n=16\,384$ and 6\,\% longer at $n=32\,768$. Indeed, a block of $L$ is only needed by the chips of its row,
and a block of $U$ by those of its column: with the grid~(\ref{eq:ring-grid}), all the copies are between neighbors, whereas with the other layout, half of the 8.3\,GB exchanged at $n=32\,768$ go between opposite chips.

The factors alone are less accurate than those of Cholesky, because the pivoting stays inside the diagonal blocks. On random matrices, the backward error of
the solution is between $3\cdot10^{-12}$ and $5\cdot10^{-10}$ with the factors alone, 1.5 to 4.5 digits worse than with \texttt{dgetrf}. Two steps of iterative refinement
in fp64 bring it to $1.5\cdot10^{-16}$ or less: the refinement is thus part of the method, but the speeds above do not include it. We measured that, for one right-hand side,
these two steps take 0.06\,s at $n=8192$, 0.23\,s at $n=16\,384$ and 0.92\,s at $n=32\,768$, all on the CPU, where our implementation is not optimized: this is more than a third of the time of the factorization at $n=32\,768$.

In~\cite{luszczek2025emulation}, the authors propose matrices that put emulated fp64 arithmetic in difficulty, derived from the matrix of Wilkinson,
whose elements grow exponentially during the elimination. Table~\ref{tab:lu:hard} gives our results on two of them; we also ran the variants whose
zeros are replaced by random values, which are not harder than random matrices. With the butterflies, all the cases end below $1.5\cdot10^{-16}$ after two
refinements. Without them, the hardest matrix fails, even with refinement, but \texttt{dgetrf} itself loses most of its accuracy on this matrix: its
elements grow by a factor of $10^{12}$, so that the difficulty comes at least in part from the matrix itself. This table therefore compares two complete methods, namely our LU factorization,
with the butterflies, the restricted pivoting and the emulated products, and \texttt{dgetrf}, with partial pivoting and without refinement. The columns without butterflies show the effect of the randomization, and the refined ones that of the refinement,
but the table does not separate the error of the emulation from that of the restricted pivoting.

\begin{table*}[tbp]
\centering
\caption{Backward error of the solution of $Ax=b$ at $n=16\,384$ (one run): factors alone, then after two refinements. The parameters of the matrices are the number of
diagonals of $-1$, the distance between dense columns, and the value in these columns.}
\label{tab:lu:hard}
\begin{tabular}{lccccc}
\toprule
 & \multicolumn{2}{c}{butterflies} & \multicolumn{2}{c}{no butterflies} & \texttt{dgetrf} \\
Matrix & factors & refined & factors & refined & \\
\midrule
Random & $5\cdot10^{-10}$ & $1\cdot10^{-16}$ & $4\cdot10^{-12}$ & $2\cdot10^{-16}$ & $2\cdot10^{-14}$ \\
19, 26, 1 & $4\cdot10^{-12}$ & $2\cdot10^{-17}$ & $8\cdot10^{-7}$ & $5\cdot10^{-17}$ & $3\cdot10^{-9}$ \\
30, 40, 1 & $6\cdot10^{-10}$ & $5\cdot10^{-17}$ & $5\cdot10^{-3}$ & $5\cdot10^{-3}$ & $6\cdot10^{-5}$ \\
\bottomrule
\end{tabular}
\end{table*}

\begin{figure*}[tbp]
\centering
\input{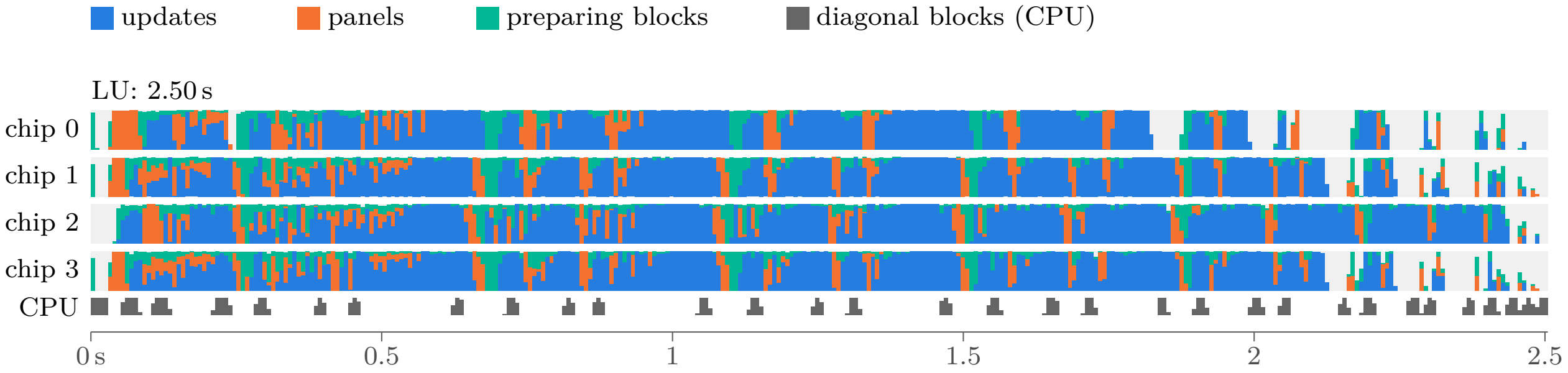}
\caption{Activity of the four chips and of the CPU during the LU factorization at $n=32\,768$, with the same conventions as in Figure~\ref{fig:trace-cholesky}.}
\label{fig:trace-lu}
\end{figure*}

Figure~\ref{fig:trace-lu} shows the activity during the LU factorization at $n=32\,768$. The chips are busy between 80 and 95\,\% of the time, and the diagonal blocks take 0.65\,s of CPU, spread over the whole
factorization. We can see that the load is not balanced in the last fifth of the execution, where chip 2 still has updates to compute whereas the three others wait: a better distribution of the last blocks could therefore reduce this time.

\subsection{QR factorization}
\label{sec:evaluation:qr}

The QR factorization, which is our most recent code, takes 1.01\,s at $n=8192$, 3.87\,s at $n=16\,384$, 14.7\,s at $n=32\,768$, 31.6\,s at $n=49\,152$ and 59.0\,s at $n=65\,536$,
or 0.7, 1.5, 3.2, 5.0 and 6.4\,TFlop/s.
With 8 threads, the QR factorization of OpenBLAS takes 4.6\,s at $n=8192$, 35.6\,s at $n=16\,384$ and 281\,s at $n=32\,768$, hence our factorization is 4.5, 9.2 and 19 times faster.
It is accurate: with random matrices of these sizes, $\|A-QR\|_F/\|A\|_F$ is at most $8.5\cdot10^{-15}$ and $\|Q^TQ-I\|_F/\sqrt{n}$ at most $4.5\cdot10^{-15}$,
and the backward error of the solution of $Ax=b$ is about $10^{-16}$ without refinement. At $n=4096$, columns scaled from 1 to $10^{12}$ and matrices of rank $n/2$
give errors of the same order.

A trace at $n=16\,384$ explains the speed: the panels, factored on the CPU one after the other, take 2.5 of the 3.8\,s, and each chip works for 0.7 to 0.9\,s only. Using 8 threads
instead of 4 for the panels, or chunks of 2 or 8 panels instead of 4, changes the time by less than 5\,\%: the panel is therefore the part to improve.

\subsection{Solving \texorpdfstring{$Ax=b$}{Ax=b}: emulation or refinement}
\label{sec:evaluation:refinement}
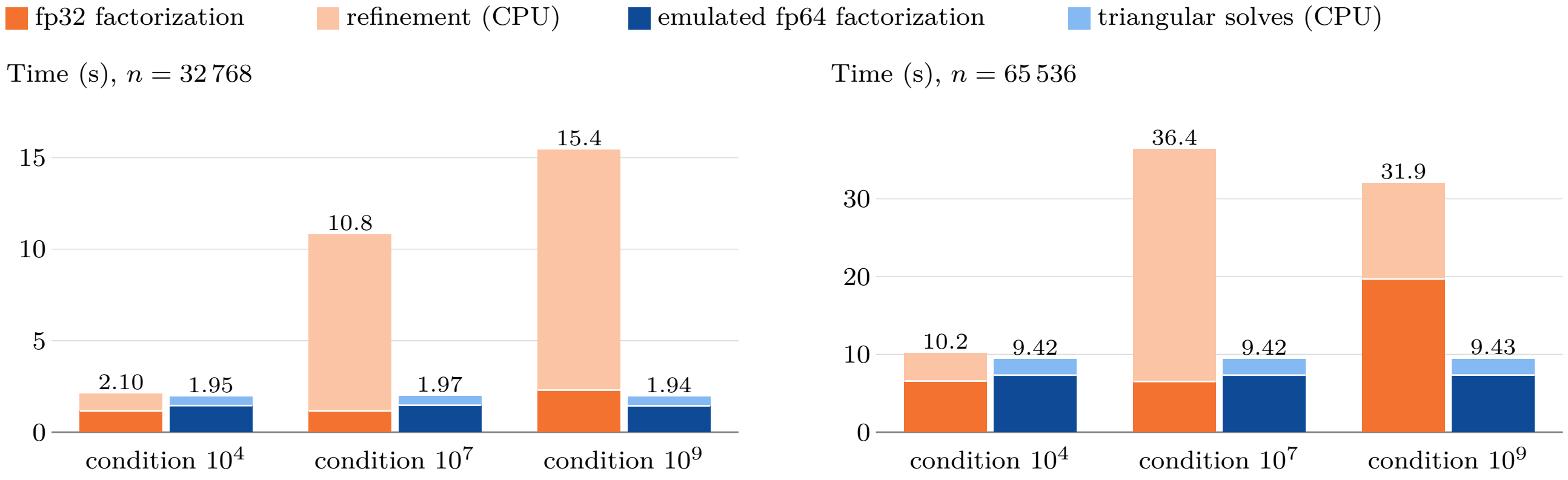
\begin{figure*}[tbp]
\centering
\begin{tikzpicture}[x=1mm,y=1mm,font=\footnotesize]
\definecolor{bars1}{HTML}{F47230}
\definecolor{bara}{HTML}{84B9F3}
\definecolor{barb}{HTML}{257DE0}
\definecolor{barc}{HTML}{0F4A96}
\definecolor{barcpu}{HTML}{8A8A8A}
\definecolor{barn1}{HTML}{7FD6C4}
\definecolor{barn2}{HTML}{00806A}
\definecolor{bars1l}{HTML}{FBC4A4}
\fill[bars1] (0,44) rectangle +(2.4,2.4); \node[anchor=west,inner sep=1.5pt] at (2.6,45.2) {fp32 factorization};
\fill[bars1l] (34,44) rectangle +(2.4,2.4); \node[anchor=west,inner sep=1.5pt] at (36.6,45.2) {refinement (CPU)};
\fill[barc] (68,44) rectangle +(2.4,2.4); \node[anchor=west,inner sep=1.5pt] at (70.6,45.2) {emulated fp64 factorization};
\fill[bara] (116,44) rectangle +(2.4,2.4); \node[anchor=west,inner sep=1.5pt] at (118.6,45.2) {triangular solves (CPU)};
\node[anchor=west,inner sep=0pt] at (0,39) {Time (s), $n=32\,768$};
\draw[black!50,line width=0.5pt] (5,0) -- (80,0); \node[anchor=east,inner sep=1.5pt] at (5,0) {0};
\draw[black!14,line width=0.3pt] (5,10) -- (80,10); \node[anchor=east,inner sep=1.5pt] at (5,10) {5};
\draw[black!14,line width=0.3pt] (5,20) -- (80,20); \node[anchor=east,inner sep=1.5pt] at (5,20) {10};
\draw[black!14,line width=0.3pt] (5,30) -- (80,30); \node[anchor=east,inner sep=1.5pt] at (5,30) {15};
\node[anchor=base] at (17.5,-4) {condition $10^4$};
\node[anchor=base] at (42.5,-4) {condition $10^7$};
\node[anchor=base] at (67.5,-4) {condition $10^9$};
\fill[bars1] (8.1,0) rectangle +(9,2.320); \fill[bars1l] (8.1,2.320) rectangle +(9,1.900);
\draw[white,line width=.5pt] (8.1,2.320) -- +(9,0); \node[anchor=south,inner sep=1.2pt,font=\scriptsize] at (12.6,4.220) {2.10};
\fill[barc] (17.9,0) rectangle +(9,2.900); \fill[bara] (17.9,2.900) rectangle +(9,1.000);
\draw[white,line width=.5pt] (17.9,2.900) -- +(9,0); \node[anchor=south,inner sep=1.2pt,font=\scriptsize] at (22.4,3.900) {1.95};
\fill[bars1] (33.1,0) rectangle +(9,2.320); \fill[bars1l] (33.1,2.320) rectangle +(9,19.280);
\draw[white,line width=.5pt] (33.1,2.320) -- +(9,0); \node[anchor=south,inner sep=1.2pt,font=\scriptsize] at (37.6,21.600) {10.8};
\fill[barc] (42.9,0) rectangle +(9,2.940); \fill[bara] (42.9,2.940) rectangle +(9,1.000);
\draw[white,line width=.5pt] (42.9,2.940) -- +(9,0); \node[anchor=south,inner sep=1.2pt,font=\scriptsize] at (47.4,3.940) {1.97};
\fill[bars1] (58.1,0) rectangle +(9,4.600); \fill[bars1l] (58.1,4.600) rectangle +(9,26.260);
\draw[white,line width=.5pt] (58.1,4.600) -- +(9,0); \node[anchor=south,inner sep=1.2pt,font=\scriptsize] at (62.6,30.860) {15.4};
\fill[barc] (67.9,0) rectangle +(9,2.880); \fill[bara] (67.9,2.880) rectangle +(9,1.000);
\draw[white,line width=.5pt] (67.9,2.880) -- +(9,0); \node[anchor=south,inner sep=1.2pt,font=\scriptsize] at (72.4,3.880) {1.94};
\node[anchor=west,inner sep=0pt] at (90,39) {Time (s), $n=65\,536$};
\draw[black!50,line width=0.5pt] (95,0) -- (170,0); \node[anchor=east,inner sep=1.5pt] at (95,0) {0};
\draw[black!14,line width=0.3pt] (95,8.5) -- (170,8.5); \node[anchor=east,inner sep=1.5pt] at (95,8.5) {10};
\draw[black!14,line width=0.3pt] (95,17) -- (170,17); \node[anchor=east,inner sep=1.5pt] at (95,17) {20};
\draw[black!14,line width=0.3pt] (95,25.5) -- (170,25.5); \node[anchor=east,inner sep=1.5pt] at (95,25.5) {30};
\node[anchor=base] at (107.5,-4) {condition $10^4$};
\node[anchor=base] at (132.5,-4) {condition $10^7$};
\node[anchor=base] at (157.5,-4) {condition $10^9$};
\fill[bars1] (98.1,0) rectangle +(9,5.585); \fill[bars1l] (98.1,5.585) rectangle +(9,3.069);
\draw[white,line width=.5pt] (98.1,5.585) -- +(9,0); \node[anchor=south,inner sep=1.2pt,font=\scriptsize] at (102.6,8.653) {10.2};
\fill[barc] (107.9,0) rectangle +(9,6.231); \fill[bara] (107.9,6.231) rectangle +(9,1.776);
\draw[white,line width=.5pt] (107.9,6.231) -- +(9,0); \node[anchor=south,inner sep=1.2pt,font=\scriptsize] at (112.4,8.007) {9.42};
\fill[bars1] (123.1,0) rectangle +(9,5.542); \fill[bars1l] (123.1,5.542) rectangle +(9,25.373);
\draw[white,line width=.5pt] (123.1,5.542) -- +(9,0); \node[anchor=south,inner sep=1.2pt,font=\scriptsize] at (127.6,30.915) {36.4};
\fill[barc] (132.9,0) rectangle +(9,6.231); \fill[bara] (132.9,6.231) rectangle +(9,1.776);
\draw[white,line width=.5pt] (132.9,6.231) -- +(9,0); \node[anchor=south,inner sep=1.2pt,font=\scriptsize] at (137.4,8.007) {9.42};
\fill[bars1] (148.1,0) rectangle +(9,16.736); \fill[bars1l] (148.1,16.736) rectangle +(9,10.455);
\draw[white,line width=.5pt] (148.1,16.736) -- +(9,0); \node[anchor=south,inner sep=1.2pt,font=\scriptsize] at (152.6,27.192) {31.9};
\fill[barc] (157.9,0) rectangle +(9,6.239); \fill[bara] (157.9,6.239) rectangle +(9,1.776);
\draw[white,line width=.5pt] (157.9,6.239) -- +(9,0); \node[anchor=south,inner sep=1.2pt,font=\scriptsize] at (162.4,8.015) {9.43};
\end{tikzpicture}
\caption{Solution of $Ax=b$ in fp64 with a Cholesky factorization on four chips, for three condition numbers, with the total time above each bar. The refinement and the triangular
solves are on the CPU. At $10^9$, the fp32 factorization includes the attempts that failed: one at $n=32\,768$ and two at $n=65\,536$.}
\label{fig:refinement}
\end{figure*}

Figure~\ref{fig:refinement} compares two approaches to solve $Ax=b$ in fp64 with a symmetric positive definite matrix, which both reach a backward error below $10^{-16}$: the emulated fp64 factorization, followed by
triangular solves on the CPU, and the fp32 factorization on the chips, followed by a refinement in fp64 on the CPU
(Algorithm~\ref{alg:refinement}).

We can see that the time of the emulation does not depend on the condition number, whereas the approach based on refinement is about 1.1 times slower at $10^4$, and 3.4 to 7.9 times slower
beyond, where the refinement needs GMRES, whose iterations are dense products and triangular solves on the CPU. Both times include the copy of $A$ to the chips. Moreover, at $10^9$ the rounding errors make the fp32 factorization fail, because the
matrix is no longer numerically positive definite: the factorization is then started again with a larger diagonal shift $\sigma$ (Algorithm~\ref{alg:refinement}), and each failed attempt takes about as long as a
successful one. At $n=65\,536$, the condition $10^9$ nevertheless costs less than $10^7$, which can be explained by the number
of GMRES iterations: in separate runs that use GMRES-IR from the start, we counted 16 iterations at $10^9$ and 28 at $10^7$.

This comparison holds for our codes, not for the two approaches in general. Our fp32 factorization takes as long as the emulated fp64 one, although fp32 needs much less
work per product: it still uses scheme I, and did not receive the improvements of Section~\ref{sec:evaluation:cholesky}. A faster one would reduce the time of the approach based on refinement at $10^4$, but not change the conclusion beyond, where the refinement alone takes longer than the whole emulated solution.

\begin{figure*}[tbp]
\centering
\input{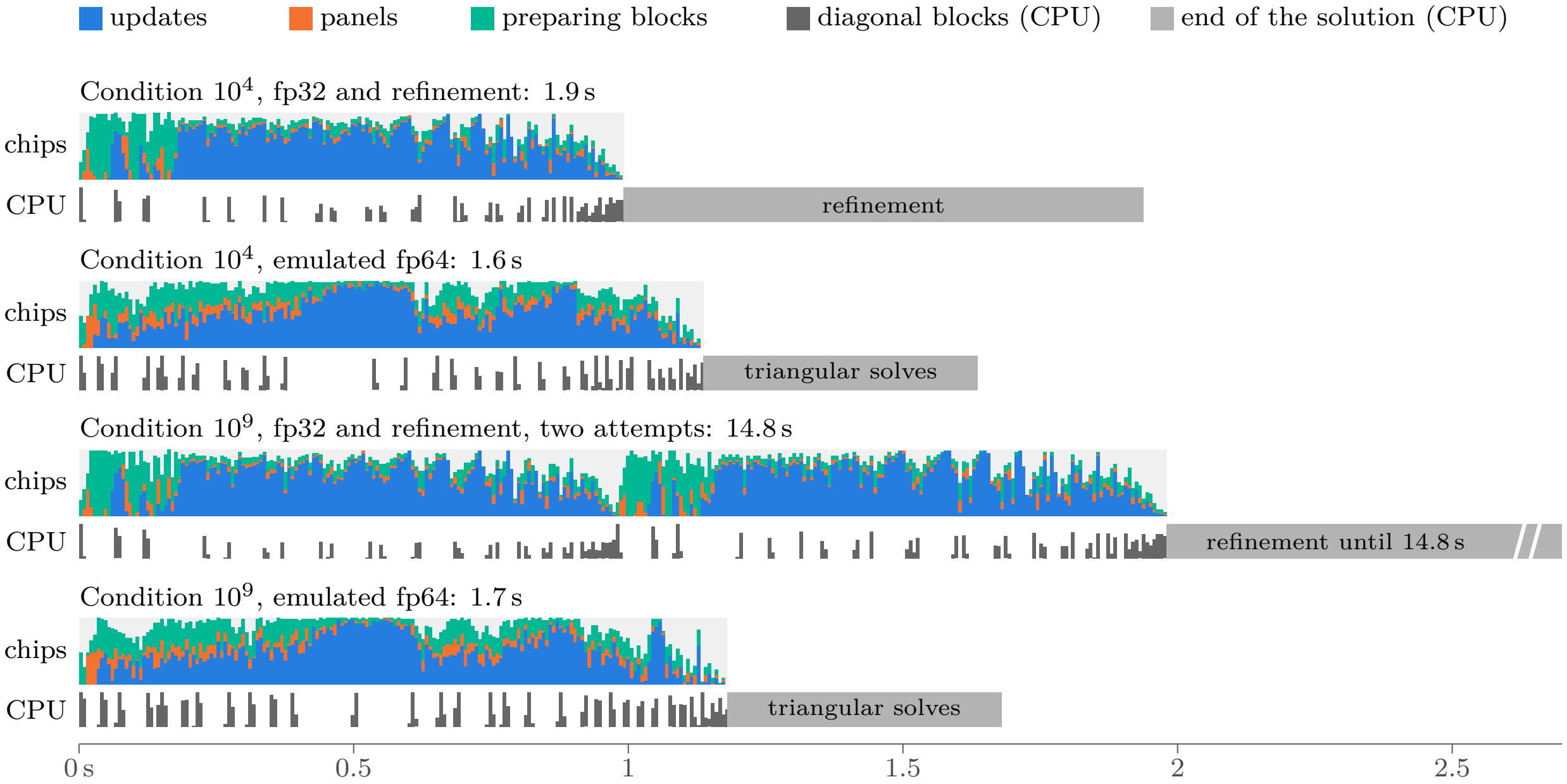}
\caption{Solution of $Ax=b$ at $n=32\,768$ by the two approaches, for two condition numbers, with the total time above each execution. The activity of the chips is the average of the four. At $10^9$, the first fp32 factorization fails and a second one follows, and the
refinement is cut: it lasts 12.8\,s, until 14.8\,s. The time starts at the first task, whereas the times of Figure~\ref{fig:refinement} also include the preparation of the matrix on the CPU.}
\label{fig:trace-refine}
\end{figure*}

Figure~\ref{fig:trace-refine} shows where the time goes at $n=32\,768$. At the condition number $10^4$, the two approaches are similar: the chips factorize the matrix, then the CPU ends the solution. At $10^9$, we
can see the two fp32 factorizations, the first of which fails, followed by a refinement on the CPU that takes most of the time while the chips are idle.

\subsection{Direct transfers and scaling}
\label{sec:evaluation:scaling}
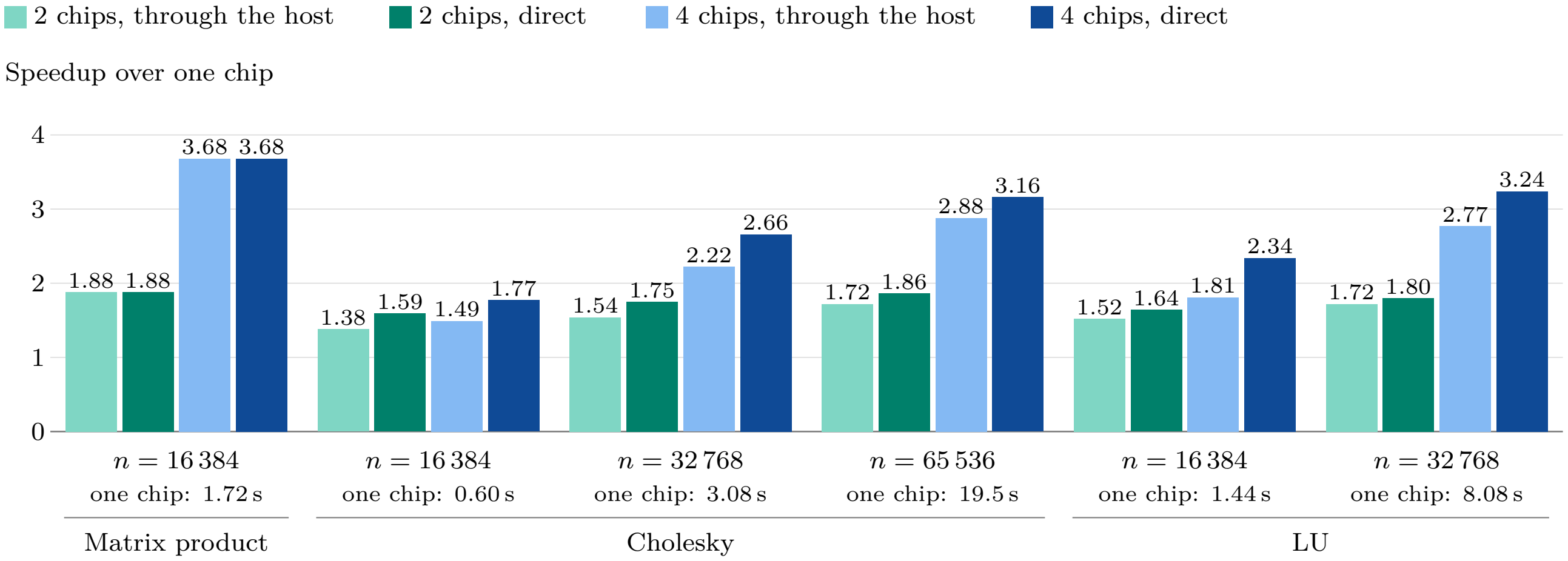
\begin{figure*}[tbp]
\centering
\begin{tikzpicture}[x=1mm,y=1mm,font=\footnotesize]
\definecolor{bars1}{HTML}{F47230}
\definecolor{bara}{HTML}{84B9F3}
\definecolor{barb}{HTML}{257DE0}
\definecolor{barc}{HTML}{0F4A96}
\definecolor{barcpu}{HTML}{8A8A8A}
\definecolor{barn1}{HTML}{7FD6C4}
\definecolor{barn2}{HTML}{00806A}
\definecolor{bars1l}{HTML}{FBC4A4}
\fill[barn1] (0,44) rectangle +(2.4,2.4); \node[anchor=west,inner sep=1.5pt] at (2.6,45.2) {2 chips, through the host};
\fill[barn2] (42,44) rectangle +(2.4,2.4); \node[anchor=west,inner sep=1.5pt] at (44.6,45.2) {2 chips, direct};
\fill[bara] (70,44) rectangle +(2.4,2.4); \node[anchor=west,inner sep=1.5pt] at (72.6,45.2) {4 chips, through the host};
\fill[barc] (112,44) rectangle +(2.4,2.4); \node[anchor=west,inner sep=1.5pt] at (114.6,45.2) {4 chips, direct};
\node[anchor=west,inner sep=0pt] at (0,39) {Speedup over one chip};
\draw[black!50,line width=0.5pt] (5,0) -- (170,0); \node[anchor=east,inner sep=1.5pt] at (5,0) {0};
\draw[black!14,line width=0.3pt] (5,8.09524) -- (170,8.09524); \node[anchor=east,inner sep=1.5pt] at (5,8.09524) {1};
\draw[black!14,line width=0.3pt] (5,16.1905) -- (170,16.1905); \node[anchor=east,inner sep=1.5pt] at (5,16.1905) {2};
\draw[black!14,line width=0.3pt] (5,24.2857) -- (170,24.2857); \node[anchor=east,inner sep=1.5pt] at (5,24.2857) {3};
\draw[black!14,line width=0.3pt] (5,32.381) -- (170,32.381); \node[anchor=east,inner sep=1.5pt] at (5,32.381) {4};
\node[anchor=base] at (18.75,-4) {$n=16\,384$};
\fill[barn1] (6.650,0) rectangle +(5.6,15.219); \node[anchor=south,inner sep=1.2pt,font=\scriptsize] at (9.450,15.219) {1.88};
\fill[barn2] (12.850,0) rectangle +(5.6,15.219); \node[anchor=south,inner sep=1.2pt,font=\scriptsize] at (15.650,15.219) {1.88};
\fill[bara] (19.050,0) rectangle +(5.6,29.790); \node[anchor=south,inner sep=1.2pt,font=\scriptsize] at (21.850,29.790) {3.68};
\fill[barc] (25.250,0) rectangle +(5.6,29.790); \node[anchor=south,inner sep=1.2pt,font=\scriptsize] at (28.050,29.790) {3.68};
\node[anchor=base] at (46.25,-4) {$n=16\,384$};
\fill[barn1] (34.150,0) rectangle +(5.6,11.171); \node[anchor=south,inner sep=1.2pt,font=\scriptsize] at (36.950,11.171) {1.38};
\fill[barn2] (40.350,0) rectangle +(5.6,12.871); \node[anchor=south,inner sep=1.2pt,font=\scriptsize] at (43.150,12.871) {1.59};
\fill[bara] (46.550,0) rectangle +(5.6,12.062); \node[anchor=south,inner sep=1.2pt,font=\scriptsize] at (49.350,12.062) {1.49};
\fill[barc] (52.750,0) rectangle +(5.6,14.329); \node[anchor=south,inner sep=1.2pt,font=\scriptsize] at (55.550,14.329) {1.77};
\node[anchor=base] at (73.75,-4) {$n=32\,768$};
\fill[barn1] (61.650,0) rectangle +(5.6,12.467); \node[anchor=south,inner sep=1.2pt,font=\scriptsize] at (64.450,12.467) {1.54};
\fill[barn2] (67.850,0) rectangle +(5.6,14.167); \node[anchor=south,inner sep=1.2pt,font=\scriptsize] at (70.650,14.167) {1.75};
\fill[bara] (74.050,0) rectangle +(5.6,17.971); \node[anchor=south,inner sep=1.2pt,font=\scriptsize] at (76.850,17.971) {2.22};
\fill[barc] (80.250,0) rectangle +(5.6,21.533); \node[anchor=south,inner sep=1.2pt,font=\scriptsize] at (83.050,21.533) {2.66};
\node[anchor=base] at (101.25,-4) {$n=65\,536$};
\fill[barn1] (89.150,0) rectangle +(5.6,13.924); \node[anchor=south,inner sep=1.2pt,font=\scriptsize] at (91.950,13.924) {1.72};
\fill[barn2] (95.350,0) rectangle +(5.6,15.057); \node[anchor=south,inner sep=1.2pt,font=\scriptsize] at (98.150,15.057) {1.86};
\fill[bara] (101.550,0) rectangle +(5.6,23.314); \node[anchor=south,inner sep=1.2pt,font=\scriptsize] at (104.350,23.314) {2.88};
\fill[barc] (107.750,0) rectangle +(5.6,25.581); \node[anchor=south,inner sep=1.2pt,font=\scriptsize] at (110.550,25.581) {3.16};
\node[anchor=base] at (128.75,-4) {$n=16\,384$};
\fill[barn1] (116.650,0) rectangle +(5.6,12.305); \node[anchor=south,inner sep=1.2pt,font=\scriptsize] at (119.450,12.305) {1.52};
\fill[barn2] (122.850,0) rectangle +(5.6,13.276); \node[anchor=south,inner sep=1.2pt,font=\scriptsize] at (125.650,13.276) {1.64};
\fill[bara] (129.050,0) rectangle +(5.6,14.652); \node[anchor=south,inner sep=1.2pt,font=\scriptsize] at (131.850,14.652) {1.81};
\fill[barc] (135.250,0) rectangle +(5.6,18.943); \node[anchor=south,inner sep=1.2pt,font=\scriptsize] at (138.050,18.943) {2.34};
\node[anchor=base] at (156.25,-4) {$n=32\,768$};
\fill[barn1] (144.150,0) rectangle +(5.6,13.924); \node[anchor=south,inner sep=1.2pt,font=\scriptsize] at (146.950,13.924) {1.72};
\fill[barn2] (150.350,0) rectangle +(5.6,14.571); \node[anchor=south,inner sep=1.2pt,font=\scriptsize] at (153.150,14.571) {1.80};
\fill[bara] (156.550,0) rectangle +(5.6,22.424); \node[anchor=south,inner sep=1.2pt,font=\scriptsize] at (159.350,22.424) {2.77};
\fill[barc] (162.750,0) rectangle +(5.6,26.229); \node[anchor=south,inner sep=1.2pt,font=\scriptsize] at (165.550,26.229) {3.24};
\node[anchor=base,font=\scriptsize] at (18.75,-7.6) {one chip: 1.72\,s};
\node[anchor=base,font=\scriptsize] at (46.25,-7.6) {one chip: 0.60\,s};
\node[anchor=base,font=\scriptsize] at (73.75,-7.6) {one chip: 3.08\,s};
\node[anchor=base,font=\scriptsize] at (101.25,-7.6) {one chip: 19.5\,s};
\node[anchor=base,font=\scriptsize] at (128.75,-7.6) {one chip: 1.44\,s};
\node[anchor=base,font=\scriptsize] at (156.25,-7.6) {one chip: 8.08\,s};
\draw[black!50,line width=.4pt] (6.5,-9.4) -- (31,-9.4); \node[anchor=base] at (18.75,-13) {Matrix product};
\draw[black!50,line width=.4pt] (34,-9.4) -- (113.5,-9.4); \node[anchor=base] at (73.75,-13) {Cholesky};
\draw[black!50,line width=.4pt] (116.5,-9.4) -- (168.5,-9.4); \node[anchor=base] at (142.5,-13) {LU};
\end{tikzpicture}
\caption{Speedup over one chip for the same matrix, with copies through the host or directly between neighbors.}
\label{fig:scaling}
\end{figure*}

Figure~\ref{fig:scaling} gives the speedup of the dense operations on 2 and 4 chips; the two chips are neighbors on the ring. We can see that the matrix product scales
almost perfectly, whereas the factorizations scale better as the matrix grows: on four chips with direct copies, the speedup of Cholesky goes from 1.8 to 3.2. The direct copies always
help the factorizations, whereas they have no effect on the product, whose tasks exchange little data. We do not give the product at $n=32\,768$, because it does not fit in the memory of one or two chips: we estimate that the three matrices and the residues of the
two slabs in progress take 50\,GiB on one chip and 36\,GiB on each of two chips, for 32\,GiB of memory, against 23\,GiB on each of four chips. StarPU then has to move blocks to the
memory of the host and back during the computation, which makes the product abnormally slow.

With the same amount of memory per chip, the speed per chip is constant for Cholesky, with 3.8\,TFlop/s on one chip at $n=32\,768$, and on each of the four chips at $n=65\,536$ with direct
copies, against 3.4\,TFlop/s without them, and for the product, with 5.1 to 5.2\,TFlop/s.

\begin{figure*}[tbp]
\centering
\input{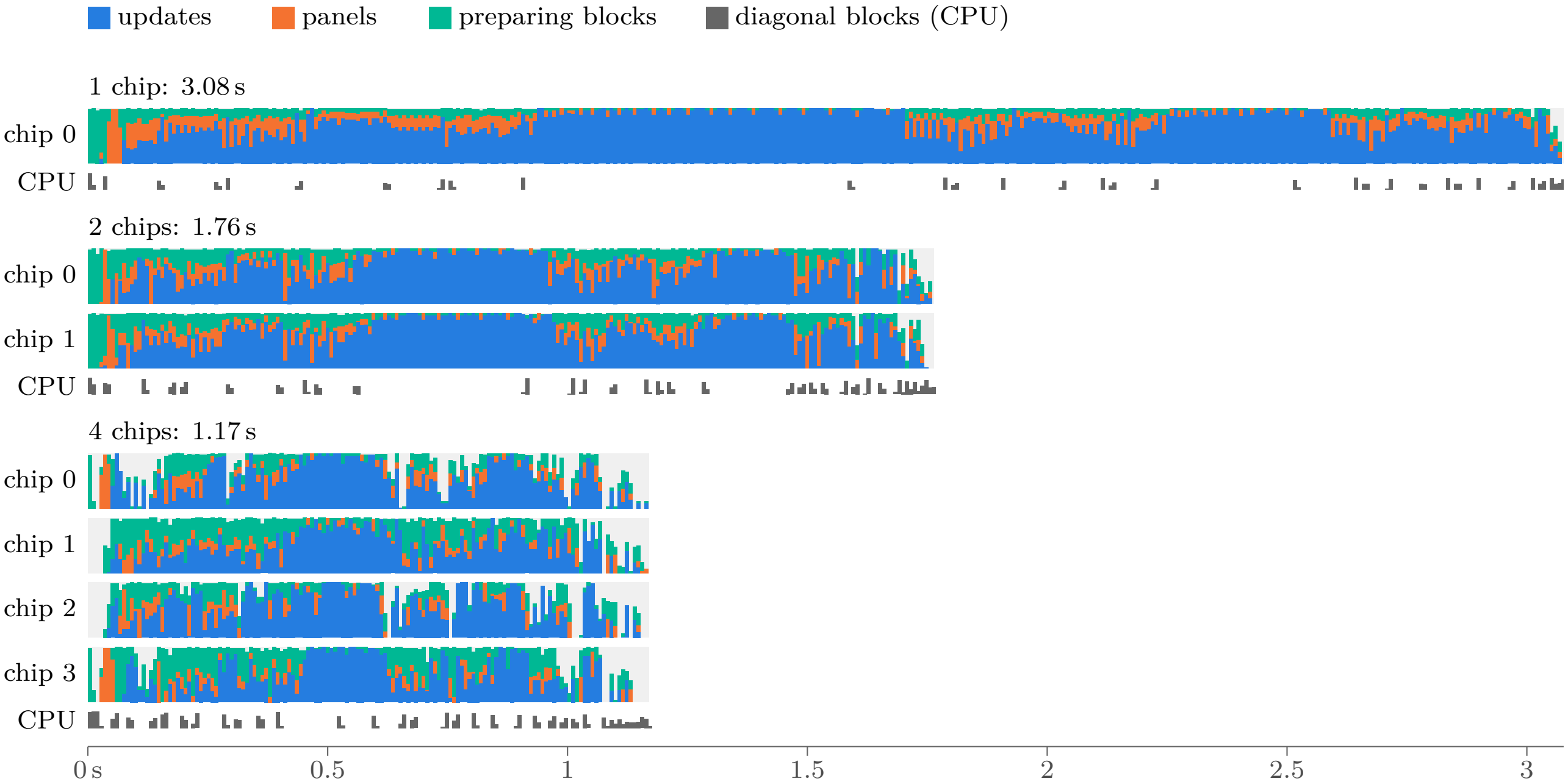}
\caption{Activity of the chips over time for the Cholesky factorization at $n=32\,768$ on 1, 2 and 4 chips.}
\label{fig:timeline}
\end{figure*}

Traces of the Cholesky factorization show two causes for the loss, whose weights depend on the size (Figure~\ref{fig:timeline}). At $n=16\,384$, the four chips are idle 45\,\% of the time,
often while the CPU factors a diagonal block. At $n=65\,536$, they are idle 8\,\% of the time only, and more than half of the loss is additional work: a block read on several chips is converted on
each of them. Preparing the blocks thus takes 4.2\,s of chip time in all, instead of 1.2\,s on one chip. Without the direct copies, it takes 7.4\,s, while the idle time remains about the same.

\subsection{Sparse kernels and solvers}
\label{sec:evaluation:sparse}
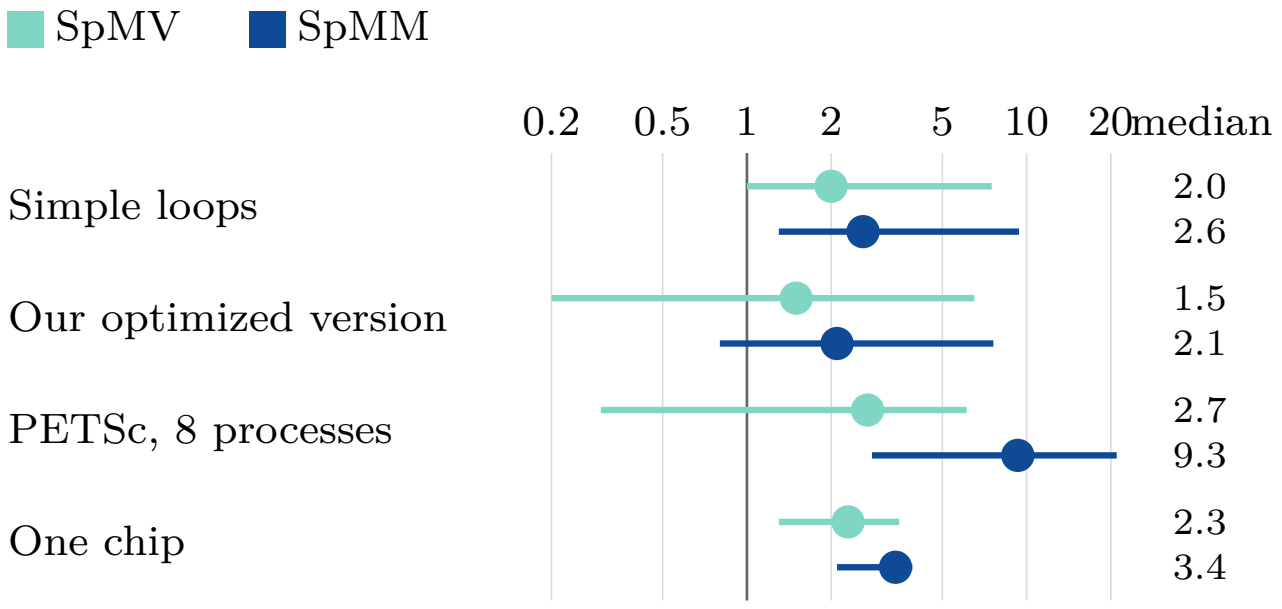
\begin{figure}[tbp]
\centering
\begin{tikzpicture}[x=1mm,y=1mm,font=\footnotesize]
\definecolor{bars1}{HTML}{F47230}
\definecolor{bara}{HTML}{84B9F3}
\definecolor{barb}{HTML}{257DE0}
\definecolor{barc}{HTML}{0F4A96}
\definecolor{barcpu}{HTML}{8A8A8A}
\definecolor{barn1}{HTML}{7FD6C4}
\definecolor{barn2}{HTML}{00806A}
\definecolor{bars1l}{HTML}{FBC4A4}
\fill[barn1] (0,7) rectangle +(2.4,2.4); \node[anchor=west,inner sep=1.5pt] at (2.6,8.2) {SpMV};
\fill[barc] (16,7) rectangle +(2.4,2.4); \node[anchor=west,inner sep=1.5pt] at (18.6,8.2) {SpMM};
\node[anchor=base] at (79,1.2) {median};
\draw[black!14,line width=0.3pt] (36.00,0) -- (36.00,-29.6); \node[anchor=base] at (36.00,1.2) {0.2};
\draw[black!14,line width=0.3pt] (43.36,0) -- (43.36,-29.6); \node[anchor=base] at (43.36,1.2) {0.5};
\draw[black!60,line width=0.5pt] (48.93,0) -- (48.93,-29.6); \node[anchor=base] at (48.93,1.2) {1};
\draw[black!14,line width=0.3pt] (54.50,0) -- (54.50,-29.6); \node[anchor=base] at (54.50,1.2) {2};
\draw[black!14,line width=0.3pt] (61.86,0) -- (61.86,-29.6); \node[anchor=base] at (61.86,1.2) {5};
\draw[black!14,line width=0.3pt] (67.43,0) -- (67.43,-29.6); \node[anchor=base] at (67.43,1.2) {10};
\draw[black!14,line width=0.3pt] (73.00,0) -- (73.00,-29.6); \node[anchor=base] at (73.00,1.2) {20};
\node[anchor=west,inner sep=0pt] at (0,-3.7) {Simple loops};
\draw[barn1,line width=1.2pt] (48.93,-2.20) -- (65.12,-2.20); \fill[barn1] (54.50,-2.20) circle (1.1);
\node[anchor=west,inner sep=1.5pt,font=\scriptsize] at (76.5,-2.20) {2.0};
\draw[barc,line width=1.2pt] (51.04,-5.20) -- (66.93,-5.20); \fill[barc] (56.61,-5.20) circle (1.1);
\node[anchor=west,inner sep=1.5pt,font=\scriptsize] at (76.5,-5.20) {2.6};
\node[anchor=west,inner sep=0pt] at (0,-11.1) {Our optimized version};
\draw[barn1,line width=1.2pt] (36.00,-9.60) -- (63.97,-9.60); \fill[barn1] (52.19,-9.60) circle (1.1);
\node[anchor=west,inner sep=1.5pt,font=\scriptsize] at (76.5,-9.60) {1.5};
\draw[barc,line width=1.2pt] (47.14,-12.60) -- (65.23,-12.60); \fill[barc] (54.89,-12.60) circle (1.1);
\node[anchor=west,inner sep=1.5pt,font=\scriptsize] at (76.5,-12.60) {2.1};
\node[anchor=west,inner sep=0pt] at (0,-18.5) {PETSc, 8 processes};
\draw[barn1,line width=1.2pt] (39.26,-17.00) -- (63.46,-17.00); \fill[barn1] (56.91,-17.00) circle (1.1);
\node[anchor=west,inner sep=1.5pt,font=\scriptsize] at (76.5,-17.00) {2.7};
\draw[barc,line width=1.2pt] (57.20,-20.00) -- (73.39,-20.00); \fill[barc] (66.85,-20.00) circle (1.1);
\node[anchor=west,inner sep=1.5pt,font=\scriptsize] at (76.5,-20.00) {9.3};
\node[anchor=west,inner sep=0pt] at (0,-25.9) {One chip};
\draw[barn1,line width=1.2pt] (51.04,-24.40) -- (59.00,-24.40); \fill[barn1] (55.62,-24.40) circle (1.1);
\node[anchor=west,inner sep=1.5pt,font=\scriptsize] at (76.5,-24.40) {2.3};
\draw[barc,line width=1.2pt] (54.89,-27.40) -- (59.87,-27.40); \fill[barc] (58.76,-27.40) circle (1.1);
\node[anchor=west,inner sep=1.5pt,font=\scriptsize] at (76.5,-27.40) {3.4};
\end{tikzpicture}
\caption{Speedup of the sparse products on four chips, in double-fp32, over fp64 versions on the CPU and over one chip, on a logarithmic scale: median (dot) and range (line) over 19
matrices.}
\label{fig:sparse-products}
\end{figure}

\paragraph{Products.} We compare the products in double-fp32 on the chips with three fp64 versions on the CPU, on the 19 sparse matrices listed in Section~\ref{sec:evaluation:setup}: simple loops over the CSR format, our
versions optimized for this processor, and PETSc. For each of our CPU versions, we keep the faster of 8 and 16 threads. We can see in Figure~\ref{fig:sparse-products} that four chips are 1.5 times faster than our
optimized code for the product by a vector (SpMV), and 2.1 times for the product by 32 vectors (SpMM), in median. However, the results depend on the matrix: the chips are slower than the
optimized code on 8 of the 19 matrices for SpMV, and on 2 of them for SpMM. These are mostly small matrices, for which the CPU seems to benefit from its caches. Moreover, the products are less accurate than
in fp64: the largest error, relative to $\sum_j |a_{ij} x_j|$, is about $3\cdot10^{-14}$ for SpMV and $7\cdot10^{-14}$ for SpMM (medians), against $10^{-16}$.

\begin{figure*}[tbp]
\centering
\begin{tikzpicture}[x=1mm,y=1mm,font=\footnotesize]
\definecolor{bars1}{HTML}{F47230}
\definecolor{bara}{HTML}{84B9F3}
\definecolor{barb}{HTML}{257DE0}
\definecolor{barc}{HTML}{0F4A96}
\definecolor{barcpu}{HTML}{8A8A8A}
\definecolor{barn1}{HTML}{7FD6C4}
\definecolor{barn2}{HTML}{00806A}
\definecolor{bars1l}{HTML}{FBC4A4}
\fill[barcpu] (0,44) rectangle +(2.4,2.4); \node[anchor=west,inner sep=1.5pt] at (2.6,45.2) {CG in fp32, scaling};
\fill[bara] (36,44) rectangle +(2.4,2.4); \node[anchor=west,inner sep=1.5pt] at (38.6,45.2) {approximate inverse, pattern of $A$};
\fill[barb] (91,44) rectangle +(2.4,2.4); \node[anchor=west,inner sep=1.5pt] at (93.6,45.2) {about that of $A^2$};
\fill[barc] (123,44) rectangle +(2.4,2.4); \node[anchor=west,inner sep=1.5pt] at (125.6,45.2) {applied in fp32 (final version)};
\node[anchor=west,inner sep=0pt] at (2,39) {Time relative to the CG in double-fp32 with the scaling by the diagonal};
\draw[black!50,line width=0.5pt] (7,0) -- +(163.8,0); \node[anchor=east,inner sep=1.5pt] at (7,0) {0};
\draw[black!14,line width=0.3pt] (7,11.3333) -- +(163.8,0); \node[anchor=east,inner sep=1.5pt] at (7,11.3333) {0.5};
\draw[black!14,line width=0.3pt] (7,22.6667) -- +(163.8,0); \node[anchor=east,inner sep=1.5pt] at (7,22.6667) {1};
\draw[black!14,line width=0.3pt] (7,34) -- +(163.8,0); \node[anchor=east,inner sep=1.5pt] at (7,34) {1.5};
\fill[barcpu] (7.90,0) rectangle +(2.4,13.296);
\fill[bara] (10.70,0) rectangle +(2.4,27.873);
\fill[barb] (13.50,0) rectangle +(2.4,25.790);
\fill[barc] (16.30,0) rectangle +(2.4,19.976);
\node[anchor=base,font=\scriptsize] at (13.30,-3.6) {Dubcova3};
\node[anchor=base,font=\scriptsize,text=black!65] at (13.30,-10.4) {$5\cdot10^3$};
\fill[barcpu] (20.50,0) rectangle +(2.4,20.447);
\fill[bara] (23.30,0) rectangle +(2.4,20.813);
\fill[barb] (26.10,0) rectangle +(2.4,25.356);
\fill[barc] (28.90,0) rectangle +(2.4,20.752);
\node[anchor=base,font=\scriptsize] at (25.90,-3.6) {consph};
\node[anchor=base,font=\scriptsize,text=black!65] at (25.90,-10.4) {$3\cdot10^4$};
\fill[barcpu] (33.10,0) rectangle +(2.4,19.742);
\fill[bara] (35.90,0) rectangle +(2.4,25.080);
\fill[barb] (38.70,0) rectangle +(2.4,19.267);
\fill[barc] (41.50,0) rectangle +(2.4,16.472);
\node[anchor=base,font=\scriptsize] at (38.50,-3.6) {parabolic};
\node[anchor=base,font=\scriptsize] at (38.50,-6.6) {\_fem};
\node[anchor=base,font=\scriptsize,text=black!65] at (38.50,-10.4) {$2\cdot10^5$};
\fill[barcpu] (45.70,0) rectangle +(2.4,17.867);
\fill[bara] (48.50,0) rectangle +(2.4,20.194);
\fill[barb] (51.30,0) rectangle +(2.4,18.496);
\fill[barc] (54.10,0) rectangle +(2.4,15.413);
\node[anchor=base,font=\scriptsize] at (51.10,-3.6) {G2};
\node[anchor=base,font=\scriptsize] at (51.10,-6.6) {\_circuit};
\node[anchor=base,font=\scriptsize,text=black!65] at (51.10,-10.4) {$2\cdot10^5$};
\fill[barcpu] (58.30,0) rectangle +(2.4,25.143);
\fill[bara] (61.10,0) rectangle +(2.4,18.857);
\fill[barb] (63.90,0) rectangle +(2.4,16.476);
\fill[barc] (66.70,0) rectangle +(2.4,16.086);
\node[anchor=base,font=\scriptsize] at (63.70,-3.6) {thermal1};
\node[anchor=base,font=\scriptsize,text=black!65] at (63.70,-10.4) {$3\cdot10^5$};
\fill[barcpu] (70.90,0) rectangle +(2.4,12.900);
\fill[bara] (73.70,0) rectangle +(2.4,15.816);
\fill[barb] (76.50,0) rectangle +(2.4,12.000);
\fill[barc] (79.30,0) rectangle +(2.4,9.238);
\node[anchor=base,font=\scriptsize] at (76.30,-3.6) {shipsec1};
\node[anchor=base,font=\scriptsize,text=black!65] at (76.30,-10.4) {$3\cdot10^5$};
\fill[barcpu] (83.50,0) rectangle +(2.4,26.742);
\fill[bara] (86.30,0) rectangle +(2.4,22.637);
\fill[barb] (89.10,0) rectangle +(2.4,18.206);
\fill[barc] (91.90,0) rectangle +(2.4,13.608);
\node[anchor=base,font=\scriptsize] at (88.90,-3.6) {apache2};
\node[anchor=base,font=\scriptsize,text=black!65] at (88.90,-10.4) {$1\cdot10^6$};
\node[rotate=90,anchor=west,inner sep=1pt,font=\scriptsize,text=black!65] at (97.30,0) {not solved};
\fill[bara] (98.90,0) rectangle +(2.4,21.141);
\fill[barb] (101.70,0) rectangle +(2.4,21.050);
\fill[barc] (104.50,0) rectangle +(2.4,16.477);
\node[anchor=base,font=\scriptsize] at (101.50,-3.6) {thermal2};
\node[anchor=base,font=\scriptsize,text=black!65] at (101.50,-10.4) {$5\cdot10^6$};
\node[rotate=90,anchor=west,inner sep=1pt,font=\scriptsize,text=black!65] at (109.90,0) {not solved};
\fill[bara] (111.50,0) rectangle +(2.4,24.699);
\fill[barb] (114.30,0) rectangle +(2.4,18.440);
\fill[barc] (117.10,0) rectangle +(2.4,15.382);
\node[anchor=base,font=\scriptsize] at (114.10,-3.6) {ecology2};
\node[anchor=base,font=\scriptsize,text=black!65] at (114.10,-10.4) {$6\cdot10^7$};
\node[rotate=90,anchor=west,inner sep=1pt,font=\scriptsize,text=black!65] at (122.50,0) {not solved};
\fill[bara] (124.10,0) rectangle +(2.4,19.497);
\fill[barb] (126.90,0) rectangle +(2.4,18.029);
\fill[barc] (129.70,0) rectangle +(2.4,14.718);
\node[anchor=base,font=\scriptsize] at (126.70,-3.6) {tmt\_sym};
\node[anchor=base,font=\scriptsize,text=black!65] at (126.70,-10.4) {$3\cdot10^8$};
\node[rotate=90,anchor=west,inner sep=1pt,font=\scriptsize,text=black!65] at (135.10,0) {not solved};
\fill[bara] (136.70,0) rectangle +(2.4,2.377);
\fill[barb] (139.50,0) rectangle +(2.4,1.826);
\fill[barc] (142.30,0) rectangle +(2.4,2.063);
\node[anchor=base,font=\scriptsize] at (139.30,-3.6) {pwtk};
\node[anchor=base,font=\scriptsize,text=black!65] at (139.30,-10.4) {$3\cdot10^8$};
\node[rotate=90,anchor=west,inner sep=1pt,font=\scriptsize,text=black!65] at (147.70,0) {not solved};
\fill[bara] (149.30,0) rectangle +(2.4,31.222);
\fill[barb] (152.10,0) rectangle +(2.4,26.884);
\fill[barc] (154.90,0) rectangle +(2.4,21.649);
\node[anchor=base,font=\scriptsize] at (151.90,-3.6) {cant};
\node[anchor=base,font=\scriptsize,text=black!65] at (151.90,-10.4) {$6\cdot10^{10}$};
\node[rotate=90,anchor=west,inner sep=1pt,font=\scriptsize,text=black!65] at (160.30,0) {not solved};
\fill[bara] (161.90,0) rectangle +(2.4,14.534);
\fill[barb] (164.70,0) rectangle +(2.4,12.469);
\fill[barc] (167.50,0) rectangle +(2.4,10.359);
\node[anchor=base,font=\scriptsize] at (164.50,-3.6) {pdb1HYS};
\node[anchor=base,font=\scriptsize,text=black!65] at (164.50,-10.4) {$4\cdot10^{11}$};
\draw[black,line width=.6pt,dashed] (7,22.6667) -- +(163.8,0);
\end{tikzpicture}
\caption{Steps of our CG on four chips, for 32 right-hand sides: time relative to the CG in double-fp32 with the scaling by the diagonal (dashed line), setup included. The matrices are ordered by estimated condition number, given under their names. The dashed line and the final version are
medians of three runs; the other steps were measured once or twice when we added them, and the two series agree within 5\,\% where both exist.}
\label{fig:cg}
\end{figure*}
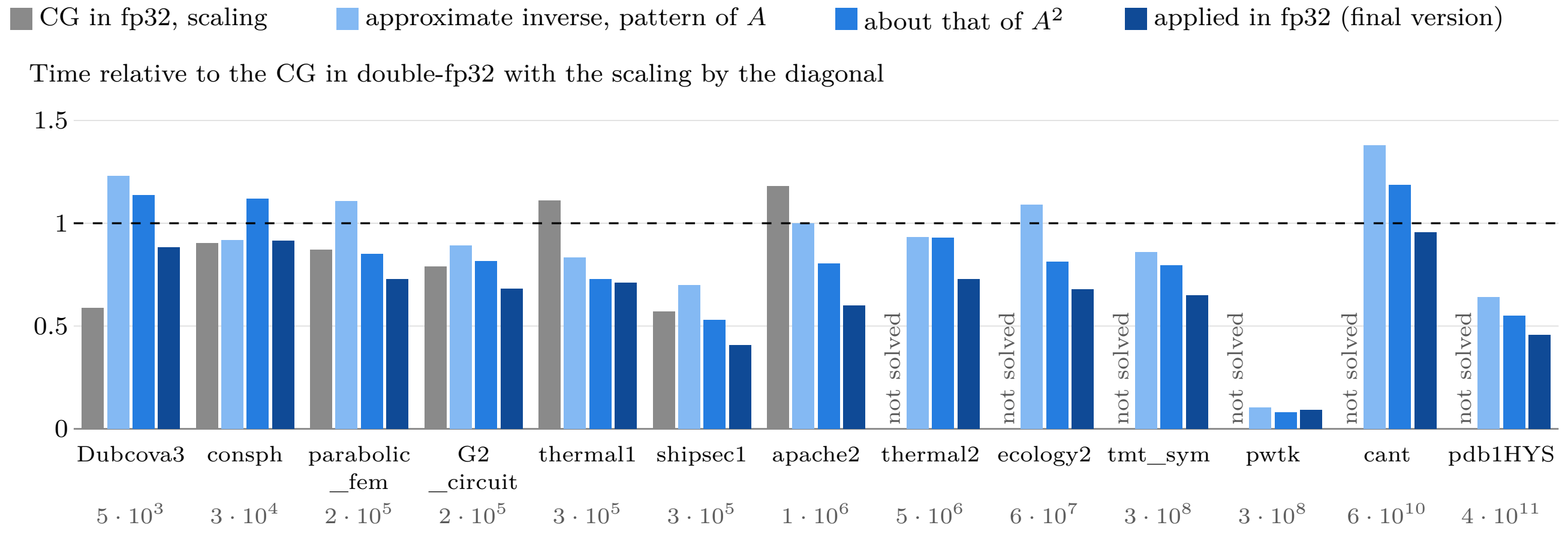

\paragraph{Conjugate gradient.} For each of the 13 positive definite matrices of this set (Section~\ref{sec:evaluation:setup}), we solve 32 systems at once, that is to say one matrix with 32 right-hand sides. The estimated condition numbers of these matrices go
from $5\cdot10^3$ to $4\cdot10^{11}$ after a scaling by the diagonal. We estimate them from the coefficients of the CG in double-fp32, which gives a lower bound.
Mixed-precision iterative methods do not always reach the accuracy of fp64: they may diverge, or stagnate at a lower accuracy. Avoiding these two failures
on all these matrices was the main difficulty. Our first version iterated in fp32, and regularly replaced the residual by one
computed in double-fp32. It only solves the 7 matrices whose condition number is at most about $10^6$ (Figure~\ref{fig:cg}). On two of the others, \texttt{cant} and \texttt{pdb1HYS}, we studied the failure with a prototype on the CPU: once rounded to fp32, the matrix is no longer
numerically positive definite, and the CG diverges. Keeping the matrix in fp64 and only the vectors in fp32 removes this problem, but the residual then stagnates far from the accuracy of fp64. We therefore run the whole iteration in double-fp32, including the dot products and the
scalars. This was still not enough for these two matrices, on which the residual stagnated again after its first replacement, which we explain by search directions that no longer match the new residual. Dropping these directions when a pass ends because the accuracy of
double-fp32 is reached (Algorithm~\ref{alg:cg}) solved this last problem: the 13 matrices are now solved, with a backward error of at most $5\cdot10^{-14}$.

Figure~\ref{fig:cg} also shows the price of this robustness, and how the preconditioner compensates for it. Where both work, the CG in double-fp32 takes between 0.85 and 1.8 times as long as the one in fp32. With the scaling by the diagonal, it needs 94\,456 iterations on \texttt{pwtk}: an
approximate inverse with the sparsity pattern of $A$ makes it 9.5 times faster on this matrix, but slower on 4 others, because it adds two sparse products to each iteration. A denser pattern, close to that of $A^2$, reduces the number of iterations further, but the CG is still slower than with the scaling on 3 matrices.
Finally, the preconditioner is the only part of the iteration that we could move back to fp32 while still solving the 13 matrices efficiently. The final version is thus faster than the scaling on the 13 matrices, setup included: by 5 to 59\,\% less time on 12 of them, and from 450 to 41\,s on \texttt{pwtk}, although the roundings of
fp32 cost 62\,\% more iterations on this one. On the other hand, this robustness is not necessary when the matrix is well conditioned, and fp32 then remains the best choice: on \texttt{Dubcova3}, which has the smallest condition number, the CG in fp32 takes 0.83\,s, against 1.25\,s for the final version, and the two are equivalent on \texttt{consph}.

However, these matrices are small, with at most 1.2 million rows, and their
factors remain sparse: our direct solver, which factorizes all their fronts on the CPU, is 2 to 55 times faster in total time.

\begin{figure}[tbp]
\centering
\begin{tikzpicture}[x=1mm,y=1mm,font=\footnotesize]
\definecolor{bars1}{HTML}{F47230}
\definecolor{bara}{HTML}{84B9F3}
\definecolor{barb}{HTML}{257DE0}
\definecolor{barc}{HTML}{0F4A96}
\definecolor{barcpu}{HTML}{8A8A8A}
\definecolor{barn1}{HTML}{7FD6C4}
\definecolor{barn2}{HTML}{00806A}
\definecolor{bars1l}{HTML}{FBC4A4}
\fill[barcpu] (0,44) rectangle +(2.4,2.4); \node[anchor=west,inner sep=1.5pt] at (2.6,45.2) {CPU, not optimized};
\fill[bara] (32,44) rectangle +(2.4,2.4); \node[anchor=west,inner sep=1.5pt] at (34.6,45.2) {1 chip};
\fill[barb] (46,44) rectangle +(2.4,2.4); \node[anchor=west,inner sep=1.5pt] at (48.6,45.2) {2 chips};
\fill[barc] (61,44) rectangle +(2.4,2.4); \node[anchor=west,inner sep=1.5pt] at (63.6,45.2) {4 chips};
\draw[black,line width=.6pt,dashed] (5,11.7241) -- (83,11.7241);
\node[anchor=west,inner sep=0pt] at (0,39) {Speedup over our optimized CPU version};
\draw[black!50,line width=0.5pt] (5,0) -- (83,0); \node[anchor=east,inner sep=1.5pt] at (5,0) {0};
\draw[black!14,line width=0.3pt] (5,11.7241) -- (83,11.7241); \node[anchor=east,inner sep=1.5pt] at (5,11.7241) {1};
\draw[black!14,line width=0.3pt] (5,23.4483) -- (83,23.4483); \node[anchor=east,inner sep=1.5pt] at (5,23.4483) {2};
\node[anchor=base] at (14.75,-4) {$80^3$};
\fill[barcpu] (5.650,0) rectangle +(4.1,9.090); \node[anchor=south,inner sep=.6pt,yshift=.6pt,fill=white,font=\scriptsize] at (7.700,9.090) {0.8};
\fill[bara] (10.350,0) rectangle +(4.1,12.021); \node[anchor=south,inner sep=.6pt,yshift=.6pt,fill=white,font=\scriptsize] at (12.400,12.021) {1.0};
\fill[barb] (15.050,0) rectangle +(4.1,12.761); \node[anchor=south,inner sep=.6pt,yshift=.6pt,fill=white,font=\scriptsize] at (17.100,12.761) {1.1};
\fill[barc] (19.750,0) rectangle +(4.1,12.860); \node[anchor=south,inner sep=.6pt,yshift=.6pt,fill=white,font=\scriptsize] at (21.800,12.860) {1.1};
\node[anchor=base] at (34.25,-4) {$100^3$};
\fill[barcpu] (25.150,0) rectangle +(4.1,9.724); \node[anchor=south,inner sep=.6pt,yshift=.6pt,fill=white,font=\scriptsize] at (27.200,9.724) {0.8};
\fill[bara] (29.850,0) rectangle +(4.1,14.648); \node[anchor=south,inner sep=.6pt,yshift=.6pt,fill=white,font=\scriptsize] at (31.900,14.648) {1.2};
\fill[barb] (34.550,0) rectangle +(4.1,16.650); \node[anchor=south,inner sep=.6pt,yshift=.6pt,fill=white,font=\scriptsize] at (36.600,16.650) {1.4};
\fill[barc] (39.250,0) rectangle +(4.1,17.194); \node[anchor=south,inner sep=.6pt,yshift=.6pt,fill=white,font=\scriptsize] at (41.300,17.194) {1.5};
\node[anchor=base] at (53.75,-4) {$128^3$};
\fill[barcpu] (44.650,0) rectangle +(4.1,10.475); \node[anchor=south,inner sep=.6pt,yshift=.6pt,fill=white,font=\scriptsize] at (46.700,10.475) {0.9};
\fill[bara] (49.350,0) rectangle +(4.1,18.047); \node[anchor=south,inner sep=.6pt,yshift=.6pt,fill=white,font=\scriptsize] at (51.400,18.047) {1.5};
\fill[barb] (54.050,0) rectangle +(4.1,21.804); \node[anchor=south,inner sep=.6pt,yshift=.6pt,fill=white,font=\scriptsize] at (56.100,21.804) {1.9};
\fill[barc] (58.750,0) rectangle +(4.1,23.621); \node[anchor=south,inner sep=.6pt,yshift=.6pt,fill=white,font=\scriptsize] at (60.800,23.621) {2.0};
\node[anchor=base] at (73.25,-4) {$160^3$};
\fill[barcpu] (64.150,0) rectangle +(4.1,10.875); \node[anchor=south,inner sep=.6pt,yshift=.6pt,fill=white,font=\scriptsize] at (66.200,10.875) {0.9};
\fill[bara] (68.850,0) rectangle +(4.1,20.766); \node[anchor=south,inner sep=.6pt,yshift=.6pt,fill=white,font=\scriptsize] at (70.900,20.766) {1.8};
\fill[barb] (73.550,0) rectangle +(4.1,26.686); \node[anchor=south,inner sep=.6pt,yshift=.6pt,fill=white,font=\scriptsize] at (75.600,26.686) {2.3};
\fill[barc] (78.250,0) rectangle +(4.1,30.253); \node[anchor=south,inner sep=.6pt,yshift=.6pt,fill=white,font=\scriptsize] at (80.300,30.253) {2.6};
\node[anchor=base,font=\scriptsize] at (14.75,-7.6) {CPU: 2.83\,s};
\node[anchor=base,font=\scriptsize] at (34.25,-7.6) {CPU: 9.87\,s};
\node[anchor=base,font=\scriptsize] at (53.75,-7.6) {CPU: 41.1\,s};
\node[anchor=base,font=\scriptsize] at (73.25,-7.6) {CPU: 152.5\,s};
\end{tikzpicture}
\caption{Numerical sparse Cholesky factorization of the 7-point Laplacian on a cube: speedup over our optimized version on the CPU, whose time is given under each grid. The non-optimized
version does not have our optimizations for the caches and for the sharing of the fronts between threads.}
\label{fig:sparse-direct}
\end{figure}
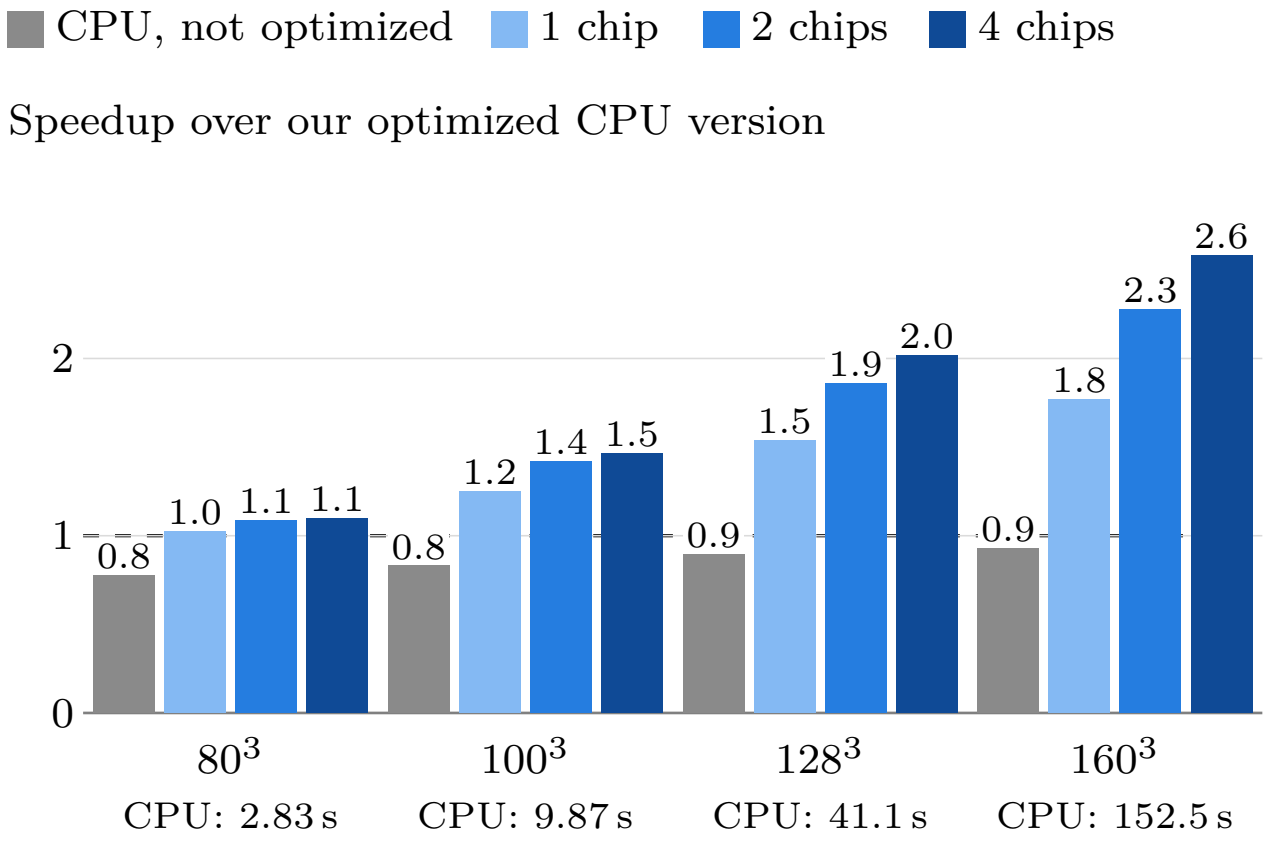

\paragraph{Sparse Cholesky.} The situation differs for three-dimensional problems, whose factors contain large dense blocks. Figure~\ref{fig:sparse-direct} gives the speedup of the
numerical factorization of 3D Laplacians, without the analysis and the triangular solves, which stay on the CPU. We can see that the contribution of the chips grows with the matrix: four
chips are 1.1 times faster than our CPU version on the smallest grid, and 2.6 times on the largest one, on which a single chip already brings a factor of 1.8.

The baseline is our own code on the CPU, whose kernels we tuned for this machine. Its performance is of the same order of magnitude as that of established solvers: with the same ordering, the
factorization takes 9.9, 41.1 and 152.5\,s on the $100^3$, $128^3$ and $160^3$ grids, against 11.7, 45.6 and 161.5\,s for CHOLMOD~\cite{chen2008cholmod}, and 13.6, 56.8 and 212.7\,s for
MUMPS~\cite{amestoy2001mumps}, which are general-purpose solvers.

\begin{figure}[tbp]
\centering
\begin{tikzpicture}[x=1mm,y=1mm,font=\footnotesize]
\definecolor{bars1}{HTML}{F47230}
\definecolor{bara}{HTML}{84B9F3}
\definecolor{barb}{HTML}{257DE0}
\definecolor{barc}{HTML}{0F4A96}
\definecolor{barcpu}{HTML}{8A8A8A}
\definecolor{barn1}{HTML}{7FD6C4}
\definecolor{barn2}{HTML}{00806A}
\definecolor{bars1l}{HTML}{FBC4A4}
\fill[barn1] (0,48) rectangle +(2.4,2.4); \node[anchor=west,inner sep=1.5pt] at (2.6,49.2) {CG: setup};
\fill[barn2] (34,48) rectangle +(2.4,2.4); \node[anchor=west,inner sep=1.5pt] at (36.6,49.2) {CG: iterations};
\fill[bara] (0,43.5) rectangle +(2.4,2.4); \node[anchor=west,inner sep=1.5pt] at (2.6,44.7) {direct: analysis};
\fill[barc] (27,43.5) rectangle +(2.4,2.4); \node[anchor=west,inner sep=1.5pt] at (29.6,44.7) {factorization};
\fill[barb] (50,43.5) rectangle +(2.4,2.4); \node[anchor=west,inner sep=1.5pt] at (52.6,44.7) {triangular solves};
\node[anchor=west,inner sep=0pt] at (0,39) {Total time (s)};
\draw[black!50,line width=0.5pt] (5,0) -- (83,0); \node[anchor=east,inner sep=1.5pt] at (5,0) {0};
\draw[black!14,line width=0.3pt] (5,9.44444) -- (83,9.44444); \node[anchor=east,inner sep=1.5pt] at (5,9.44444) {10};
\draw[black!14,line width=0.3pt] (5,18.8889) -- (83,18.8889); \node[anchor=east,inner sep=1.5pt] at (5,18.8889) {20};
\draw[black!14,line width=0.3pt] (5,28.3333) -- (83,28.3333); \node[anchor=east,inner sep=1.5pt] at (5,28.3333) {30};
\node[anchor=base] at (14.75,-4) {diffusion};
\node[anchor=base] at (34.25,-4) {diffusion};
\node[anchor=base] at (53.75,-4) {elasticity};
\node[anchor=base] at (73.25,-4) {elasticity};
\node[anchor=base] at (14.75,-7.6) {constant}; \node[anchor=base,font=\scriptsize,text=black!65] at (14.75,-11.4) {247 iterations};
\fill[barn1] (6.75,0.000) rectangle +(7.6,0.429);
\fill[barn2] (6.75,0.429) rectangle +(7.6,3.075);
\draw[white,line width=.5pt] (6.75,0.429) -- +(7.6,0);
\node[anchor=south,inner sep=1.2pt,font=\scriptsize] at (10.55,3.504) {3.7};
\fill[bara] (15.15,0.000) rectangle +(7.6,5.310);
\fill[barc] (15.15,5.310) rectangle +(7.6,5.897);
\draw[white,line width=.5pt] (15.15,5.310) -- +(7.6,0);
\fill[barb] (15.15,11.207) rectangle +(7.6,1.274);
\draw[white,line width=.5pt] (15.15,11.207) -- +(7.6,0);
\node[anchor=south,inner sep=1.2pt,font=\scriptsize] at (18.95,12.481) {13.2};
\node[anchor=base] at (34.25,-7.6) {jumps of $10^6$}; \node[anchor=base,font=\scriptsize,text=black!65] at (34.25,-11.4) {1790 iterations};
\fill[barn1] (26.25,0.000) rectangle +(7.6,0.421);
\fill[barn2] (26.25,0.421) rectangle +(7.6,19.024);
\draw[white,line width=.5pt] (26.25,0.421) -- +(7.6,0);
\node[anchor=south,inner sep=1.2pt,font=\scriptsize] at (30.05,19.445) {20.6};
\fill[bara] (34.65,0.000) rectangle +(7.6,5.309);
\fill[barc] (34.65,5.309) rectangle +(7.6,5.900);
\draw[white,line width=.5pt] (34.65,5.309) -- +(7.6,0);
\fill[barb] (34.65,11.209) rectangle +(7.6,1.283);
\draw[white,line width=.5pt] (34.65,11.209) -- +(7.6,0);
\node[anchor=south,inner sep=1.2pt,font=\scriptsize] at (38.45,12.491) {13.2};
\node[anchor=base] at (53.75,-7.6) {homogeneous}; \node[anchor=base,font=\scriptsize,text=black!65] at (53.75,-11.4) {456 iterations};
\fill[barn1] (45.75,0.000) rectangle +(7.6,5.517);
\fill[barn2] (45.75,5.517) rectangle +(7.6,11.067);
\draw[white,line width=.5pt] (45.75,5.517) -- +(7.6,0);
\node[anchor=south,inner sep=1.2pt,font=\scriptsize] at (49.55,16.584) {17.6};
\fill[bara] (54.15,0.000) rectangle +(7.6,3.332);
\fill[barc] (54.15,3.332) rectangle +(7.6,6.935);
\draw[white,line width=.5pt] (54.15,3.332) -- +(7.6,0);
\fill[barb] (54.15,10.267) rectangle +(7.6,0.965);
\draw[white,line width=.5pt] (54.15,10.267) -- +(7.6,0);
\node[anchor=south,inner sep=1.2pt,font=\scriptsize] at (57.95,11.232) {11.9};
\node[anchor=base] at (73.25,-7.6) {jumps of $10^4$}; \node[anchor=base,font=\scriptsize,text=black!65] at (73.25,-11.4) {1138 iterations};
\fill[barn1] (65.25,0.000) rectangle +(7.6,4.670);
\fill[barn2] (65.25,4.670) rectangle +(7.6,26.554);
\draw[white,line width=.5pt] (65.25,4.670) -- +(7.6,0);
\node[anchor=south,inner sep=1.2pt,font=\scriptsize] at (69.05,31.224) {33.1};
\fill[bara] (73.65,0.000) rectangle +(7.6,3.321);
\fill[barc] (73.65,3.321) rectangle +(7.6,6.974);
\draw[white,line width=.5pt] (73.65,3.321) -- +(7.6,0);
\fill[barb] (73.65,10.294) rectangle +(7.6,0.989);
\draw[white,line width=.5pt] (73.65,10.294) -- +(7.6,0);
\node[anchor=south,inner sep=1.2pt,font=\scriptsize] at (77.45,11.283) {11.9};
\end{tikzpicture}
\caption{Total time of the CG and of our direct solver on four chips, for 32 right-hand sides, on diffusion and elasticity problems in three dimensions. The number of iterations is that of the CG.}
\label{fig:iterative-direct}
\end{figure}
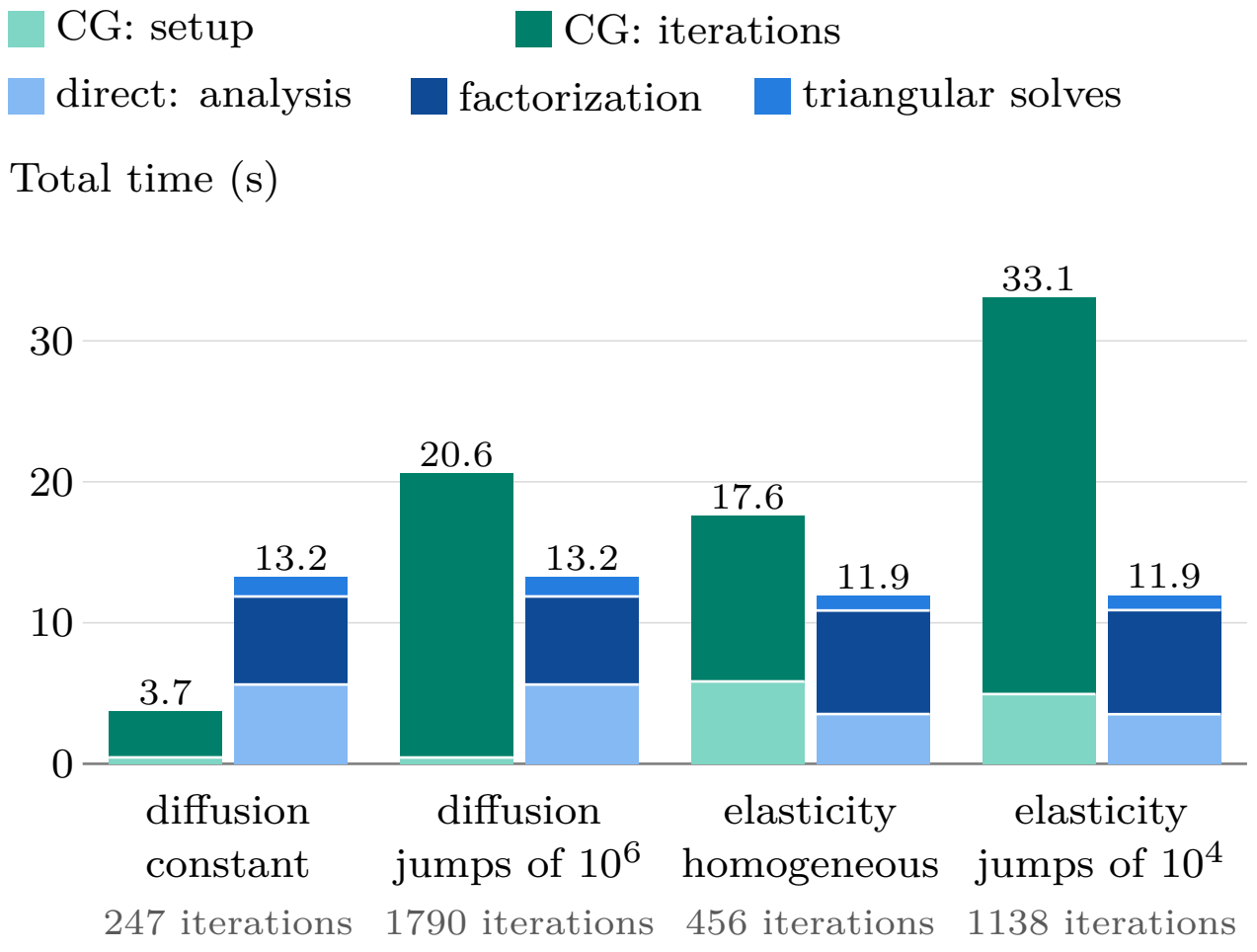

\paragraph{Iterative or direct.} Figure~\ref{fig:iterative-direct} compares the total time of the CG and of our direct solver on two kinds of three-dimensional problems: the diffusion of heat in a cube, with a million
unknowns, and the deformation of an elastic cube, with 546\,000 unknowns. The cube is made either of one material (constant coefficients, or homogeneous), or of two materials placed at random in blocks of $8^3$ cells, one of which conducts heat $10^6$ times
better than the other (diffusion) or is $10^4$ times stiffer (elasticity). These large differences between neighboring blocks (the jumps in Figure~\ref{fig:iterative-direct}) make the matrix ill-conditioned, and therefore the problem harder for the CG.

The CG is faster on the well-conditioned diffusion problem: it takes 3.7\,s on four chips, against 13.2\,s for our direct solver. With jumps of $10^6$ in the coefficients, it needs seven times as many iterations and takes 20.6\,s, while the time of the direct solver does not change.
On the elasticity problems, whose matrix has eleven times as many nonzeros per row, the setup of the preconditioner and each iteration cost more, and our direct solver is 1.5 times faster than the CG with constant
coefficients, and 2.8 times faster with jumps of $10^4$. As for the dense systems (Figure~\ref{fig:refinement}), the direct approach has a time that can be predicted, whereas the iterative one is faster only when the problem is easy.

\section{Discussion and limits}
\label{sec:discussion}

In this section, we discuss what our results tell about the use of such chips for linear algebra in fp64, and the limits of our approach.

\paragraph{Accuracy.} The blocks are stored on the chips in double-fp32, which is less precise than fp64, with about 48 bits instead of 53. However, this has little effect on the Cholesky
factorization: its error $\|A-LL^T\|_F/\|A\|_F$ is $4.0\cdot10^{-15}$ at $n=65\,536$, against $3.3\cdot10^{-15}$ for OpenBLAS in fp64, because the rounding errors that accumulate during a
factorization of this size are already of the same order as those of the storage. The second limit of double-fp32 is its range, which is that of fp32: a matrix whose entries are larger than
about $10^{38}$, or too small, has to be scaled first. Last, the LU factorization, which restricts pivoting to the diagonal blocks, needs two refinement steps.

\paragraph{Small matrices.} The chips are only worth using on large matrices: at $n=8192$, Cholesky and LU are only twice as fast as OpenBLAS. The critical path includes the
factorization of each diagonal block on the CPU, which is the performance bottleneck on small matrices, because the updates are too few to keep the chips busy in the meantime. We measured
that, in the Cholesky factorization, this step and its conversions take 42\,\% of the total time at $n=16\,384$, against 10\,\% at $n=65\,536$.

\paragraph{Role of the CPU.} The QR factorization shows the same limit on larger matrices, because its panels have the full height of the matrix, whereas the diagonal blocks
of Cholesky and LU have a fixed size. Moving a part of the panel to the chips, or using a tree of smaller panels, is the natural next step.

\paragraph{Data locality.} On our machine, the cost of a transfer depends on the position of the chips: neighbors on the ring exchange data directly, whereas opposite chips go through the host. The run-time environment
makes the direct copies transparent, and they make the Cholesky and LU factorizations faster (Figure~\ref{fig:scaling}). On the other hand, a layout of the data that favors
neighbors does not make Cholesky faster, whereas it makes LU 6 to 11\,\% faster. Moreover, the chip of each task is fixed by our programs, and StarPU only orders the tasks of each chip: we did not evaluate schedulers that choose
the chip.

\paragraph{When to emulate, when to refine.} On our machine and with our implementations, emulation is preferable for ill-conditioned dense systems, and its time can be predicted. This is not a general conclusion on the
two approaches, because our fp32 factorization still uses the scheme I, without the improvements that we made to the emulated one, and our refinement runs on the CPU. For well-conditioned systems, the
two approaches are close, and an fp32 factorization as optimized as our emulated one could be faster. For sparse systems, iterative methods in
double-fp32 suit well-conditioned three-dimensional problems, and a direct solver the others.

\section{Conclusion}
\label{sec:conclusion}

Chips without fp64 units can run dense factorizations with fp64-level accuracy at a useful speed: with four Blackhole chips, a Cholesky factorization of order
$n=65\,536$ takes 6.2\,s, instead of 114\,s on the 8 cores of the host. However, emulating the products is only a part of the work: most of the gain over our first version, which is 3.2 times slower, comes from the scheme II with long updates, from fewer moduli, from direct copies between chips, and from running first the tasks whose data is already on the chip. Moreover, the task model made these changes local, so that the algorithms remained the same.

Our measurements also give negative results: some optimizations no longer have any effect once the others are in place, among them, for Cholesky, a layout of the data designed for the ring that links
the chips. Moreover, the QR factorization is accurate, but its speed is limited by its panels. Last, on the sparse matrices that we took from the SuiteSparse collection, a direct solver on the CPU is faster than our conjugate gradient, whereas the
chips help on large three-dimensional problems.

This work opens several perspectives. First, we plan to compare our approach with GPUs that have fp64 units and with server-grade CPUs. Moreover, we want
to factorize matrices that are larger than the memory of the chips. The runtime system can already evict blocks to host memory when a chip is full, but our algorithms are
not designed for this case, and the order of the tasks should be chosen to limit the transfers. We also want to study
scheduling strategies that choose the chip of each task, whereas it is currently fixed by our programs. Last, the QR factorization needs a faster panel, for instance with
a tree of smaller panels.

\section*{Use of generative AI}
The author used Claude Opus~5.5 and 5.6 (Anthropic), under their direction, to write most of the code of the StarPU driver and the computation kernels and of the experiment scripts, to launch the experiments, to draw the figures, and to proofreaf the paper. The author chose the approach and the experiments, reviewed the code and integrated it, and carefully integrated the suggestions in the article; every number is generated from the raw data by the scripts available in the artifact. The author takes full responsibility for the paper.

\bibliographystyle{plainurl}
\bibliography{refs}

@inproceedings{goebel2021mixed,
  author    = {G{\"o}bel, Fritz and Gr{\"u}tzmacher, Thomas and Ribizel, Tobias and Anzt, Hartwig},
  title     = {Mixed Precision Incomplete and Factorized Sparse Approximate Inverse Preconditioning on {GPUs}},
  booktitle = {Euro-Par 2021: Parallel Processing},
  editor    = {Sousa, L. and others},
  series    = {Lecture Notes in Computer Science},
  volume    = {12820},
  pages     = {550--564},
  publisher = {Springer},
  year      = {2021},
  doi       = {10.1007/978-3-030-85665-6_34}
}

@misc{ttmetalium,
  author = {{Tenstorrent}},
  title  = {{TT-Metalium}: low-level programming model for {Tenstorrent} hardware, version 0.82.0},
  year   = {2026},
  url    = {https://github.com/tenstorrent/tt-metal}
}

@article{augonnet2011starpu,
  author  = {Augonnet, C{\'e}dric and Thibault, Samuel and Namyst, Raymond and Wacrenier, Pierre-Andr{\'e}},
  title   = {{StarPU}: a unified platform for task scheduling on heterogeneous multicore architectures},
  journal = {Concurrency and Computation: Practice and Experience},
  volume  = {23}, number = {2}, pages = {187--198}, year = {2011},
  doi     = {10.1002/cpe.1631}
}

@article{buttari2009tiled,
  author  = {Buttari, Alfredo and Langou, Julien and Kurzak, Jakub and Dongarra, Jack},
  title   = {A class of parallel tiled linear algebra algorithms for multicore architectures},
  journal = {Parallel Computing},
  volume  = {35}, number = {1}, pages = {38--53}, year = {2009},
  doi     = {10.1016/j.parco.2008.10.002}
}

@article{ozaki2012errorfree,
  author  = {Ozaki, Katsuhisa and Ogita, Takeshi and Oishi, Shin'ichi and Rump, Siegfried M.},
  title   = {Error-free transformations of matrix multiplication by using fast routines of matrix multiplication and its applications},
  journal = {Numerical Algorithms},
  volume  = {59}, number = {1}, pages = {95--118}, year = {2012},
  doi     = {10.1007/s11075-011-9478-1}
}

@article{ozaki2026scheme2,
  author  = {Ozaki, Katsuhisa and Uchino, Yuki and Imamura, Toshiyuki},
  title   = {{Ozaki} scheme {II}: a {GEMM}-oriented emulation of floating-point matrix multiplication using an integer modular technique},
  journal = {The International Journal of High Performance Computing Applications},
  year    = {2026},
  doi     = {10.1177/10943420261467787}
}

@inproceedings{mukunoki2020dgemm,
  author    = {Mukunoki, Daichi and Ozaki, Katsuhisa and Ogita, Takeshi and Imamura, Toshiyuki},
  title     = {{DGEMM} using tensor cores, and its accurate and reproducible versions},
  booktitle = {High Performance Computing (ISC High Performance 2020)},
  series    = {Lecture Notes in Computer Science},
  publisher = {Springer}, pages = {230--248}, year = {2020},
  doi       = {10.1007/978-3-030-50743-5_12}
}

@article{ootomo2024dgemm,
  author  = {Ootomo, Hiroyuki and Ozaki, Katsuhisa and Yokota, Rio},
  title   = {{DGEMM} on integer matrix multiplication unit},
  journal = {The International Journal of High Performance Computing Applications},
  volume  = {38}, number = {4}, pages = {297--313}, year = {2024},
  doi     = {10.1177/10943420241239588}
}

@article{uchino2025performance,
  author  = {Uchino, Yuki and Ozaki, Katsuhisa and Imamura, Toshiyuki},
  title   = {Performance enhancement of the {Ozaki} scheme on integer matrix multiplication unit},
  journal = {The International Journal of High Performance Computing Applications},
  volume  = {39}, number = {3}, pages = {462--476}, year = {2025},
  doi     = {10.1177/10943420241313064}
}

@inproceedings{uchino2025int8,
  author    = {Uchino, Yuki and Ozaki, Katsuhisa and Imamura, Toshiyuki},
  title     = {High-performance and power-efficient emulation of matrix multiplication using {INT8} matrix engines},
  booktitle = {Proceedings of the SC '25 Workshops},
  publisher = {ACM}, pages = {1824--1831}, year = {2025},
  doi       = {10.1145/3731599.3767539}
}

@inproceedings{uchino2026fp8,
  author    = {Uchino, Yuki and Ozaki, Katsuhisa and Imamura, Toshiyuki},
  title     = {Double-precision matrix multiplication emulation via {Ozaki-II} scheme with {FP8} quantization},
  booktitle = {SC26: International Conference for High Performance Computing, Networking, Storage and Analysis},
  publisher = {IEEE}, pages = {1477--1503}, year = {2026},
  doi       = {10.1109/SC51908.2026.00093}
}

@inproceedings{schwarz2026guaranteed,
  author    = {Schwarz, Angelika and Anders, Anton and Brower, Cole and Bayraktar, Harun and Gunnels, John and Clark, Kate and Xu, RuQing G. and Rodriguez, Samuel and Cayrols, Sebastien and Tabaszewski, Pawe{\l} and Podlozhnyuk, Victor},
  title     = {Guaranteed {DGEMM} accuracy while using reduced precision tensor cores through extensions of the {Ozaki} scheme},
  booktitle = {SCA/HPCAsia 2026},
  publisher = {ACM}, year = {2026},
  doi       = {10.1145/3773656.3773670}
}

@misc{mukunoki2026oztt,
  author = {Mukunoki, Daichi},
  title  = {{ozTTgemm}: {FP64} matrix multiplication with the {Ozaki} schemes on {Tenstorrent} {Blackhole}, version 0.1.0},
  year   = {2026},
  url    = {https://github.com/mukunoki/ozTT}
}

@misc{swirydowicz2026limits,
  author = {{\'S}wirydowicz, Katarzyna and Malaya, Nicholas and Wolfe, Noah and Bauman, Paul and Ghysels, Pieter and Belof, Jonathan},
  title  = {{FP64} performance and the limits of {Ozaki} emulation on {HPC} systems},
  year   = {2026},
  url    = {https://arxiv.org/abs/2611.13332}
}

@misc{carson2026adaptive,
  author = {Carson, Erin and Ma, Yuxin},
  title  = {Adaptive accuracy-driven splitting in {Ozaki} matrix multiplication and application to block {LU} factorization},
  year   = {2026},
  url    = {https://arxiv.org/abs/2611.03158}
}

@article{carson2018three,
  author  = {Carson, Erin and Higham, Nicholas J.},
  title   = {Accelerating the solution of linear systems by iterative refinement in three precisions},
  journal = {SIAM Journal on Scientific Computing},
  volume  = {40}, number = {2}, pages = {A817--A847}, year = {2018},
  doi     = {10.1137/17M1140819}
}

@inproceedings{haidar2018harnessing,
  author    = {Haidar, Azzam and Tomov, Stanimire and Dongarra, Jack and Higham, Nicholas J.},
  title     = {Harnessing {GPU} tensor cores for fast {FP16} arithmetic to speed up mixed-precision iterative refinement solvers},
  booktitle = {SC18: International Conference for High Performance Computing, Networking, Storage and Analysis},
  publisher = {IEEE}, pages = {603--613}, year = {2018},
  doi       = {10.1109/SC.2018.00050}
}

@article{abdulah2022geostat,
  author  = {Abdulah, Sameh and Cao, Qinglei and Pei, Yu and Bosilca, George and Dongarra, Jack and Genton, Marc G. and Keyes, David E. and Ltaief, Hatem and Sun, Ying},
  title   = {Accelerating geostatistical modeling and prediction with mixed-precision computations: a high-productivity approach with {PaRSEC}},
  journal = {IEEE Transactions on Parallel and Distributed Systems},
  volume  = {33}, number = {4}, pages = {964--976}, year = {2022},
  doi     = {10.1109/TPDS.2021.3084071}
}

@inproceedings{brown2024stencils,
  author    = {Brown, Nick and Barton, Ryan},
  title     = {Accelerating stencils on the {Tenstorrent} {Grayskull} {RISC-V} accelerator},
  booktitle = {SC24-W: Workshops of the International Conference for High Performance Computing, Networking, Storage and Analysis},
  publisher = {IEEE}, pages = {1690--1700}, year = {2024},
  doi       = {10.1109/SCW63240.2024.00211}
}

@misc{piarulli2026stencil,
  author = {Piarulli, Lorenzo and De Sensi, Daniele},
  title  = {Stencil computations on {Tenstorrent} {Wormhole}},
  year   = {2026},
  url    = {https://arxiv.org/abs/2605.07599}
}

@inproceedings{brown2025fft,
  author    = {Brown, Nick and Davies, Jake and {Le Clair}, Felix},
  title     = {Exploring fast {Fourier} transforms on the {Tenstorrent} {Wormhole}},
  booktitle = {High Performance Computing (ISC High Performance 2025 International Workshops)},
  series    = {Lecture Notes in Computer Science},
  publisher = {Springer}, pages = {598--612}, year = {2025},
  doi       = {10.1007/978-3-032-07612-0_46}
}

@inproceedings{almerol2025nbody,
  author    = {Almerol, Jenny Lynn and Boella, Elisabetta and Spera, Mario and Gregori, Daniele},
  title     = {Accelerating gravitational {N}-body simulations using the {RISC-V}-based {Tenstorrent} {Wormhole}},
  booktitle = {Proceedings of the SC '25 Workshops},
  publisher = {ACM}, pages = {1729--1735}, year = {2025},
  doi       = {10.1145/3731599.3767528}
}

@misc{taylor2026kernels,
  author = {Taylor, Maya and Pearson, Carl and Berger-Vergiat, Luc and Long, Giovanni and Ciesko, Jan},
  title  = {Numerical kernels on a spatial accelerator: a study of {Tenstorrent} {Wormhole}},
  year   = {2026},
  url    = {https://arxiv.org/abs/2603.23343}
}

@inproceedings{cavagna2025matmul,
  author    = {Pizzini Cavagna, Hiari and Cesarini, Daniele and Bartolini, Andrea},
  title     = {Assessing {Tenstorrent}'s {RISC-V} {MatMul} acceleration capabilities},
  booktitle = {High Performance Computing (ISC High Performance 2025 International Workshops)},
  series    = {Lecture Notes in Computer Science},
  publisher = {Springer}, year = {2025},
  doi       = {10.1007/978-3-032-07612-0_10}
}

@inproceedings{bianchini2026blas,
  author    = {Bianchini, Calebe P. and Costa, Evaldo and Portella, Felipe and Freytag, Gabriel and Rocha, Jeferson S. and Barboza, Leon and Alves, Maicon M. and Machado, Rodrigo and Ventura, Vin{\'\i}cius},
  title     = {A tile-based {BLAS} library for {Tenstorrent} dataflow architectures},
  booktitle = {Simp{\'o}sio em Sistemas Computacionais de Alto Desempenho (SSCAD)},
  pages     = {651--664}, year = {2026},
  doi       = {10.5753/sscad.2026.34997}
}

@misc{brown2025fortran,
  author = {Brown, Nick and Davies, Jake and LeClair, Felix},
  title  = {Programming {RISC-V} accelerators via {Fortran}},
  year   = {2025},
  url    = {https://arxiv.org/abs/2510.02170}
}

@misc{ohno2026cuda,
  author = {Ohno, Ayumi and Takamaeda-Yamazaki, Shinya},
  title  = {Annotation-driven migration of {CUDA} programs to {Tenstorrent} {Blackhole}},
  year   = {2026},
  url    = {https://arxiv.org/abs/2610.02658}
}

@article{bosilca2013parsec,
  author  = {Bosilca, George and Bouteiller, Aurelien and Danalis, Anthony and Faverge, Mathieu and Herault, Thomas and Dongarra, Jack J.},
  title   = {{PaRSEC}: exploiting heterogeneity to enhance scalability},
  journal = {Computing in Science \& Engineering},
  volume  = {15}, number = {6}, pages = {36--45}, year = {2013},
  doi     = {10.1109/MCSE.2013.98}
}

@inproceedings{bauer2012legion,
  author    = {Bauer, Michael and Treichler, Sean and Slaughter, Elliott and Aiken, Alex},
  title     = {{Legion}: expressing locality and independence with logical regions},
  booktitle = {SC '12: International Conference for High Performance Computing, Networking, Storage and Analysis},
  publisher = {IEEE}, pages = {1--11}, year = {2012},
  doi       = {10.1109/SC.2012.71}
}

@inproceedings{christodoulis2018fpga,
  author    = {Christodoulis, Georgios and Selva, Manuel and Broquedis, Fran{\c{c}}ois and Desprez, Fr{\'e}d{\'e}ric and Muller, Olivier},
  title     = {An {FPGA} target for the {StarPU} heterogeneous runtime system},
  booktitle = {13th International Symposium on Reconfigurable Communication-centric Systems-on-Chip (ReCoSoC)},
  publisher = {IEEE}, pages = {1--8}, year = {2018},
  doi       = {10.1109/ReCoSoC.2018.8449373}
}

@article{kolotilina1993fsai,
  author  = {Kolotilina, L. Yu. and Yeremin, A. Yu.},
  title   = {Factorized Sparse Approximate Inverse Preconditionings {I}. {T}heory},
  journal = {SIAM Journal on Matrix Analysis and Applications},
  volume  = {14}, number = {1}, pages = {45--58}, year = {1993},
  doi     = {10.1137/0614004}
}

@article{duff1983multifrontal,
  author  = {Duff, I. S. and Reid, J. K.},
  title   = {The Multifrontal Solution of Indefinite Sparse Symmetric Linear Equations},
  journal = {ACM Transactions on Mathematical Software},
  volume  = {9}, number = {3}, pages = {302--325}, year = {1983},
  doi     = {10.1145/356044.356047}
}

@article{baboulin2013randomization,
  author  = {Baboulin, Marc and Dongarra, Jack and Herrmann, Julien and Tomov, Stanimire},
  title   = {Accelerating Linear System Solutions Using Randomization Techniques},
  journal = {ACM Transactions on Mathematical Software},
  volume  = {39}, number = {2}, pages = {1--13}, year = {2013},
  doi     = {10.1145/2427023.2427025}
}

@article{chen2008cholmod,
  author  = {Chen, Yanqing and Davis, Timothy A. and Hager, William W. and Rajamanickam, Sivasankaran},
  title   = {Algorithm 887: {CHOLMOD}, Supernodal Sparse {C}holesky Factorization and Update/Downdate},
  journal = {ACM Transactions on Mathematical Software},
  volume  = {35}, number = {3}, pages = {1--14}, year = {2008},
  doi     = {10.1145/1391989.1391995}
}

@article{vandervorst2000replacement,
  author  = {van der Vorst, Henk A. and Ye, Qiang},
  title   = {Residual Replacement Strategies for {K}rylov Subspace Iterative Methods for the Convergence of True Residuals},
  journal = {SIAM Journal on Scientific Computing},
  volume  = {22}, number = {3}, pages = {835--852}, year = {2000},
  doi     = {10.1137/S1064827599353865}
}

@misc{kulkarni2026adaptive,
  title  = {Adaptive Precision {Cholesky} with Error Guarantees},
  author = {Kulkarni, Sudhanva Vijaya and Demmel, James W. and Grigori, Laura},
  year   = {2026},
  note   = {arXiv:2611.19687}
}

@misc{carson2026ozaki2,
  title  = {Adaptive accuracy-driven parameter selection for the {Ozaki-II} scheme and its application to block {LU} factorization},
  author = {Carson, Erin and Ma, Yuxin},
  year   = {2026},
  note   = {arXiv:2612.11504}
}

@misc{kouya2026lu,
  title  = {Accelerating Multiple-Precision {LU} Decomposition with {Ozaki} Scheme {II}},
  author = {Kouya, Tomonori},
  year   = {2026},
  note   = {arXiv:2609.29554}
}

@inproceedings{luszczek2025emulation,
  title     = {Performance and Numerical Aspects of Decompositional Factorizations with {FP64} Floating-Point Emulation in {INT8}},
  author    = {Luszczek, Piotr and Gadepally, Vijay and Anderson, LaToya and Arcand, William and Bestor, David and Bergeron, William and Bonn, Alex and Burrill, Daniel J. and Byun, Chansup and Houle, Michael and Hubbell, Matthew and Jananthan, Hayden and Jones, Michael and Michaleas, Peter and Morales, Guillermo and Mullen, Julia and Prout, Andrew and Reuther, Albert and Rosa, Antonio and Yee, Charles and Kepner, Jeremy},
  booktitle = {IEEE High Performance Extreme Computing Conference (HPEC)},
  year      = {2025},
  doi       = {10.1109/HPEC67600.2025.11196192}
}

@misc{cao2026right,
  title  = {Right Precision, Right Place: Runtime Adaptations for Mixed-Precision {Cholesky} Factorization},
  author = {Cao, Qinglei and Mary, Theo and Alomairy, Rabab and Ltaief, Hatem and Keyes, David E.},
  year   = {2026},
  note   = {HAL preprint hal-05793453}
}

@inproceedings{langou2006exploiting,
  title     = {Exploiting the Performance of 32 bit Floating Point Arithmetic in Obtaining 64 bit Accuracy (Revisiting Iterative Refinement for Linear Systems)},
  author    = {Langou, Julie and Langou, Julien and Luszczek, Piotr and Kurzak, Jakub and Buttari, Alfredo and Dongarra, Jack},
  booktitle = {ACM/IEEE SC 2006 Conference (SC'06)},
  year      = {2006},
  doi       = {10.1109/SC.2006.30}
}

@article{buttari2007mixed,
  title   = {Mixed Precision Iterative Refinement Techniques for the Solution of Dense Linear Systems},
  author  = {Buttari, Alfredo and Dongarra, Jack and Langou, Julie and Langou, Julien and Luszczek, Piotr and Kurzak, Jakub},
  journal = {The International Journal of High Performance Computing Applications},
  volume  = {21}, number = {4}, pages = {457--466}, year = {2007},
  doi     = {10.1177/1094342007084026}
}

@article{anzt2019adaptive,
  title   = {Adaptive precision in block-{Jacobi} preconditioning for iterative sparse linear system solvers},
  author  = {Anzt, Hartwig and Dongarra, Jack and Flegar, Goran and Higham, Nicholas J. and Quintana-Ort{\'i}, Enrique S.},
  journal = {Concurrency and Computation: Practice and Experience},
  volume  = {31}, number = {6}, pages = {e4460}, year = {2019},
  doi     = {10.1002/cpe.4460}
}

@article{abdelfattah2021survey,
  title   = {A survey of numerical linear algebra methods utilizing mixed-precision arithmetic},
  author  = {Abdelfattah, Ahmad and Anzt, Hartwig and Boman, Erik G. and Carson, Erin and Cojean, Terry and Dongarra, Jack and Fox, Alyson and Gates, Mark and Higham, Nicholas J. and Li, Xiaoye S. and Loe, Jennifer and Luszczek, Piotr and Pranesh, Srikara and Rajamanickam, Siva and Ribizel, Tobias and Smith, Barry F. and Swirydowicz, Kasia and Thomas, Stephen and Tomov, Stanimire and Tsai, Yaohung M. and Yang, Ulrike Meier},
  journal = {The International Journal of High Performance Computing Applications},
  volume  = {35}, number = {4}, pages = {344--369}, year = {2021},
  doi     = {10.1177/10943420211003313}
}

@article{amestoy2001mumps,
  author  = {Amestoy, Patrick R. and Duff, Iain S. and L'Excellent, Jean-Yves and Koster, Jacko},
  title   = {A Fully Asynchronous Multifrontal Solver Using Distributed Dynamic Scheduling},
  journal = {SIAM Journal on Matrix Analysis and Applications},
  volume  = {23},
  number  = {1},
  pages   = {15--41},
  year    = {2001},
  doi     = {10.1137/S0895479899358194}
}

@article{agullo2016multifrontal,
  author  = {Agullo, Emmanuel and Buttari, Alfredo and Guermouche, Abdou and Lopez, Florent},
  title   = {Implementing Multifrontal Sparse Solvers for Multicore Architectures with Sequential Task Flow Runtime Systems},
  journal = {ACM Transactions on Mathematical Software},
  volume  = {43},
  number  = {2},
  pages   = {1--22},
  year    = {2016},
  doi     = {10.1145/2898348}
}

@inproceedings{agullo2015qrmgpu,
  author    = {Agullo, Emmanuel and Buttari, Alfredo and Guermouche, Abdou and Lopez, Florent},
  title     = {Task-Based Multifrontal {QR} Solver for {GPU}-Accelerated Multicore Architectures},
  booktitle = {2015 IEEE 22nd International Conference on High Performance Computing (HiPC)},
  pages     = {54--63},
  year      = {2015},
  doi       = {10.1109/HiPC.2015.27}
}

@inproceedings{mukunoki2026nofp64,
  author    = {Mukunoki, Daichi},
  title     = {{DGEMM} using {FP64} arithmetic emulation and {FP8} tensor cores with {Ozaki} scheme},
  booktitle = {Proceedings of the Supercomputing Asia and International Conference on High Performance Computing in Asia Pacific Region Workshops},
  publisher = {ACM}, pages = {303--311}, year = {2026},
  doi       = {10.1145/3784828.3785017}
}

@inproceedings{danjean2005fxt,
  author    = {Danjean, Vincent and Namyst, Raymond and Wacrenier, Pierre-Andr{\'e}},
  title     = {An Efficient Multi-level Trace Toolkit for Multi-threaded Applications},
  booktitle = {Euro-Par 2005 Parallel Processing},
  series    = {Lecture Notes in Computer Science},
  volume    = {3648},
  pages     = {166--175},
  publisher = {Springer},
  year      = {2005},
  doi       = {10.1007/11549468_21}
}

@misc{huck2025taskstubs,
  author       = {Huck, Kevin and Aumage, Olivier and Coti, Camille and Herault, Thomas and Malony, Allen and Monil, Mohammad Alaul Haque and Schuchart, Joseph},
  title        = {An Instrumentation Plugin for Asynchronous Task Based Runtimes and Tools},
  howpublished = {Presentation at the 16th International Parallel Tools Workshop},
  year         = {2025},
  url          = {https://toolsworkshop.hlrs.de/2025/program.html}
}

@article{davis2011suitesparse,
  author  = {Davis, Timothy A. and Hu, Yifan},
  title   = {The {University of Florida} Sparse Matrix Collection},
  journal = {ACM Transactions on Mathematical Software},
  volume  = {38},
  number  = {1},
  pages   = {1:1--1:25},
  year    = {2011},
  doi     = {10.1145/2049662.2049663}
}

@article{dekker1971floating,
  author  = {Dekker, T. J.},
  title   = {A Floating-Point Technique for Extending the Available Precision},
  journal = {Numerische Mathematik},
  volume  = {18},
  number  = {3},
  pages   = {224--242},
  year    = {1971},
  doi     = {10.1007/BF01397083}
}

@techreport{parker1995butterfly,
  author      = {Parker, D. Stott},
  title       = {Random Butterfly Transformations with Applications in Computational Linear Algebra},
  institution = {Computer Science Department, UCLA},
  number      = {CSD-950023},
  year        = {1995}
}

\end{document}